\documentclass[aps,prd,onecolumn,showpacs,groupedaddress,nofootinbib]{revtex4-2}
\usepackage{graphicx}
\usepackage{dcolumn}
\usepackage{bm}
\usepackage{color}
\usepackage{longtable}
\usepackage{supertabular}
\usepackage[T1]{fontenc}
\usepackage{epstopdf}
\usepackage{amsmath}
\usepackage{amssymb}
\usepackage{setspace}
\usepackage{multirow}
\usepackage{booktabs}
\usepackage[section]{placeins}
\usepackage{mathrsfs}
\usepackage{hyperref}
\usepackage{xspace}

\newcommand{\bq}{\begin{equation}}
\newcommand{\eq}{\end{equation}}
\newcommand{\bqn}{\begin{eqnarray}}
\newcommand{\eqn}{\end{eqnarray}}
\newcommand{\nb}{\nonumber}

\makeatletter
\def\fnum@figure{Fig.~\thefigure}
\def\fnum@table{Tab.~\thetable}
\makeatother

\begin{document}
\title{Asymptotic quasinormal frequencies in the perturbed Regge-Wheeler potential with a discontinuity}

\author{Wei-Liang Qian\textsuperscript{2,1,3}}\email[E-mail: ]{wlqian@usp.br (corresponding author)}
\author{Guan-Ru Li\textsuperscript{4}}
\author{Qiyuan Pan\textsuperscript{5}}
\author{Xiao-Mei Kuang\textsuperscript{1}}
\author{Ramin G. Daghigh\textsuperscript{6}}
\author{Michael D. Green\textsuperscript{7}}
\author{Jodin C. Morey\textsuperscript{8}}

\affiliation{$^{1}$ Center for Gravitation and Cosmology, College of Physical Science and Technology, Yangzhou University, Yangzhou 225009, China}
\affiliation{$^{2}$ Escola de Engenharia de Lorena, Universidade de S\~ao Paulo, 12602-810, Lorena, SP, Brazil}
\affiliation{$^{3}$ School of Physical Science and Technology, Nantong University, Nantong 226019, China}
\affiliation{$^{4}$ Faculdade de Engenharia de Guaratinguet\'a, Universidade Estadual Paulista, 12516-410, Guaratinguet\'a, SP, Brazil}
\affiliation{$^{5}$ Department of Physics, Hunan Normal University, Changsha, Hunan 410081, China}
\affiliation{$^{6}$ Natural Sciences Department, Metropolitan State University, Saint Paul, Minnesota, 55106, USA}
\affiliation{$^{7}$ Mathematics and Statistics Department, Metropolitan State University, Saint Paul, Minnesota, 55106, USA}
\affiliation{$^{8}$ School of Mathematics, University of Minnesota, Minneapolis, Minnesota, 55455, USA}

\begin{abstract}
High overtones of black-hole quasinormal modes are susceptible to spectral instability under ultraviolet metric perturbations.
In this work, we analytically derive the asymptotic behavior through next-to-leading order for a Regge-Wheeler effective potential modified by a discontinuity placed far from the black hole.
At large overtone number $n$, the quasinormal frequencies $\omega_n$ approach a straight line in the complex-frequency plane, making an angle $\phi=\arctan(\pi r_h/x_c)$ below the real-frequency axis, where $r_h$ is the horizon radius and $x_c$ is the tortoise-coordinate location of the discontinuity, with $r_h\ll x_c$.
The first subleading correction is of relative order $(\ln n)/n$.
Using the confluent Heun formalism, we derive the asymptotic waveform at spatial infinity associated with a purely ingoing solution at the horizon, including its next-to-leading-order correction.
In the high-frequency regime $r_h\,\mathrm{Re}\,\omega\gg1$, pertinent to the analysis of spectral instability, the renormalized angular momentum $\nu$, which ensures the convergence of the bilateral series representation of the confluent Heun function, also grows without bound.
Its relation to the frequency is determined using monodromy arguments following Motl and Neitzke's approach to the quasinormal modes of the unperturbed Regge-Wheeler potential.
The analytic results are verified against recent numerical calculations using the modified continued-fraction method, and good agreement is found.
The possible observational implications of the present study for black-hole spectroscopy are also addressed.
\end{abstract}


\date{Oct. 14th, 2026}

\maketitle

\newpage
\section{Introduction}\label{sec1}

Black-hole quasinormal modes (QNMs) are the characteristic damped resonances of linear perturbations satisfying an ingoing condition at the event horizon and an outgoing condition at spatial infinity.
Equivalently, they appear as poles of the frequency-domain Green function or of the corresponding scattering amplitudes.
Their complex frequencies encode the oscillation and decay of a perturbed black hole and provide the theoretical foundation of black-hole spectroscopy~\cite{agr-qnm-review-02,agr-qnm-review-03,agr-BH-spectroscopy-review-03}.
The least-damped modes normally dominate the observable part of the ringdown, whereas highly damped modes probe the global analytic structure of the radial wave equation and the organization of the resonance spectrum at the large overtone limit.
For scalar and gravitational perturbations of an unperturbed Schwarzschild black hole, Nollert's numerical continued-fraction  calculation~\cite{agr-qnm-continued-fraction-12} and the analytic calculations of Motl, Neitzke, Andersson, and Howls~\cite{agr-qnm-continued-fraction-23,agr-qnm-monodromy-04,agr-qnm-WKB-08} give the asymptotic QNM frequencies 
\begin{equation}
\omega_n \sim \frac{\ln 3}{8\pi M} -i\frac{(2n+1)\pi}{8\pi M}
+O\!\left(n^{-1/2}\right), \qquad n\to\infty.
\label{eq:intro-Schwarzschild-asymptotic}
\end{equation}
The real part therefore approaches a finite limit, whereas the magnitude of the imaginary part and the damping increase linearly with the overtone number $n$.
The modes consequently form an asymptotically equally spaced sequence parallel to the negative imaginary-frequency axis.
This familiar behavior provides a useful reference against which the effect of small-scale changes in the effective potential of the wave equation can be assessed.
Related analytic results were obtained by Skakala and Visser for a piecewise P\"oschl-Teller potential with different heights and widths on either side of its maximum at the origin~\cite{agr-qnm-Poschl-Teller-06,agr-qnm-Poschl-Teller-07}.
By matching the solutions at the junction, they derived an asymptotic quantization condition for highly damped QNMs and found that, for nearly identical branches, the frequencies remain distributed predominantly along the imaginary-frequency direction.

Nonetheless, such a comparison requires care because the QNM boundary conditions define a non-self-adjoint spectral problem.
For a non-normal evolution operator, perturbations that are small in a specified operator norm can produce disproportionately large eigenvalue displacements.
Mathematically, the resolvent and its pseudospectrum~\cite{book-pseudospectrum-method-Trefethen} quantify this sensitivity, known as spectral instability~\cite{spectral-instability-review-03}.
In the context of black hole perturbation theory, early evidence for this phenomenon emerged from Nollert's step-potential calculations and subsequent investigations of QNM excitation and piecewise approximations~\cite{agr-qnm-instability-002,agr-qnm-instability-003,agr-qnm-instability-011,agr-qnm-Poschl-Teller-16}.
A systematic pseudospectral formulation was subsequently developed by Jaramillo {\it et al.}, establishing the sensitivity of black-hole overtones to short-wavelength perturbations and motivating investigations of its gravitational-wave signatures~\cite{agr-qnm-instability-007,agr-qnm-instability-013}.
Subsequent studies have examined the dependence of spectral sensitivity on the background geometry and boundary conditions in charged, rotating, and near-extremal black holes~\cite{agr-qnm-instability-014,agr-qnm-instability-026,agr-qnm-instability-069}, de Sitter spacetimes~\cite{agr-qnm-instability-032,agr-qnm-instability-033,agr-qnm-instability-044,agr-qnm-instability-057}, and anti-de Sitter and holographic settings~\cite{agr-qnm-instability-040,agr-qnm-instability-043,agr-qnm-instability-045}.
Related investigations have considered parametrized, regular, higher-derivative, and quantum-corrected geometries~\cite{agr-qnm-instability-022,agr-qnm-instability-023,agr-qnm-instability-027,agr-qnm-instability-053,agr-qnm-instability-064,agr-qnm-instability-067,agr-qnm-instability-068,agr-qnm-instability-073}, horizonless compact objects~\cite{agr-qnm-instability-029,agr-qnm-instability-075}, and analogue black-hole systems~\cite{agr-qnm-instability-079,agr-qnm-instability-080}.
The implications for the dynamical response have also motivated studies of non-modal evolution and resonant excitation~\cite{agr-qnm-instability-019,agr-qnm-instability-081,agr-qnm-instability-050}, together with searches for scattering observables that remain robust over the frequencies relevant to ringdown~\cite{agr-qnm-instability-018,agr-qnm-instability-060,agr-qnm-instability-061,agr-qnm-instability-070}.

The physical interpretation of these results requires specifying both the scalar product and the class of admissible perturbations: a small deformation of the potential need not be small in the relevant operator norm~\cite{agr-qnm-instability-008,agr-qnm-instability-047,agr-qnm-instability-059}.
For the potential deformations relevant here, short-wavelength or spatially localized modifications can substantially reorganize the high-overtone spectrum while leaving the lowest modes comparatively close to their unperturbed frequencies~\cite{agr-qnm-instability-007,agr-qnm-instability-013,agr-qnm-instability-023,agr-qnm-instability-064,agr-qnm-instability-084}.
A perturbation with a small amplitude placed sufficiently far from the principal barrier can also destabilize the fundamental mode~\cite{agr-qnm-033,agr-qnm-instability-015,agr-qnm-instability-058,agr-qnm-instability-056}, although the response depends on the deformation profile and destabilization of the fundamental mode is not universal~\cite{agr-qnm-instability-055}.

A concrete example is provided by the modified P\"oschl-Teller potential, where even a small discontinuity placed sufficiently far from the potential maximum can trigger spectral instability and substantially reorganize the high overtones~\cite{agr-qnm-Poschl-Teller-17}.
The onset of this rearrangement can be viewed as a bifurcation: one branch extends predominantly along the real-frequency direction, while modes approaching the imaginary axis merge there to form a purely imaginary branch.
As the discontinuity moves outward, the bifurcation shifts from higher to lower overtones, progressively affecting modes that initially remain close to the unperturbed spectrum.
The broader significance of this phenomenon, its relation to echoes, and its implications for black-hole spectroscopy have recently been reviewed in Ref.~\cite{spectral-instability-review-20}.
Spectral instability should not, however, be confused with a dynamical instability.
A large displacement of frequency-domain poles does not by itself imply an exponentially growing perturbation, and the prompt time-domain ringdown can remain comparatively robust even when the asymptotic pole distribution is strongly deformed~\cite{agr-qnm-instability-016,agr-qnm-instability-056}.
Whether the displaced poles become physically important depends on their excitation factors, on the initial data, and on the time interval being observed.

A discontinuity placed far from the peak of the Regge-Wheeler barrier gives a particularly transparent realization of spectral instability.
Physically, it idealizes an abrupt interface, a thin transition layer, or the limiting form of a sharply varying environmental modification, while the corresponding matching problem can still be stated exactly.
The interface acts as a secondary scatterer, so the region between the black-hole barrier and the discontinuity behaves as an effective resonant cavity.
Repeated propagation across this region both generates delayed contributions in the time domain and reorganizes the poles in the frequency domain.
Therefore, the migrated high overtones and the echo spectrum can be viewed as two aspects of the same additional scattering scale~\cite{agr-qnm-instability-065,spectral-instability-review-20}.

For example, when the effective potential contains two well-separated scattering structures and the resulting frequencies satisfy $\operatorname{Re}\omega_n\gg|\operatorname{Im}\omega_n|$, the large-overtone spectrum takes the form~\cite{agr-qnm-Poschl-Teller-16,agr-qnm-instability-065}
\begin{equation}
\omega_n \sim \left(n+\frac{1}{2}\right)\frac{\pi}{x_c}
-i\frac{\mathcal C}{x_c} \ln\!\left[\left(n+\frac{1}{2}\right)\frac{\pi}{x_c}\right] +O(1).
\label{eq:intro-separated-scatterers}
\end{equation}
Here $x_c$ measures the separation between the peak of the potential and the discontinuity in the tortoise coordinate, while the model-dependent constant $\mathcal C$ is of order unity; it equals $1$ for two delta functions and $2$ for two rectangular barriers.
Eq.~\eqref{eq:intro-separated-scatterers} predicts a constant spacing along the real-frequency axis but only a logarithmic increase of the damping.
Its range of validity is consequently restricted to branches that remain parametrically closer to the real axis than to the imaginary axis.

A different asymptotic organization occurs for a P\"oschl-Teller potential truncated at $x_c$.
In that case one obtains~\cite{agr-qnm-Poschl-Teller-16,agr-qnm-instability-065}
\begin{equation}
\omega_n \sim \left(n+\frac{1}{2}\right)\frac{\pi}{x_c}
-\frac{i}{x_c} \left\{\left(n+\frac{1}{2}\right)\frac{\pi^2}{2\kappa x_c}
+\ln\!\left[\left(n+\frac{1}{2}\right)\frac{\pi}{x_c}\right]\right\} +O(1),
\label{eq:intro-truncated-PT}
\end{equation}
where $\kappa$ characterizes the exponential tail of the untruncated potential, $V_\mathrm{PT}\sim e^{-2\kappa x}$.
Unlike Eq.~\eqref{eq:intro-separated-scatterers}, both the real and imaginary parts in Eq.~\eqref{eq:intro-truncated-PT} grow linearly with $n$ at leading order.
The modes therefore approach an oblique straight line rather than a horizontal logarithmic branch, while the logarithmic term gives rise to the first systematic departure from exact linearity.
The inclination decreases as the discontinuity is moved outward, so the asymptotic branch rotates toward the real-frequency axis.

This picture has received strong numerical support from the recent extension of Leaver's continued-fraction method to effective potentials with a discontinuity~\cite{agr-qnm-continued-fraction-40}.
The expansion is performed at the interface rather than being restricted to the event horizon, and the recurrence relations are closed by the junction condition there.
For the modified and truncated Regge-Wheeler potentials, this construction produced as many as two thousand QNMs with high precision.
The first few frequencies agree with independent matrix and time-domain calculations, while the highly damped modes deviate drastically from the unperturbed Schwarzschild branch and settle onto nearly straight, regularly spaced sequences.
More explicitly, with $\Delta\omega_n\equiv \omega_n-\omega_{n-1}$, the numerical results for a remote truncation at the areal radius $r_c$ were summarized by (cf. Eqs.~(49)-(51) of Ref.~\cite{agr-qnm-continued-fraction-40})
\begin{equation}
\operatorname{Re}(\Delta\omega_n) \approx\frac{3.1}{r_c}, \qquad
\operatorname{Im}(\Delta\omega_n) \approx-\frac{3.1r_h^-}{r_c}\,\operatorname{Re}(\Delta\omega_n), \qquad r_c\gg r_h^-,
\label{eq:intro-CFM-spacing}
\end{equation}
where $r_h^-$ denotes the horizon radius on the inner side of the interface and reduces to $r_h$ for the truncated model considered here.
The same fitted relations were found for a finite jump in the Regge-Wheeler potential, within numerical uncertainty, even when the jump amplitude was varied.
For comparison, the analytic result for the truncated P\"oschl-Teller model gives
\begin{equation}
\operatorname{Re}(\Delta\omega_n)=\frac{\pi}{x_c},
\qquad \operatorname{Im}(\Delta\omega_n) =-\frac{\pi}{2\kappa x_c}\,\operatorname{Re}(\Delta\omega_n).
\label{eq:intro-PT-spacing}
\end{equation}
Eqs.~\eqref{eq:intro-CFM-spacing} and~\eqref{eq:intro-PT-spacing} manifest two universal trends.
First, the real-frequency spacing decreases inversely with the distance to the interface, whereas the imaginary-frequency spacing carries one additional inverse power of that distance.
Second, the ratio $\operatorname{Im}(\Delta\omega_n)/\operatorname{Re}(\Delta\omega_n)$, and hence the inclination of the asymptotic line, is controlled by the ratio between the black-hole decay scale and the location of the discontinuity.
Apparently, the fitted coefficient $3.1$ is rather close to $\pi$, but the numerical analysis alone cannot determine it exactly.
Moreover, for a remote interface the areal radius $r_c$ and the tortoise-coordinate location $x_c$ agree at leading order, so these numerical laws can be compared directly with the large-$x_c$ limit derived below.
These observations suggest a universal high-overtone mechanism, but the numerical analysis by itself does not explain how the black-hole length scale enters the inclination of the sequence or which subleading term governs its slow departure from exact linearity.
Motivated by the above concerns, in this work, we provide such an analytic explanation for the truncated Regge-Wheeler potential.

The first ingredient is the connection between the solution normalized to be ingoing at the horizon and its incoming and outgoing components at large radius.
The Regge-Wheeler equation admits an exact confluent-Heun representation, but spatial infinity is an irregular singular point, so the required connection is not obtained from an ordinary Frobenius expansion~\cite{agr-qnm-046}.
Leaver developed bilateral Coulomb-wave and confluent-hypergeometric representations~\cite{agr-qnm-020}.
Related Gauss-hypergeometric constructions and the matching of hypergeometric and Coulomb-wave series were subsequently studied by Figueiredo and Novello, Otchik, and Mano, Suzuki, and Takasugi~\cite{zmath-special-function-26, agr-qnm-026,agr-qnm-024,agr-qnm-025,agr-qnm-035}.
Further developments, including connection formulae and convergence analyses, are discussed in Refs.~\cite{zmath-special-function-27, zmath-special-function-28, zmath-special-function-29, zmath-special-function-30,agr-qnm-075}.

Leaver's bilateral series and the Mano-Suzuki-Takasugi construction overcome this difficulty by representing the same solution in hypergeometric and Coulomb-wave bases with overlapping domains of validity~\cite{agr-qnm-020,agr-qnm-024,agr-qnm-025,agr-qnm-review-07,zmath-special-function-30}.
Within this framework, Chen and Jing recently derived the asymptotic form of the confluent Heun function at spatial infinity and used it to construct exact wave amplitudes and radiation fluxes for perturbations in type-D black holes~\cite{agr-qnm-075}.
The same connection machinery was subsequently applied to complete QNM spectra, including modes on or close to the negative imaginary axis~\cite{agr-qnm-076}.
Here we extend the large-radius waveform obtained from this formalism to next-to-leading order.
As elaborated below, unlike QNM evaluations for a continuous effective potential, where the leading-order waveform suffices, this extension is essential to determine the QNMs when the effective potential possesses a discontinuity.
Mathematically, it involves explicitly evaluating two moments of a bilateral minimal sequence, which simplify to compact forms.
Specifically, the leading Wronskian vanishes identically, and the QNMs are governed by the condition that the subleading inverse-radius correction to the outgoing component cancels precisely with the leading incoming component.

The second ingredient concerns the renormalized angular momentum $\nu$ that organizes the bilateral series.
It is generally a complex number~\cite{agr-qnm-043} fixed by a continued-fraction condition ensuring a minimal solution in both directions~\cite{zmath-special-function-08}.
However, unlike the case of asymptotic QNMs in a continuous effective potential, it diverges in the relevant large-frequency sector, which is not evident from the continued-fraction condition itself.
To this end, the monodromy method provides a global analytic constraint.
Motl's analysis~\cite{agr-qnm-continued-fraction-23} of the asymptotic Schwarzschild spectrum and the reformulation by Motl and Neitzke established how analytic continuation around the singular points can relate local wave behavior to global QNM data~\cite{agr-qnm-monodromy-04}, as well as to the greybody factors at large imaginary frequencies~\cite{agr-bh-superradiance-14}.
Subsequent developments connected this viewpoint with complex WKB analysis, scattering amplitudes, and conformal descriptions~\cite{agr-qnm-WKB-08, agr-qnm-monodromy-06, agr-qnm-045, agr-qnm-054, agr-qnm-monodromy-20, agr-qnm-monodromy-25, agr-qnm-monodromy-26, agr-qnm-monodromy-29, agr-qnm-monodromy-30, agr-qnm-monodromy-31, agr-qnm-monodromy-32, agr-qnm-monodromy-33, agr-qnm-monodromy-35, agr-qnm-monodromy-48, agr-qnm-monodromy-50}.
We use this approach to determine the high-frequency behavior of $\nu$ entering the exact connection coefficients.
It is worth noting that the monodromy method is not employed here to impose the QNM condition.
Instead, it fixes an auxiliary parameter of the connection problem between the horizon and spatial infinity, while the resonance condition itself is imposed afterward at the discontinuity.

Combining these two ingredients, we derive the high-overtone QNM sequence of the truncated Regge-Wheeler potential through next-to-leading order.
For the scalar and axial gravitational sectors, the modes approach a straight ray in the fourth quadrant rather than the nearly vertical Schwarzschild branch.
Its inclination is determined jointly by the horizon scale and the tortoise-coordinate distance to the discontinuity.
Physically, as the discontinuity is moved farther away, the damping accumulated between successive modes decreases, and the branch rotates toward the real-frequency axis.
The distance between neighboring modes tends to a constant set by the same two scales, while a logarithmic correction produces a slow, systematic drift from an exactly straight and equally spaced sequence.
The spectral condition, the asymptotic frequencies, their real and imaginary parts, and the corresponding spacings are given in Eqs.~\eqref{eq:hf-spectral-condition}-\eqref{eq:hf-spacing-ratio-signed}.
In particular, they determine analytically the coefficient that appeared numerically as $3.1$, and show that the physically relevant distance is the tortoise-coordinate rather than the areal-coordinate one.
Moreover, they give the logarithmic correction, which cannot be inferred from the leading spacings alone.

The remainder of the paper is organized as follows.
In the next section, we define the truncated Regge-Wheeler boundary-value problem and show that the QNM condition reduces to the matching at the discontinuity.
In Sec.~\ref{sec3}, we derive the large-radius form of the horizon-ingoing solution, including the next-to-leading-order outgoing contribution required by that matching condition.
The high-frequency behavior of $\nu$ is then determined in Sec.~\ref{sec4} by utilizing the monodromy properties of the radial equation.
In Sec.~\ref{sec5}, we proceed to combine the connection coefficients with the high-frequency relation, from which the asymptotic QNM trajectory and its spacing are obtained and interpreted.
Further discussions and concluding remarks are given in the last section.
We relegate the detailed series manipulations, convergence arguments, high-frequency reductions, and numerical checks to Appxs.~\ref{appA}-\ref{appG}.

\section{The truncated Regge-Wheeler problem}\label{sec2}

We now formulate the boundary-value problem whose asymptotic spectrum will be analyzed in the following sections.
In geometrized units $G=c=1$, a perturbation with angular momentum $\ell$ and spin $s$ is governed by the master equation~\cite{agr-qnm-review-03,agr-qnm-review-06}
\begin{eqnarray}
\frac{\partial^2}{\partial t^2}\Psi(t,x)
+\left(-\frac{\partial^2}{\partial x^2}+V_\mathrm{eff}(x)\right)\Psi(t,x)=0,
\label{master_eq_ns}
\end{eqnarray}
where $x$ is the tortoise coordinate.
With the time dependence $e^{-i\omega t}$, the radial function satisfies
\begin{eqnarray}
\left[-\omega^2-\frac{d^2}{dx^2}+V_\mathrm{eff}(x)\right]
\widetilde{\Psi}(\omega,x)=0.
\label{pt_homo_eq}
\end{eqnarray}
For a Schwarzschild black hole of mass $M$, the unmodified Regge-Wheeler potential is
\bqn
V_\mathrm{RW}=F\left[\frac{\ell(\ell+1)}{r^2}+(1-s^2)\frac{r_h}{r^3}\right],
\label{V_RW}
\eqn
where
\bqn
F=1-r_h/r, \qquad r_h=2M, \qquad x=\int\frac{dr}{F}=r+r_h\ln\left(\frac{r}{r_h}-1\right).
\label{f_master}
\eqn
The values $s=0,1,2$ describe scalar, electromagnetic, and axial gravitational perturbations, respectively.

The model studied here is obtained by terminating this potential at the tortoise-coordinate location $x_c \equiv x(r=r_c)$:
\begin{equation}
V_\mathrm{eff}(x)=
\begin{cases}
V_\mathrm{RW}\bigl(r(x)\bigr), & x<x_c,\\
0, & x\geq x_c.
\end{cases}
\label{eq:truncated-RW-potential}
\end{equation}
In other words, the interior problem retains the full Regge-Wheeler barrier, while the potential vanishes identically in the exterior region.
The discontinuity is assumed to lie in the large-radius region, so that the propagation interval between the principal barrier and $x_c$ supplies the additional scattering scale discussed in the Introduction.
Because Eq.~\eqref{eq:truncated-RW-potential} contains a finite jump but no delta-function contribution, both the radial wave function and its first derivative with respect to $x$ are continuous at $x=x_c$.

Let $f(\omega,x)$ denote the solution normalized to be ingoing at the horizon, and let $g(\omega,x)$ denote the solution normalized to be outgoing at spatial infinity:
\begin{eqnarray}
\begin{array}{cc}
f(\omega,x)\sim e^{-i\omega x}, & x\to-\infty,\\[2mm]
g(\omega,x)\sim e^{i\omega x}, & x\to+\infty.
\end{array}
\label{pt_boundary}
\end{eqnarray}
The QNM frequencies are the values of $\omega$ for which these two solutions become linearly dependent, or equivalently the zeros of their Wronskian~\cite{agr-qnm-review-02},
\begin{eqnarray}
W(\omega)\equiv W(g,f)
=g(\omega,x)f'(\omega,x)-f(\omega,x)g'(\omega,x)=0,
\label{pt_Wronskian}
\end{eqnarray}
where $'\equiv d/dx$.
In the exterior region the outgoing solution is exactly $g=e^{i\omega x}$.
The Wronskian may therefore be evaluated immediately outside the discontinuity, and the QNM condition becomes
\begin{equation}
W(\omega)
=e^{i\omega x_c}
\left[f'(\omega,x_c)-i\omega f(\omega,x_c)\right]=0.
\label{eq:truncated-Wronskian-condition}
\end{equation}
All information about the spectrum is consequently contained in the horizon-ingoing solution and its derivative at the interface.

Eq.~\eqref{eq:truncated-Wronskian-condition} also explains why the leading asymptotic waveform is insufficient for the present problem.
When $f$ is decomposed at large $x$ into outgoing and incoming components, its leading outgoing component is proportional to the same function $e^{i\omega x}$ as $g$ and hence makes no contribution to their Wronskian.
The first nonvanishing outgoing contribution comes from the next order in the large-radius expansion and must be compared with the leading incoming component.
These terms are derived in Sec.~\ref{sec3} from the confluent-Heun and Coulomb-wave representations.
Their amplitudes depend on the renormalized angular momentum $\nu$, whose high-frequency behavior is established in Sec.~\ref{sec4}.
Subsequently, the resulting balance is imposed in Sec.~\ref{sec5} to determine the asymptotic QNM sequence.

\section{Asymptotic wave function far away from the black hole}\label{sec3}

Although the mathematical details are considerably more involved in the present case, the derivation follows a rather straightforward strategy based on series expansion that is well established in the literature~\cite{agr-qnm-020, agr-qnm-024, agr-qnm-025, agr-qnm-046, agr-qnm-057, zmath-special-function-26, agr-qnm-026, agr-qnm-035, zmath-special-function-27, zmath-special-function-28, zmath-special-function-29, zmath-special-function-30}.
Starting from an analytic waveform $f(\omega, x)$ that is regular and purely ingoing at the horizon, one evaluates its asymptotic form far from the black hole.
This asymptotic form can then be used to derive a closed-form spectral condition by imposing an appropriate junction condition, typically expressed through the vanishing of a Wronskian, whose roots determine the QNM frequencies~\cite{agr-qnm-Poschl-Teller-06, agr-qnm-Poschl-Teller-07, agr-qnm-Poschl-Teller-16, agr-qnm-instability-055, agr-qnm-instability-065, agr-qnm-076}.
In what follows, we adopt the notation used in earlier studies~\cite{agr-qnm-Poschl-Teller-16, agr-qnm-instability-055}.

To assess the asymptotic high overtones, the primary goal of the present section is to show that the horizon-ingoing radial wave function has the asymptotic form
\begin{equation}
f(\omega,x)\to \left[C+\Delta C+O(x^{-2})\right] e^{+i\omega x} + \left[D+O(x^{-1})\right] e^{-i\omega x} ,
\label{eq:nlo-wave}
\end{equation}
as $x\to+\infty$.
Apparently, the coefficients $C$ and $\Delta C$ are the leading-order and next-to-leading-order contributions to the outgoing wave, whereas $D$ is associated with the incoming wave.
They are themselves complicated functions of frequency and the parameters of the underlying compact object.
The hope is to extract the most dominant behavior from these functions in the asymptotic region where $\mathrm{Re}\omega \to \infty$ and, with some luck, one can find some universal properties of such QNMs.

Fiziev pointed out~\cite{agr-qnm-046} that for the Regge-Wheeler effective potential, the horizon-normalized solution $f$ possesses the following exact confluent-Heun representation
\begin{equation}
\begin{aligned}
f(\omega,x)= y^{s+1}e^{-i\varpi y_*}
\operatorname{HeunC}\left(2i\varpi,-2i\varpi,2s,-2\varpi^2, 2\varpi^2+s^2-{L};\,z\right) ,
\end{aligned}
\label{eq:heun-sol}
\end{equation}
where one introduces
\begin{equation}
y=\frac{r}{r_h}, \qquad \varpi=r_h \omega, \qquad y_*=\frac{x}{r_h}=y+\ln(y-1), \qquad z=1-y,
\label{eq:vars}
\end{equation}
and in the standard HeunC parameter order, the five confluent-Heun parameters read
\begin{equation}
\alpha=2i\varpi, \qquad \beta=-2i\varpi, \qquad \gamma=2s, \qquad \delta=-2\varpi^2,
\qquad \eta=2\varpi^2+s^2-L,
\label{eq:hd-Heun-pars}
\end{equation}
and
\begin{equation}
L=\ell(\ell+1).
\label{eq:defs}
\end{equation}

Before presenting the technical details, a few comments are in order.
The confluent Heun solutions relevant here~\cite{book-methods-mathematical-physics-NIST} can be represented by bilateral expansions in Gauss hypergeometric functions or Coulomb wave functions.
These methods were developed by Leaver~\cite{agr-qnm-020} and subsequently elaborated by Mano, Suzuki, and Takasugi, among others~\cite{agr-qnm-024, agr-qnm-025, agr-qnm-043, zmath-special-function-26, agr-qnm-026, agr-qnm-035, zmath-special-function-27, zmath-special-function-28, zmath-special-function-29, zmath-special-function-30, agr-qnm-075}.
Compared with treatments of the modified P\"oschl-Teller effective potential~\cite{agr-qnm-Poschl-Teller-06, agr-qnm-Poschl-Teller-07, agr-qnm-Poschl-Teller-16, agr-qnm-instability-055, agr-qnm-instability-065}, the principal challenge lies in properly \emph{matching} the horizon-ingoing solution in Eq.~\eqref{eq:heun-sol} to a representation with explicit incoming and outgoing asymptotics at spatial infinity.
For generic parameters $a$ and $b$, the Kummer confluent hypergeometric function ${}_1F_1(a;b;z)$ is entire in $z$.
This means that it is analytic throughout the complex plane, so its Taylor series about $z=0$ converges to the function for every complex $z$.
The Kummer function also appears in the definition of the regular Coulomb wave functions.
However, one cannot assume that the plane-wave behavior at spatial infinity [$g(\omega, x)=e^{i\omega x}$] can be obtained simply by extracting the asymptotic behavior of the individual hypergeometric functions and summing the results in the bilateral expansion.
In other words, the bilateral expansion in the Kummer confluent hypergeometric functions ${}_1F_1$ does not by itself resolve this connection problem.
This reflects a subtlety concerning the convergence and large-radius behavior of the complete bilateral series~\cite{zmath-special-function-29, zmath-special-function-30}.
Specifically, the continued-fraction condition selects a coefficient sequence minimal in both summation directions, ensuring convergence in the appropriate domain, but does not by itself justify interchanging the bilateral sum with the limit to spatial infinity~\cite{zmath-special-function-08,agr-qnm-024,agr-qnm-025,agr-qnm-075}.
Matching is performed in a common domain of convergence of the horizon-based and Coulomb-wave representations.
In practice, this goal is achieved through the following procedure.
First, the Gauss linear transformation formula decomposes the horizon-based expansion into two branches, which can be matched, up to proportionality constants, to the corresponding Coulomb-wave series by reorganizing the resulting double sums~\cite{agr-qnm-024, agr-qnm-025, zmath-special-function-27, agr-qnm-review-07, agr-qnm-075}.
The regular Coulomb functions are then decomposed into incoming and outgoing components, allowing the corresponding wave amplitudes to be extracted~\cite{agr-qnm-020,agr-qnm-025,zmath-special-function-29}.
The usefulness of matching the hypergeometric and Coulomb-wave expansions lies in the fact that, although the transformed Gauss functions admit convergent inverse-radius expansions, their asymptotics at fixed summation index do not directly yield the plane-wave asymptotics of the complete solution.
This behavior is encoded collectively in the bilateral sum and becomes explicit in the Coulomb-wave representation, with due attention to its convergence domain~\cite{agr-qnm-025, zmath-special-function-30}.

The renormalized angular momentum $\nu$, which enters almost all the amplitudes derived below, is introduced by the bilateral expansion itself and defined by Eq.~\eqref{eq:nu-equation} on the branch Eq.~\eqref{eq:nu-branch}.
To be specific, the confluent Heun function in Eq.~\eqref{eq:heun-sol}, with the parameters Eq.~\eqref{eq:hd-Heun-pars}, is expanded as~\cite{agr-qnm-024, agr-qnm-075}
\begin{equation}
\operatorname{HeunC}\left(\alpha,\beta,\gamma,\delta,\eta;\,z\right)
=\frac{1}{S_0^\nu}\sum_{n=-\infty}^{\infty}a_n^{(\nu)}\,
{}_2F_1\left(n+\nu+1+s-i\varpi,\,-n-\nu+s-i\varpi;\,1-2i\varpi;\,z\right) ,
\label{eq:nu-bilateral}
\end{equation}
where the coefficients $a_n^{(\nu)}$ obey the three-term recurrence relation Eq.~\eqref{eq:recurrence}, and the constant $S_0^\nu$ given by Eq.~\eqref{eq:S0} normalizes the solution at the horizon.
Since $\nu$ does not appear in the radial equation, it is fixed by the requirement that $a_n^{(\nu)}$ is the minimal solution of the recurrence relation in both directions, $n\to+\infty$ and $n\to-\infty$, so that the bilateral series converges~\cite{zmath-special-function-08, agr-qnm-024, agr-qnm-025}.
Inserting the two continued fractions that follow from this requirement into the $n=0$ member of the recurrence relation, one obtains the transcendental equation Eq.~\eqref{eq:nu-equation} for $\nu$, given in Appx.~\ref{appA}.
The recurrence relation depends on $n$ and $\nu$ only through $n+\nu$, and the hypergeometric functions in Eq.~\eqref{eq:nu-bilateral} are invariant under $n+\nu\to-n-\nu-1$.
Therefore, the roots of Eq.~\eqref{eq:nu-equation} come in families related by $\nu\to\nu+1$ and $\nu\to-\nu-1$, which merely relabel the same series.
In practice, we adopt the branch connected continuously to the static limit, namely, $\nu\to\ell$ as $\varpi\to 0$, as in Eq.~\eqref{eq:nu-branch}.
In general, $\nu$ is complex~\cite{agr-qnm-043}, and it is a function of $\varpi$, $s$, and $\ell$ only, independent of the boundary condition at the discontinuity.

After some algebra, we derive the specific forms of $C$, $\Delta C$, and $D$ in Eqs.~\eqref{eq:C-amplitude},~\eqref{eq:DeltaC-amplitude}, and~\eqref{eq:D-amplitude} in Appx.~\ref{appA}.
We relegate the details of the derivation and, inclusively, the matching process and its generalization to next-to-leading-order contributions, to Appxs.~\ref{appB} and~\ref{appC}.
As it turns out, the next-to-leading-order contribution involves the calculation of some {\it moments} of the minimal bilateral sequence.
The convergence of the series and the obtained waveforms are discussed in Appx.~\ref{appD}.

\section{Monodromy and the relation between the renormalized angular momentum and frequency}\label{sec4}

Given the asymptotic waveforms, in this section, we proceed to show a relation between the renormalized angular momentum and frequency at the large frequency limit~\cite{agr-qnm-077}, by using the monodromy analysis~\cite{agr-qnm-monodromy-04, agr-bh-superradiance-14, agr-qnm-monodromy-25, agr-qnm-monodromy-26, agr-qnm-monodromy-29, agr-qnm-monodromy-30, agr-qnm-monodromy-31, agr-qnm-monodromy-32, agr-qnm-monodromy-33, agr-qnm-monodromy-35, agr-qnm-monodromy-48}.
Here, $\nu$ is the renormalized angular momentum introduced in Sec.~\ref{sec3}, namely, the root of Eq.~\eqref{eq:nu-equation} on the branch Eq.~\eqref{eq:nu-branch}, which is defined for a generic complex frequency and does not involve the QNM boundary condition.
The following relation will be the central piece for determining the asymptotic high overtones
\begin{equation}
 \nu=i\varpi+c, \label{eq:nu-statement}
\end{equation}
where
\begin{equation}
 c=c_{s\ell}(\varpi)=O(1) .\label{eq:c-statement}
\end{equation}
In particular, the residual $c$ is complex and frequency dependent.
As it turns out, $\nu$ and $\varpi$ are readily related to the monodromy exponents at spatial infinity and the horizon and therefore a properly chosen contractible contour naturally furnishes a relation between these two quantities given by Eq.~\eqref{eq:nu-statement}.
Moreover, we demonstrate that the size and the branch of $c$ can be controlled.

When expressed in terms of the radial coordinate $y$, it is straightforward to show that the master equation Eq.~\eqref{pt_homo_eq} can be rewritten as
\begin{equation}
 y^2(y-1)^2 \Phi''+y(y-1)\Phi'
 +\left[\varpi^2y^4-Ly(y-1)-(1-s^2)(y-1)\right]\Phi=0 .
\label{eq:nu-radial}
\end{equation}
Eq.~\eqref{eq:nu-radial} has regular singular points at the origin $y=0$ and the horizon $y=1$, as well as an irregular singular point at the spatial infinity $y=\infty$.

\begin{figure}[ht]
    \centering
    \begin{minipage}{0.4\textwidth}
        \centering
        \includegraphics[width=0.9\textwidth]{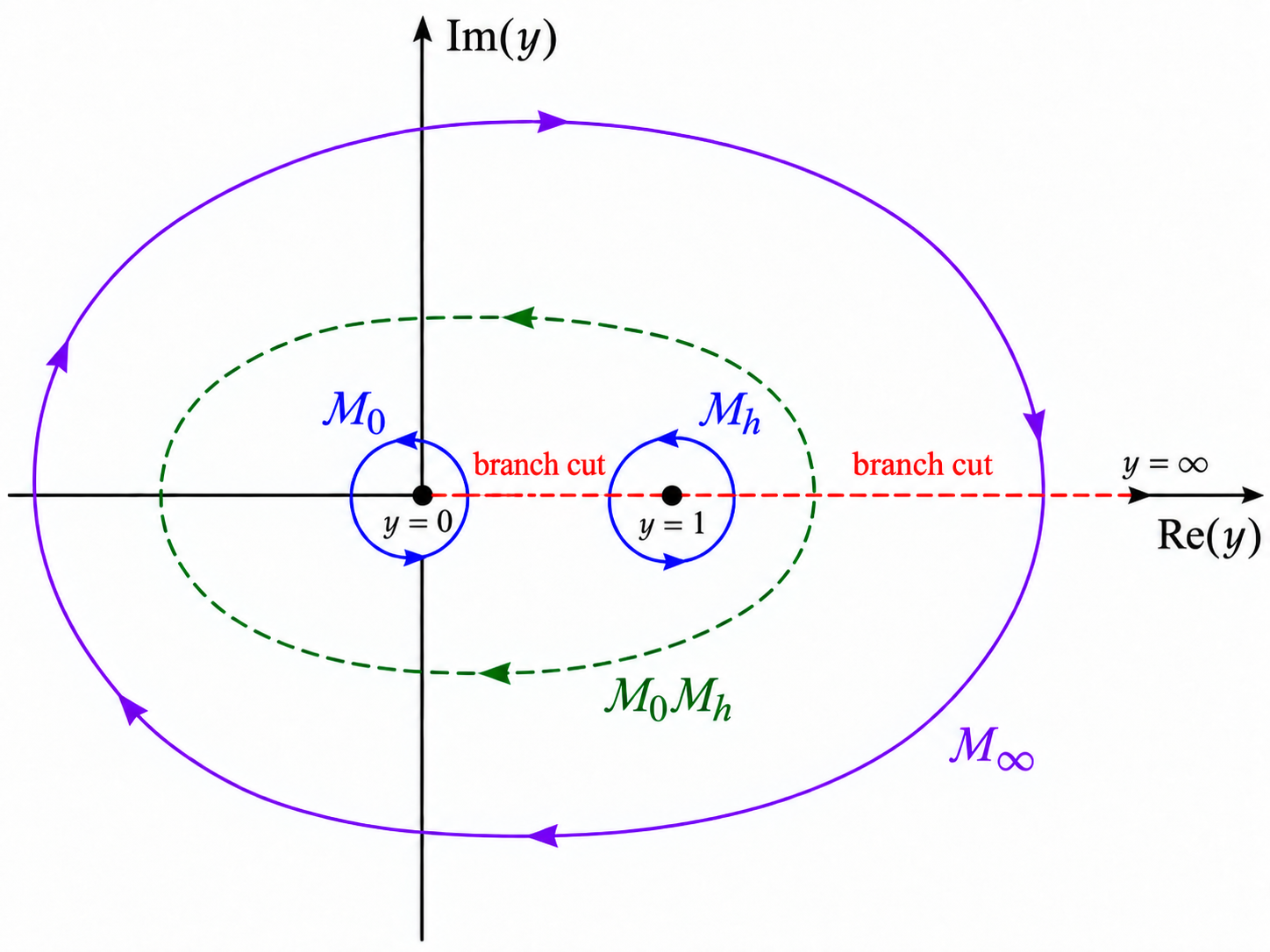}
    \end{minipage}
    \begin{minipage}{0.4\textwidth}
        \centering
        \includegraphics[width=0.9\textwidth]{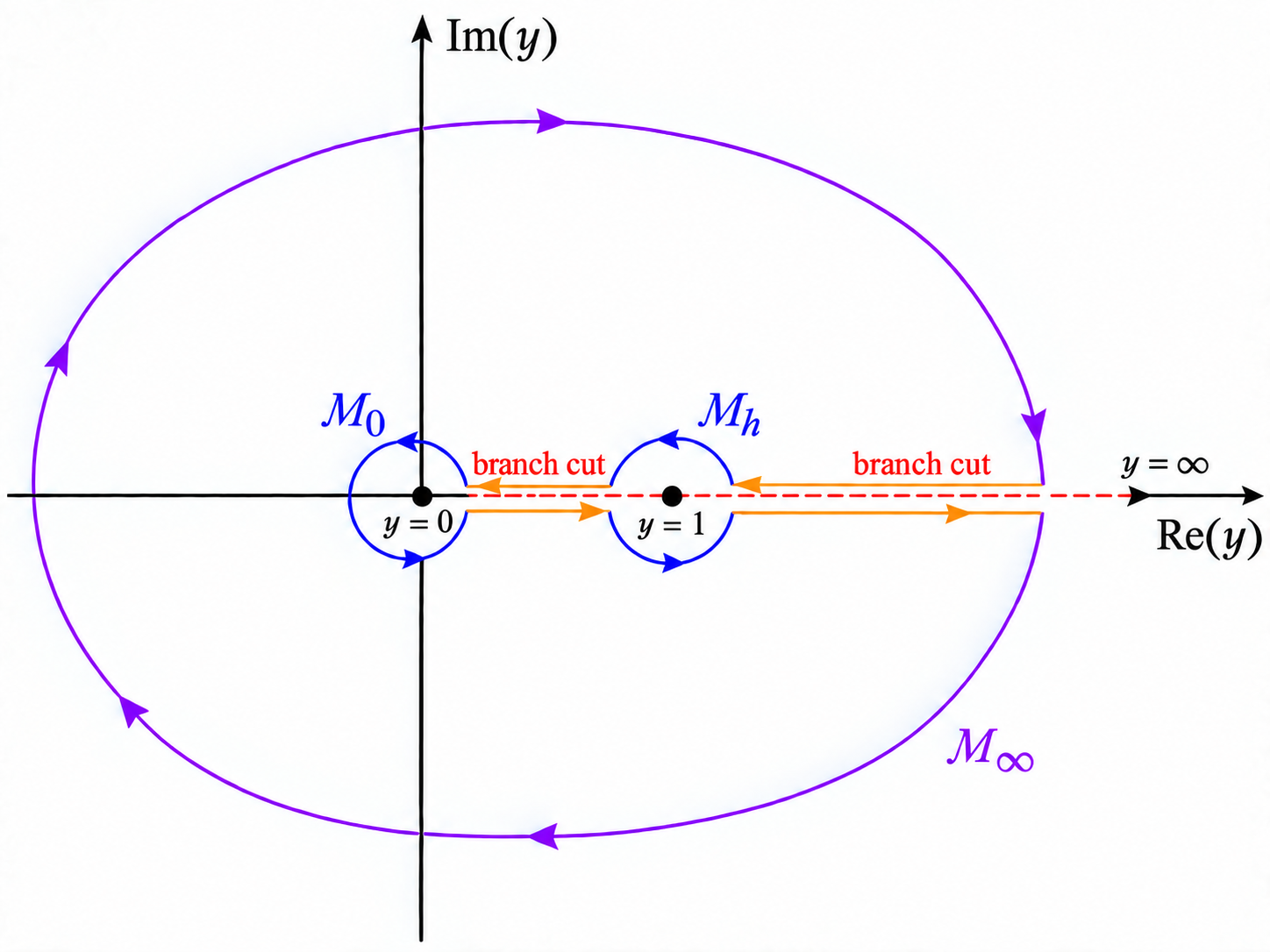}
    \end{minipage}
\caption{Contour of the integration utilized for the monodromy method.
$\mathcal M_0$ and $\mathcal M_h$ are represented by blue solid curves, which are infinitesimal counterclockwise circles around the origin and the horizon.
$\mathcal M_\infty$ is indicated by the purple large circle, in the clockwise direction.
To be more specific, one places a branch cut connecting the origin and the horizon and another one connecting the horizon and spatial infinity, both indicated by the red dashed lines.
Left: $\mathcal M_0$ and $\mathcal M_h$ can be viewed to be combined into the contour $\mathcal M_0\mathcal M_h$ in green dashed curve.
Right: the branch cuts can be avoided during the deformation by traversing immediately above and below them.}
\label{fig_contour_Monodromy}
\end{figure}

To simplify the discussion, suppose a solution to Eq.~\eqref{eq:nu-radial} has a branch cut that connects the origin and the horizon, while another branch cut connects the horizon and spatial infinity.
Reminiscent of Motl and Neitzke's approach, the monodromy method picks out a contour that encircles the origin and then the horizon and subsequently encircles spatial infinity.
Meanwhile, the contour should avoid intersecting any of the branch cuts mentioned above.
An illustration is shown in Fig.~\ref{fig_contour_Monodromy}.

Since a general solution of Eq.~\eqref{eq:nu-radial} consists of two independent functions $\Psi_1$ and $\Psi_2$ with different monodromies, the monodromies are represented by a two-by-two matrix.
It is noted that the matrix formalism is different from Motl and Neitzke's treatment, since in~\cite{agr-qnm-monodromy-04} the authors consider a particular waveform which is incoming at the horizon and outgoing at spatial infinity.
Here, we consider an incoming waveform at the horizon for an arbitrary frequency which possesses a large real part, and the boundary condition for QNMs is not explicitly imposed.
Given the above fixed path, we denote the monodromies around the origin, horizon, and spatial infinity, respectively, by $\mathcal M_0$, $\mathcal M_h$, and $\mathcal M_\infty$.
In practice, the above quantities must be calculated by choosing a common base point.

In what follows, for a solution $a_1\Psi_1+a_2\Psi_2$, we adopt the matrix convention for its amplitude column
\bqn
(a_1, a_2)^T \to (\widetilde a_1, \widetilde a_2)^T=\mathcal M (a_1, a_2)^T ,
\eqn
after a rotation around a singularity.
It is straightforward to show that the corresponding Wronskian (determinant) of the wavefunctions, where derivatives are carried out in $y$, denoted by $W_y$, $\widetilde W_y$, satisfy
\bqn
\widetilde W_y = W_y \det \mathcal M .
\eqn

Now, if the Wronskians were defined in terms of the tortoise coordinate $x$ or $y_*$ as in Eq.~\eqref{pt_Wronskian}, since $\Psi_1$ and $\Psi_2$ are independent solutions, Abel's formula implies the Wronskian is a non-zero constant.
Because analytic continuation of wavefunctions implies analytic continuation of the Wronskian, as a constant the Wronskian remains unchanged so that we have
\bqn
\det \mathcal M = 1.\label{eq:det-M}
\eqn
However, these Wronskians are defined in terms of $y$, and fortunately, we can show they are related to Eq.~\eqref{pt_Wronskian} by
\bqn
W_y = \frac{y}{y-1} W_{y_*} = \frac{r_h y}{y-1}W .
\eqn
As it is a single valued analytic function, for any closed-loop avoiding the singularities, we still have Eq.~\eqref{eq:det-M}.

In our particular case, the radial equation possesses only three singular points, namely, the origin, the horizon, and spatial infinity, and the contour described above encircles each of them once.
As the complex plane with one point at infinity added is topologically a two-dimensional sphere, the contour is contractible.
In other words, it can be continuously deformed into a point, and therefore~\cite{agr-qnm-monodromy-25, agr-qnm-monodromy-26} 
\begin{equation}
 \mathcal M_0\mathcal M_h\mathcal M_\infty=1 ,
 \label{eq:nu-loop-relation}
\end{equation}
where we note while $\mathcal M_0$ and $\mathcal M_h$ are defined in the counterclockwise direction, $\mathcal M_\infty$ is defined in the clockwise direction.

For the remainder of this paper, we adopt the notations
\begin{equation}
 \Theta=e^{2\pi i\nu}, \qquad \zeta=e^{2\pi\varpi}, \qquad \chi=e^{2\pi is},
 \qquad q=\Theta\zeta=e^{2\pi i c} .
 \label{eq:nu-Theta-zeta-q}
\end{equation}

Let us first evaluate the monodromy at spatial infinity associated with the contour $\mathcal M_\infty$.
As shown in Eqs.~\eqref{eq:hd-H-split},~\eqref{eq:hd-hyp-pow-class}, and~\eqref{eq:cv-common-annulus}, the two bilateral branches constructed in Appx.~\ref{appB} carry the common fractional powers $\hat z^{\,\nu-s+i\varpi}$ and $\hat z^{\,-\nu-1-s+i\varpi}$, respectively, while multiplying some single-valued convergent Laurent series for $|y|>1$.
One notes that the two terms on the r.h.s. of Eqs.~\eqref{eq:hd-H-split} furnish two independent solutions of the confluent Heun equation, which lead to a diagonalized monodromy matrix $\mathcal M_\infty$ with the eigenvalues $\Theta^{\mp1}$
\bqn
\Lambda_{\infty} = \operatorname{diag}\left(\Theta^{-1},\Theta\right) .\label{eq:Lambda-inf}
\eqn
Different from the other two loops, it is worth noting that the result Eq.~\eqref{eq:Lambda-inf} is radius independent.
However, the two columns of the matrix do not correspond to either the incoming or the outgoing solutions.
To be specific, even for the given incoming wave $f$, the related combination coefficients are rather involved.
Fortunately, it is not difficult to realize that these combination coefficients can be effectively accounted for by a similarity transformation $K \in SL(2,\mathbb{C})$, so that the Wronskian of the transformed basis remains unchanged.
We have
\bqn
\mathcal M_\infty = K^{-1} \Lambda_{\infty} K ,
\eqn
under which the trace of the monodromy matrix remains unchanged.

Therefore, taking trace of Eq.~\eqref{eq:nu-loop-relation}, we have
\begin{equation}
 \operatorname{tr}\left(\mathcal M_\infty^{-1}\right) 
 =\operatorname{tr}\left(\Lambda_\infty^{-1}\right)
 =\Theta+\Theta^{-1} = 2\cos(2\pi\nu)
 =\operatorname{tr}\left(\mathcal M_0\mathcal M_h\right) .
 \label{eq:nu-trace}
\end{equation}
We note that Eq.~\eqref{eq:nu-trace} determines $\nu$ only modulo integer shifts $\nu\to \nu+1$ and the reflections $\nu\to -\nu$.

Now, let us turn to the other two regular singular points.
When turning into the radial variable $y$, the emerging physical prefactor $\left[y/(y-1)\right]^{i\varpi}$ in Eq.~\eqref{eq:hd-phys-C-sum} has zero net winding on a loop enclosing both finite singularities.
Near the horizon, the asymptotic waveforms read
\bqn
h_\pm\sim e^{\pm i \omega x}=e^{\pm i \varpi y}(y-1)^{\pm i\varpi} .
\eqn
A sufficiently small loop around $y=1$ has
\begin{equation}
 \Delta\arg (y-1)=2\pi,
\end{equation}
thus we obtain
\begin{equation}
 h_{\pm}\to  e^{\mp 2\pi \varpi}h_{\pm} .
 \label{eq:motl-horizon-multipliers}
\end{equation}
Subsequently, the monodromy matrix gives
\begin{equation}
 \mathcal M_h=\operatorname{diag}\left(e^{-2\pi\varpi},e^{2\pi\varpi}\right)\equiv\operatorname{diag}\left(\zeta^{-1},\zeta\right) ,
 \label{eq:nu-horizon}
\end{equation}
where we have used the shorthand $\zeta=e^{2\pi\varpi}$ of Eq.~\eqref{eq:nu-Theta-zeta-q}, since the same factor enters the trace relation below and the amplitude ratio $D/C$ in Sec.~\ref{sec5}.

At the origin, following Motl and Neitzke~\cite{agr-qnm-monodromy-04}, one considers the limit $y\to 0$ and $\omega y\to \infty$.
Accordingly we set
\begin{equation}
 X=y_*+i\pi=y+\log(1-y)=-\frac{y^2}{2}-\frac{y^3}{3}+O(y^4),\label{eq:motl-origin-coordinate}
\end{equation}
so that $X=0$ at the origin and $dX/dy=dy_*/dy$.
Taking $(-2 X)^{1/2}\sim y$ on the chosen branch, the Regge-Wheeler effective potential is governed by the factor
\begin{equation}
\frac{s^2-1}{4 X^2}
 +O\!\left(| X|^{-3/2}\right) ,
 \label{eq:motl-origin-potential}
\end{equation}
and the master equation reduces to
\begin{equation}
 \left[\frac{d^2}{dX^2} +\varpi^2-\frac{s^2-1}{4X^2}\right]\phi(X)=0 ,
 \label{eq:motl-origin-reduced}
\end{equation}
whose independent solutions and general solution are therefore (cf. Eqs.~(15) of~\cite{agr-qnm-monodromy-04})
\begin{equation}
 \phi_{\pm}(X)=\sqrt{\varpi X}\,J_{\pm s/2}(\varpi X), \qquad \phi=A_+\phi_{+}+A_-\phi_{-},
 \label{eq:motl-origin-solutions}
\end{equation}
where $A_\pm$ are independent of the radial coordinate, and the Bessel functions $J_{\pm s/2}$ solve the reduced equation exactly.

A few comments are in order.
First, the solution of the approximate master equation Eq.~\eqref{eq:motl-origin-reduced} must be interpreted in the context that $X\ll 1$ and $\varpi X \gg 1$, which was first elaborated in~\cite{agr-qnm-monodromy-04}.
In other words, while $X$ is small enough, the argument of the Bessel function is large enough, $\varpi X\sim \omega x$, such that it attains the asymptotic spatial region.
Second, in the normalized tortoise coordinate $y_*$, the singularity at the origin $y=r=0$ is located at $y_*=-i\pi$, while the horizon and the spatial infinity correspond to, respectively, $y_*=\mp \infty$.
Subsequently, the coordinate $X$ is shifted by $i\pi$, and the solution Eq.~\eqref{eq:motl-origin-solutions} can be interpreted~\cite{agr-qnm-monodromy-25} as a one-dimensional scattering process between the horizon and spatial infinity against the regular singularity at $X=0$.
For the local monodromy, continue around a full counterclockwise loop enclosing $y=0$.
Eq.~\eqref{eq:motl-origin-coordinate} implies that a sufficiently small loop has
\begin{equation}
 \Delta\arg y=2\pi,
 \qquad \Delta\arg X=4\pi.
 \label{eq:motl-origin-winding}
\end{equation}
Using the analytic continuation identities~\cite{book-methods-mathematical-physics-NIST}
\bqn
J_\alpha(\xi e^{ki\pi}) = e^{ki\alpha\pi} J_\alpha(\xi) ,\qquad k\in\mathbb{Z} ,\label{eq:bessel-id}
\eqn
we obtain
\begin{equation}
 \phi_{\pm}\to  e^{\pm2\pi is}\phi_{\pm}.
 \label{eq:motl-origin-multipliers}
\end{equation}
Intuitively, this seems to indicate the monodromy matrix
\bqn
\Lambda_0 = \operatorname{diag}\left(e^{2\pi is},e^{-2\pi is}\right)\equiv\operatorname{diag}\left(\chi,\chi^{-1}\right) ,\label{eq:Lambda-origin}
\eqn
where $\chi=e^{2\pi is}$ as defined in Eq.~\eqref{eq:nu-Theta-zeta-q}.
For the integer spins $s=0,1,2$ of the Regge-Wheeler equation, one has $\chi=1$, so that Eq.~\eqref{eq:Lambda-origin} reduces to the identity matrix.
The consequences of this degeneracy are discussed below Eq.~\eqref{eq:c-strong2}.

The two independent solutions constructed via Eq.~\eqref{eq:motl-origin-solutions} have to be recombined via a similarity transformation.
Let us assume
\bqn
\mathcal M_0 = P_f \Lambda_0 P_f^{-1},\label{eq:M-origin-error}
\eqn
where
\bqn
P_f = \begin{pmatrix}
p & u \\
v & t
\end{pmatrix}.
\eqn
Inserting Eqs.~\eqref{eq:nu-horizon},~\eqref{eq:Lambda-origin}, and~\eqref{eq:M-origin-error} into Eq.~\eqref{eq:nu-trace}, we find
\bqn
\operatorname{tr}\left(\mathcal M_0\mathcal M_h\right) = \zeta\chi + \zeta^{-1}\chi^{-1} - pt\left(\zeta-\zeta^{-1}\right)\left(\chi-\chi^{-1}\right) ,
\eqn
and therefore
\bqn
\cos 2\pi\nu = \cosh(2\pi\varpi)\cos(2\pi s) + i(1-2pt)\sinh(2\pi\varpi)\sin(2\pi s) .\label{eq:nu-cos-error}
\eqn
For integer spins, the above relation simplifies to 
\bqn
\cos 2\pi\nu = \cosh(2\pi\varpi) ,\label{eq:nu-trace-error}
\eqn
and therefore
\begin{equation}
\nu  = i\varpi + c ,\tag{\ref{eq:nu-statement}}
\end{equation}
where
\bqn
c \in \mathbb{Z} .\label{eq:c-strong}
\eqn
For half-integer spins, Eq.~\eqref{eq:nu-cos-error} simplifies to 
\bqn
\cos 2\pi\nu = -\cosh(2\pi\varpi) ,\label{eq:nu-trace-error2}
\eqn
and for Eq.~\eqref{eq:nu-statement},
\begin{equation}
c \in \mathbb{Z}+\frac12 .\label{eq:c-strong2}
\end{equation}
When compared against numerical calculations (cf. Appx.~\ref{appE}), Eq.~\eqref{eq:c-strong} or~\eqref{eq:c-strong2} is not satisfied, but serves as a reasonable approximation.

In fact, the numerical deviation stems from an oversight in Eq.~\eqref{eq:Lambda-origin}.
For integer spins $s\in\{0,1,2\}$, both eigenvalues of $\mathcal M_0$ equal one and become degenerate.
As a result, unlike $\mathcal M_h$ and $\mathcal M_\infty$, whose two eigenvalues are distinct, $\mathcal M_0$ is not necessarily diagonalizable, but unipotent.
To be specific, in agreement with Eqs.~\eqref{eq:Lambda-origin} and~\eqref{eq:M-origin-error} we still have
\bqn
\operatorname{tr}\mathcal M_0=\operatorname{tr}\Lambda_0 = 2\cos 2\pi s = 2,
\qquad \operatorname{det}\mathcal M_0=\operatorname{det}\Lambda_0=1  .\label{eq:condition-unipotent}
\eqn
However, 
\begin{equation}
 \mathcal M_0=I+N, \label{eq:M-origin}
\end{equation}
where
\begin{equation}
 N=\begin{pmatrix}\Delta&b_0\\ d_0&-\Delta\end{pmatrix},
 \label{eq:nu-N}
\end{equation}
satisfying $N\ne 0$ and
\bqn
N^2=0,
\eqn
thus
\bqn
\Delta^2+b_0d_0=0 ,
\eqn
and the condition Eq.~\eqref{eq:condition-unipotent} is satisfied.

Substituting Eqs.~\eqref{eq:nu-horizon} and~\eqref{eq:nu-N} into Eq.~\eqref{eq:nu-trace} gives the correct relation
\begin{equation}
 \operatorname{tr}\left(\mathcal M_0\mathcal M_h\right)=2\cos(2\pi\nu)=(1-\Delta)\zeta+(1+\Delta)\zeta^{-1},\label{eq:nu-trace-M0Mh}
\end{equation}
and therefore
\begin{equation}
 \cos 2\pi\nu=\cosh(2\pi\varpi)-\Delta\sinh(2\pi\varpi) .
 \label{eq:nu-trace-delta}
\end{equation}
Comparing Eq.~\eqref{eq:nu-trace-delta} with Eq.~\eqref{eq:nu-trace-error}, the above result contains a correction governed by a single complex number $\Delta=N_{11}$, which implies that Eq.~\eqref{eq:nu-cos-error} inadequately treats a divergent product $pt\sim 1/\sin 2\pi s$.
This degeneracy subtlety arises because monodromy exponents determine merely eigenvalues of the underlying matrix, but {\it not} eigenvectors.

Apparently, if $\Delta$ is a moderate function in frequency, the correction owing to Eq.~\eqref{eq:nu-trace-delta} is not significant.
This is because at the limit $\mathrm{Re}\varpi \gg 1$, $\cosh(2\pi\varpi)\sim \sinh(2\pi\varpi)$, Eq.~\eqref{eq:nu-trace-delta} gives rise to a controlled correction to Eq.~\eqref{eq:c-strong}.
Indeed, numerical calculations confirm this assertion and the verification is carried out and delegated to Appx.~\ref{appE}.

As a matter of fact, one can proceed further and make use of the asymptotic results Eq.~\eqref{eq:motl-origin-solutions} to evaluate the Stokes leakage multipliers and subsequently evaluate $\Delta$ explicitly.
To establish the connection across the anti-Stokes line in the complex plane, we relate the local solutions near the origin to the asymptotic plane waves propagating at spatial infinity. 
Because spatial infinity ($y=\infty$) is an irregular singular point, the asymptotic solutions undergo the Stokes phenomenon~\cite{zmath-special-function-12, zmath-special-function-22, zmath-special-function-23}. 
We represent a wave state $\Psi$ by its amplitude column in the ordered basis of outgoing and incoming plane waves, $(\phi^{\text{out}}, \phi^{\text{in}})\propto (e^{i\varpi X}, e^{-i\varpi X})$. 
The monodromy matrix at infinity, $\mathcal{M}_\infty$, is constructed via the Birkhoff factorization as a sequential product of a formal kinematic phase shift and Stokes jump matrices~\cite{zmath-special-function-12, zmath-special-function-13}:
\begin{equation}
 \mathcal M_\infty=M_fS_1S_2,
\end{equation}
where
\begin{equation}
 M_f=\operatorname{diag}(\zeta,\zeta^{-1}),
\end{equation}
accounts for the analytical phase shift $y_* \to y_* - 2\pi i$ of the asymptotic plane waves $e^{\pm i\varpi y_*}$, and
\begin{equation}
 S_1=\begin{pmatrix}1&\sigma\\0&1\end{pmatrix}, \qquad S_2=\begin{pmatrix}1&0\\\rho&1\end{pmatrix}.
\end{equation}
Physically, the roles of $S_1$ and $S_2$ can be understood from their action on a pure wave state. 
To be specific, acting with $S_1$ on a purely incoming state $\Psi = (0, 1)^T$ gives $S_1(0,1)^T=(\sigma,1)^T$.
In other words, part of the incoming wave leaks into an outgoing wave, with the amplitude $\sigma$. 
Therefore, $\sigma$ is the incoming-to-outgoing leakage coefficient. 
Conversely, acting with $S_2$ on a pure outgoing state gives $S_2(1,0)^T=(1,\rho)^T$, which dictates the leakage $\rho$ of the outgoing wave into the incoming wave. 
Carrying out the matrix multiplication, one obtains
\begin{equation}
 \mathcal M_\infty^{(X)} =
 \begin{pmatrix}
 \zeta(1+\sigma\rho)&\zeta\sigma\\
 \zeta^{-1}\rho&\zeta^{-1}
 \end{pmatrix}.
\end{equation}
Since $X=y_*+i\pi$, the wave normalizations satisfy
\begin{equation}
 e^{\pm i\varpi X}
 =\zeta^{\mp1/2}e^{\pm i\varpi y_*}.
\end{equation}
Consequently, their amplitude columns are related by
\begin{equation}
 \mathbf a_*=\mathcal D_X\mathbf a_X,
 \qquad \mathcal D_X =\operatorname{diag}(\zeta^{-1/2},\zeta^{1/2}).
\end{equation}
In the physical wave basis $(e^{i\varpi y_*},e^{-i\varpi y_*})$, the monodromy matrix is therefore
\begin{equation}
 \mathcal M_\infty =\mathcal D_X\mathcal M_\infty^{(X)}\mathcal D_X^{-1} =
 \begin{pmatrix}
 \zeta(1+\sigma\rho)&\sigma\\
 \rho&\zeta^{-1}
 \end{pmatrix}.
 \label{eq:M_infty_explicit}
\end{equation}

Because the trace of the monodromy matrix is invariant under any basis transformation, we can equate 
\bqn
\operatorname{tr}(\mathcal{M}_\infty) = \zeta(1+\sigma\rho) + \zeta^{-1}
\eqn
to the trace evaluated in the local horizon basis Eq.~\eqref{eq:nu-trace-M0Mh}. 
By equating the two expressions, one finds a relation between the product of the leakage coefficients, $\sigma\rho$, and the local invariant $\Delta$ at the origin
\begin{equation}
\sigma\rho = -\Delta(1-\zeta^{-2}).
\label{eq:sigma_rho_Delta}
\end{equation}
Moreover, according to Eq.~\eqref{eq:Lambda-inf}, the eigenvalues of $\mathcal{M}_\infty$ are $\Theta = q\zeta^{-1}$ and $\Theta^{-1} = q^{-1}\zeta$. 
Substituting these eigenvalues into the trace relation, one obtains the following relation between $q$ and the Stokes multipliers
\begin{equation}
q^{-1} = 1 + \sigma\rho + (1-q)\zeta^{-2}.
\end{equation}
In the limit $\zeta \to \infty$, the above relation indicates that, once the Stokes leakage coefficients $\sigma$ and $\rho$ are known, both $\Delta$ and the asymptotic behavior of $q$ follow immediately.

To construct states that map to the asymptotic plane waves without spurious phase shifts, we define the local outgoing and incoming wave functions, $\phi_1$ and $\phi_2$. 
Using the algebraic definitions of the Hankel functions in terms of the local basis $\phi_{\pm}$ defined in Eq.~\eqref{eq:motl-origin-solutions}, we introduce the following combinations of $\phi_\pm$:
\begin{align}
\phi_1(\varpi X) &\equiv \sqrt{\frac{\pi}{2}} e^{i\frac{\pi}{4}(s+1)} \frac{\phi_-(\varpi X) - e^{-is\pi/2} \phi_+(\varpi X)}{i \sin(s\pi/2)} = \sqrt{\frac{\pi}{2}} e^{i\frac{\pi}{4}(s+1)} \sqrt{\varpi X} H_{s/2}^{(1)}(\varpi X) \sim e^{i\varpi X}, \label{eq:phi_out_def} \\
\phi_2(\varpi X) &\equiv \sqrt{\frac{\pi}{2}} e^{-i\frac{\pi}{4}(s+1)} \frac{\phi_-(\varpi X) - e^{is\pi/2} \phi_+(\varpi X)}{-i \sin(s\pi/2)} = \sqrt{\frac{\pi}{2}} e^{-i\frac{\pi}{4}(s+1)} \sqrt{\varpi X} H_{s/2}^{(2)}(\varpi X) \sim e^{-i\varpi X}, \label{eq:phi_in_def}
\end{align}
where the asymptotic behaviors of $\phi_1$ and $\phi_2$ map exactly to pure outgoing and incoming plane waves on the positive real $X$ axis.

To evaluate the Stokes leakage, we follow the rationale of Refs.~\cite{agr-qnm-WKB-08, agr-qnm-054}.
In Refs.~\cite{agr-qnm-WKB-08, agr-qnm-054}, the Stokes leakage across Stokes lines emanating from zeros is evaluated using the properties of Airy functions.
Here, in a similar fashion, an estimation can be achieved by exploiting the properties of Bessel functions.
Specifically, here we analytically continue the outgoing wave $\phi_1$ from the positive real axis to the negative real axis. 
For $\varpi$ that possesses a relatively small imaginary part, the real axes are very close to the anti-Stokes lines ($\operatorname{Im}(\varpi X) \approx 0$), where the wave states are purely oscillatory and well-defined. 
As the rotation starts, since $\varpi$ has a negative imaginary part, the variable $\varpi X$ sits right after the anti-Stokes line.
The analytic continuation corresponds to traversing the lower half-plane by rotating the coordinate as $X \to X e^{-i\pi}$. 
During this clockwise rotation, the contour crosses the \textit{Stokes line} located at the negative imaginary axis ($\arg (\varpi X) = -\pi/2$), which triggers the Stokes phenomenon and generates the primary part of the leakage, which can be understood via the notion of saddle point approximation~\cite{zmath-special-function-22, zmath-special-function-23}.
At the very end of the rotation, the variable $\varpi X$ crosses the anti-Stokes line, eventually locking in the leakage, right before it stops.

Applying the identity of the Bessel function Eq.~\eqref{eq:bessel-id} to the definition of the Hankel function, and taking into account $\sqrt{\varpi X e^{-i\pi}} = e^{-i\pi/2}\sqrt{\varpi X} = -i\sqrt{\varpi X}$, one has
\begin{equation}
\phi_1(\varpi X e^{-i\pi}) = -i e^{i\frac{\pi}{4}(s+1)} \left[ 2\cos\left(\frac{s\pi}{2}\right) e^{-i\frac{\pi}{4}(s+1)} \phi_1(\varpi X) + e^{-is\pi/2} e^{i\frac{\pi}{4}(s+1)} \phi_2(\varpi X) \right] ,
\end{equation}
which simplifies to
\begin{equation}
\phi_1(\varpi X e^{-i\pi}) = \phi_2(\varpi X) - 2i\cos\left(\frac{s\pi}{2}\right) \phi_1(\varpi X).
\end{equation}

In other words, by applying $X\to Xe^{-i\pi}$ to the outgoing wave
\begin{equation}
\phi^{\text{out}}\to \phi_1(\varpi X)\sim e^{i\varpi \left(Xe^{i 0}\right)} ,
\end{equation}
one finds
\begin{equation}
\phi_1(\varpi X e^{-i\pi}) 
\sim e^{i \varpi \left(Xe^{-i\pi}\right)} - 2i\cos\left(\frac{s\pi}{2}\right) e^{-i \varpi \left(Xe^{-i\pi}\right)}
\to \phi^{\text{out}} - 2i\cos\left(\frac{s\pi}{2}\right) \phi^{\text{in}}.\label{eq:leakage-rho}
\end{equation}
In this above process, the original pure outgoing wave is defined on the positive real axis. 
After the clockwise rotation on the negative real axis, the state decomposes into the outgoing wave and a newly generated incoming wave, whose arguments are defined on the negative real axis. 
When comparing against the form $(1, \rho)^T$ discussed above Eq.~\eqref{eq:M_infty_explicit}, the coefficient $- 2i\cos\left(\frac{s\pi}{2}\right)$ therefore gives the fraction of the outgoing wave that has leaked into the incoming branch after the crossing of the anti-Stokes line, located at $\mathrm{arg}\varpi X= -\pi$ in the lower-half complex plane. 
Therefore, we obtain the leakage coefficient:
\begin{equation}
\rho \approx -2i \cos\left(\frac{\pi s}{2}\right).
\end{equation}
Similarly, one has
\begin{equation}
\sigma \approx -{\rho}^* = \rho \equiv b_s. \label{eq:hf-bs}
\end{equation}

In this section we opt to interpret Eq.~\eqref{eq:leakage-rho} as a rotation of the variable $X$ in the complex plane crossing the corresponding anti-Stokes line.
However, as pointed out earlier, this relation can be equivalently understood as a scattering process.
Specifically, an incoming wave at the horizon is scattered to acquire a fraction of outgoing wave at spatial infinity.
Such an alternative viewpoint will be later adopted in Appx.~\ref{appF} to derive asymptotic behavior of the scattering amplitude.

Consequently, in the WKB high-frequency limit $|\zeta| \to \infty$, Eq.~\eqref{eq:sigma_rho_Delta} yields the local unipotent invariant:
\begin{equation}
\Delta \approx -\sigma\rho \approx 2 + 2\cos(\pi s).
\label{eq:Delta_approx}
\end{equation}

Now, we substitute Eq.~\eqref{eq:Delta_approx} into the trace condition Eq.~\eqref{eq:nu-trace-delta}, which relates the horizon to spatial infinity.
Since the hyperbolic functions share the dominant exponential behavior $\cosh(2\pi\varpi) \approx \sinh(2\pi\varpi) \approx \frac{1}{2} e^{2\pi\varpi}$, the trace reduces to
\begin{equation}
2\cos(2\pi\nu) \approx e^{2\pi\varpi}(1 - \Delta).
\end{equation}
By comparing against the form Eq.~\eqref{eq:nu-statement}, one finds
\begin{equation}
q^{-1} = e^{-2\pi i c} \approx 1 - \Delta \approx -(1 + 2\cos(\pi s)),
\label{eq:q_inverse_final}
\end{equation}
and
\begin{equation}
 c\longrightarrow
 \frac12+m+\frac{i}{2\pi}\log \left(1+2\cos(\pi s)\right),
 \qquad m\in\mathbb Z .
 \label{eq:nu-c-final}
\end{equation}
In particular, for the scalar and axial gravitational cases, $s=0$ and $s=2$, one has
\begin{equation}
 c\longrightarrow\frac12+m+\frac{i\log3}{2\pi}, \qquad q\longrightarrow-\frac13 .
 \label{eq:nu-c-s02}
\end{equation}
It is noted that Eq.~\eqref{eq:nu-statement} was recently established for Kerr black holes~\cite{agr-qnm-077} using the Nekrasov-Shatashvili function.
Here, in Eq.~\eqref{eq:nu-c-s02}, we acquired an exact form for the Schwarzschild case.

\section{Asymptotic quasinormal modes in a truncated potential}\label{sec5}

Now, we are in the position to evaluate the asymptotic behavior of high overtones.
Based on the strategy developed in~\cite{agr-qnm-Poschl-Teller-16, agr-qnm-instability-055}, to study the asymptotic QNMs in an effective potential with a discontinuity, one needs to extract the most dominant asymptotic form of the wavefunction to next-to-leading order.
For a truncated potential, where $g=e^{i\omega x}$ for $x\ge x_c$, the Wronskian between $f$ and $g$ can be evaluated at the point of discontinuity $x=x_c$.
Eq.~\eqref{pt_Wronskian} implies the cancellation between the two most dominant contributions:
\bqn
W(\omega)=\Delta W_1 +\Delta W_2 = 0. \label{WconTrunc}
\eqn
The first term $\Delta W_1$ comes from the leading-order contribution from the nonvanishing incoming wave, namely, 
\bqn
\Delta W_1 = \left.W(g, De^{-i\omega x})\right|_{x=x_c} \sim -2i\omega D ,
\eqn
where one notes that $C$ and $D$ are only functions of the frequency $\omega$ and black hole parameters.
The second term $\Delta W_2$ is attributed to the next-to-leading-order outgoing wave, namely, 
\bqn
\Delta W_2 = \left.W\left(g, \Delta Ce^{i\omega x}\right)\right|_{x=x_c} \sim -Ce^{2i\omega x_c}\frac{i\ell(\ell+1)}{2\omega r_c^2} .
\eqn
Subsequently, Eq.~\eqref{WconTrunc} gives
\bqn
e^{2i\omega x_c} = -\frac{4\omega^2 r_c^2 D}{C \ell(\ell+1)}  .\label{spectralInstaEq}
\eqn
Now, one needs to extract the most prominent dependence on $\omega$ from the r.h.s. of Eq.~\eqref{spectralInstaEq}.
This is somewhat tricky since, besides explicit exponential functions of the frequency, $C$ and $D$ both involve multiple instances of exponential dependence via the Gamma function factors, such as $\Gamma\left(\nu+1-i\varpi\right)$.
The situation is further complicated due to the behavior of $\nu$ discussed in the last section.
To be specific, as given in Appx.~\ref{appA}, each amplitude is a product of two factors, $C=\mathcal Q_\otimes\mathcal P_\otimes$ and $D=\mathcal Q_\odot\mathcal P_\odot$, Eqs.~\eqref{eq:C-amplitude} and~\eqref{eq:D-amplitude}.
The factors $\mathcal P_\otimes$ and $\mathcal P_\odot$, Eqs.~\eqref{eq:Potimes} and~\eqref{eq:Podot}, collect the explicit powers and phases of the frequency, together with a ratio of bilateral sums or of Gamma functions.
The factors $\mathcal Q_\otimes$ and $\mathcal Q_\odot$, Eqs.~\eqref{eq:Qotimes} and~\eqref{eq:Qodot}, combine the two branches $\nu$ and $-\nu-1$ of the bilateral series through the ratios $\Xi_\nu$ and $\Xi_{-\nu-1}$, Eq.~\eqref{eq:Xi-lambda}, which match the series adapted to the horizon with that adapted to spatial infinity.
In the incoming amplitude, the second branch carries the additional factor $\mathscr S_\nu=\sin[\pi(\nu+i\varpi)]/\sin[\pi(\nu-i\varpi)]$, Eq.~\eqref{eq:Snu}, which grows exponentially with the frequency once Eq.~\eqref{eq:nu-statement} holds.
At the limit $\omega\to\infty$ with $\mathrm{Re}\,\omega > |\mathrm{Im}\,\omega|$ (cf. Eq.~\eqref{eq:condition-large-omega}), this exponential behavior is made explicit by the following exact relation, written in terms of $q$ and $\zeta$ of Eq.~\eqref{eq:nu-Theta-zeta-q},
\begin{equation}
 \mathscr S_\nu  =\frac{\zeta}{1-q} \left(1-q\zeta^{-2}\right).
 \label{eq:hf-S-exact}
\end{equation}
While relegating the details of the derivations and numerical checks to Appxs.~\ref{appF} and~\ref{appG}, one finds
\begin{equation}
 \mathscr S_\nu e^{-2i\pi(\nu+1/2)} =- \frac{\zeta^2}{q(1-q)} \left(1-q\zeta^{-2}\right),
 \label{eq:hf-S-double-phase}
\end{equation}
\begin{equation}
 \frac{\mathcal P_{\otimes}}{\mathcal P_{\odot}} =\frac{b_s}{1-q}\, \zeta \left[1+O(\varpi^{-1/2})\right],
 \label{eq:hf-P-ratio}
\end{equation}
\begin{equation}
 \frac{\Xi_{-\nu-1}}{\Xi_\nu}
 =\frac{e^{i\pi(c+1/2)}}{1+q}\,
 \zeta^{1/2}
 \left[1+O(\varpi^{-1/2})+O(\zeta^{-2})\right] ,
 \label{eq:hf-Xi-ratio}
\end{equation}
and
\begin{equation}
 \frac{\mathcal Q_{\odot}}{\mathcal Q_{\otimes}}
 =\frac{\zeta^2}{1-q}
 \left[1+O(\varpi^{-1/2})\right] ,
 \label{eq:hf-Q-inverse}
\end{equation}
which eventually gives rise to the asymptotic limit
\bqn
\frac{D}{C} \sim \zeta F(\omega) = e^{2\pi\varpi}F(\omega) ,\label{assDC}
\eqn
where 
\begin{equation}
 F(\omega)
 =\frac{1}{b_s}
 \left[1+O(\varpi^{-1/2})\right]
 \label{eq:hf-F}
\end{equation}
features a moderate dependence on the frequency $\omega$.

Plugging Eq.~\eqref{assDC} into Eq.~\eqref{spectralInstaEq}, one finds
\begin{equation}
 e^{2i\omega(x_c+i\pi r_h)}
 =-
 \frac{4\omega^2 r_c^2}{b_s \ell(\ell+1)}
 \left[1+O((r_h\omega)^{-1/2})\right].
 \label{eq:hf-spectral-condition}
\end{equation}

At next-to-leading order, Eq.~\eqref{eq:hf-spectral-condition} also determines the logarithmic correction to the asymptotic QNM sequence.
By substituting the leading approximation 
\bqn
\omega_n\sim \frac{n\pi}{x_c+i\pi r_h} ,\nb
\eqn 
into the logarithm, we have
\begin{equation}
 \omega_n= \frac{n\pi}{x_c+i\pi r_h} -\frac{i}{2(x_c+i\pi r_h)}
 \ln\!\left[-\frac{4 r_c^2}{b_s \ell(\ell+1)} \left(\frac{n\pi}{x_c+i\pi r_h}\right)^2\right]
 +o\!\left(\frac{1}{\sqrt{x_c^2+\pi^2r_h^2}}\right).
 \label{eq:hf-omega-n-log}
\end{equation}
In the above, the uncertainty is dominated by the $O(\varpi^{-1/2})$ term of Eq.~\eqref{eq:hf-F}, which displaces each mode by $\delta\omega_n\simeq\ln[b_sF]/[2i(x_c+i\pi r_h)]$.

By separating only the terms that grow with $n$, we find
\begin{equation}
 \omega_n =n\pi\frac{x_c-i\pi r_h}{x_c^2+\pi^2r_h^2} -\frac{\pi r_h+ix_c}{x_c^2+\pi^2r_h^2}\ln n
 +O\!\left(\frac{1}{\sqrt{x_c^2+\pi^2r_h^2}}\right).
 \label{eq:hf-omega-n-components}
\end{equation}
Consequently,
\begin{equation}
 \operatorname{Re}\omega_n =\frac{n\pi x_c}{x_c^2+\pi^2r_h^2} -\frac{\pi r_h}{x_c^2+\pi^2r_h^2}\ln n
 +O\!\left(\frac{1}{\sqrt{x_c^2+\pi^2r_h^2}}\right),
 \label{eq:hf-real-omega-n}
\end{equation}
and
\begin{equation}
 \operatorname{Im}\omega_n =-\frac{n\pi^2r_h}{x_c^2+\pi^2r_h^2} -\frac{x_c}{x_c^2+\pi^2r_h^2}\ln n
 +O\!\left(\frac{1}{\sqrt{x_c^2+\pi^2r_h^2}}\right).
 \label{eq:hf-imag-omega-n}
\end{equation}
Here, the remainder has changed from little-$o$ to big-$O$ because it now includes the contribution from 
\bqn
-\frac{i}{2(x_c+i\pi r_h)} \ln\left[ -\frac{4 r_c^2}{b_s \ell(\ell+1)} \left(\frac{\pi}{x_c+i\pi r_h}\right)^2 \right] .\nb
\eqn
As a result, the QNMs approach the fourth-quadrant ray $\phi_0$ from below, with
\begin{equation}
 \arg\omega_n
 =\phi_0-\frac{\ln n}{\pi n}
 +O\!\left(\frac{1}{n}\right),
 \label{eq:hf-angle-signed}
\end{equation}
where
\begin{equation}
 \phi_0\equiv-\arctan\frac{\pi r_h}{x_c}.
 \label{eq:hf-angle0-signed}
\end{equation}

Assuming, as in the large-$n$ subtraction used in Refs.~\cite{agr-qnm-Poschl-Teller-16,agr-qnm-instability-055, agr-qnm-instability-065}, that the $n$-independent remainder cancels between consecutive overtones, Eqs.~\eqref{eq:hf-omega-n-log} and \eqref{eq:hf-omega-n-components} give
\begin{equation}
 \Delta\omega_n \equiv \omega_n-\omega_{n-1} =\frac{\pi}{x_c+i\pi r_h}
 -\frac{i}{x_c+i\pi r_h} \ln\frac{n}{n-1} +o\!\left(\frac{1}{n\sqrt{x_c^2+\pi^2r_h^2}}\right).
 \label{eq:hf-delta-omega}
\end{equation}
Its projections on the two frequency axes are therefore
\begin{equation}
 \operatorname{Re}(\Delta\omega_n) =\frac{\pi x_c}{x_c^2+\pi^2r_h^2}
 -\frac{\pi r_h}{n(x_c^2+\pi^2r_h^2)} +o\!\left(\frac{1}{n\sqrt{x_c^2+\pi^2r_h^2}}\right),
 \label{eq:hf-delta-real}
\end{equation}
and
\begin{equation}
 \operatorname{Im}(\Delta\omega_n) =-\frac{\pi^2r_h}{x_c^2+\pi^2r_h^2}
 -\frac{x_c}{n(x_c^2+\pi^2r_h^2)} +o\!\left(\frac{1}{n\sqrt{x_c^2+\pi^2r_h^2}}\right).
 \label{eq:hf-delta-imag}
\end{equation}
Here, the remainder falls back to little-$o$ since the $n$-independent term cancels exactly.
In particular,
\begin{equation}
 \frac{\operatorname{Im}(\Delta\omega_n)}{\operatorname{Re}(\Delta\omega_n)} =-\frac{\pi r_h}{x_c}
 -\frac{1+(\pi r_h/x_c)^2}{\pi n} +o\!\left(\frac{1}{n}\right) \longrightarrow -\frac{\pi r_h}{x_c}.
 \label{eq:hf-spacing-ratio-signed}
\end{equation}
The asymptotic direction and spacings agree with the numerical values in Eq.~\eqref{eq:intro-CFM-spacing}, recently obtained using the continued-fraction method~\cite{agr-qnm-continued-fraction-40}.
In particular, the zeroth-order behavior, given by the first terms on the right-hand sides of Eqs.~\eqref{eq:hf-delta-real} and~\eqref{eq:hf-delta-imag}, essentially coincides with the form conjectured in Ref.~\cite{agr-qnm-continued-fraction-40} (see Eqs.~(49)-(51) of that reference).
The first-order corrections, given by the second terms on the right-hand sides of these equations, further refine this asymptotic description.

We now assess the accuracy of the analytical approximate expressions (denoted as ``Ana'') by comparing them with the QNM frequencies obtained using the continued-fraction method (denoted as ``CF''), which serve as our numerical reference. 
Two complementary comparisons are performed. 
First, we fix the overtone index at $n=1132$ and vary the truncation radius $r_c$, examining separately the absolute errors in the real and imaginary parts calculated from Eqs.~\eqref{eq:hf-delta-real} and~\eqref{eq:hf-delta-imag}. 
Second, we fix $r_c=50$ and $100$ and vary $n$, evaluating the relative error of the complex frequency given by Eq.~\eqref{eq:hf-omega-n-components}. 
In both comparisons, we consider the zeroth-order approximation, which keeps only the first term on the r.h.s. of Eqs.~\eqref{eq:hf-omega-n-components},~\eqref{eq:hf-delta-real}, and~\eqref{eq:hf-delta-imag}, and the first-order approximation, which also keeps the second term.

\begin{figure}[htp]
\centering
\includegraphics[scale=0.55]{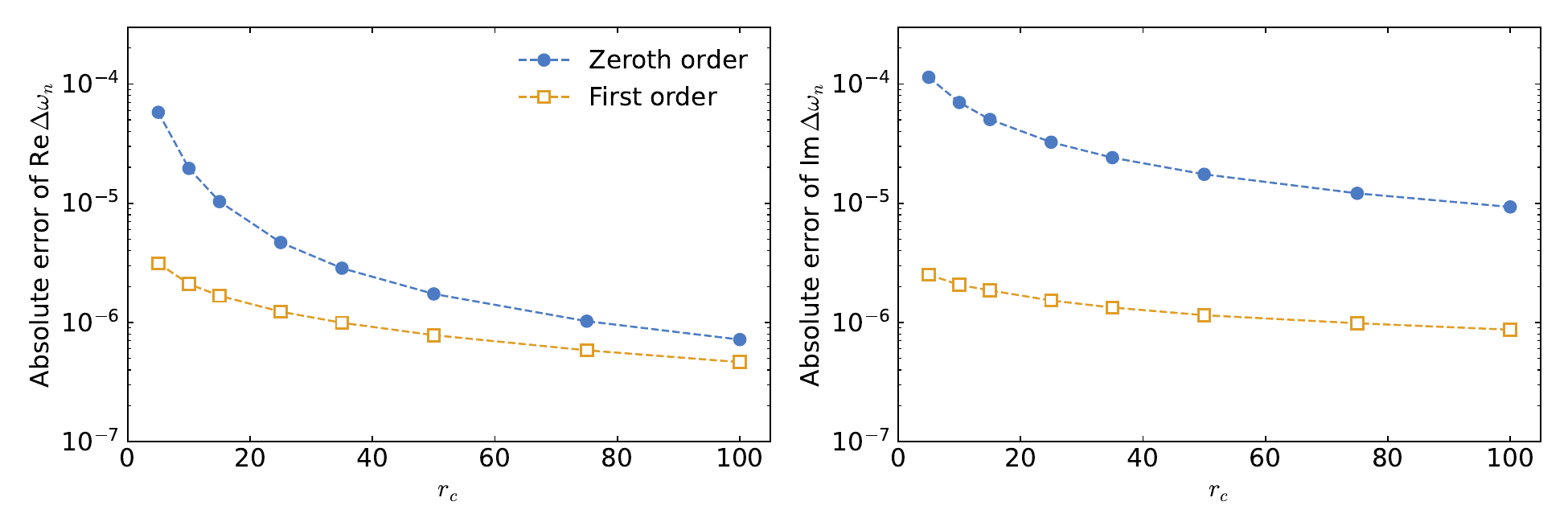}
\caption{Absolute errors in the real part (left panel) and imaginary part (right panel) of the analytical QNM spacing $\Delta\omega_n$ given by Eqs.~\eqref{eq:hf-delta-real} and~\eqref{eq:hf-delta-imag}, respectively, as functions of the truncation radius $r_c$, at fixed overtone index $n=1132$.
The errors are $|\operatorname{Re}\Delta\omega_n^{\mathrm{Ana}}-\operatorname{Re}\Delta\omega_n^{\mathrm{CF}}|$ and $|\operatorname{Im}\Delta\omega_n^{\mathrm{Ana}}-\operatorname{Im}\Delta\omega_n^{\mathrm{CF}}|$.
Blue filled circles and orange open squares denote the zeroth- and first-order approximations, respectively; dashed lines connect the data points. 
The continued-fraction frequencies of the truncated potential, computed with the method of Ref.~\cite{agr-qnm-continued-fraction-40}, provide the numerical reference.
Both vertical axes are logarithmic.}
\label{fig:qnm_absolute_errors}
\end{figure}

For the first comparison, the componentwise errors are defined as
\bqn
\epsilon_{\mathrm{R}} = \left|\operatorname{Re}\Delta\omega_{n}^{\mathrm{Ana}}
- \operatorname{Re}\Delta\omega_n^{\mathrm{CF}}\right|,
\qquad \epsilon_{\mathrm{I}} = \left|\operatorname{Im}\Delta\omega_{n}^{\mathrm{Ana}}
- \operatorname{Im}\Delta\omega_n^{\mathrm{CF}}\right|,
\eqn
Here, the continued-fraction spectra comprise the first $1133$ overtones at each truncation radius.
Fig.~\ref{fig:qnm_absolute_errors} illustrates that both errors decrease as $r_c$ increases over the range considered, and Tab.~\ref{Tab1} lists the spacings from which they are obtained at six of the radii shown.
The zeroth-order approximation already reproduces both components closely.
Specifically, its real-part error decreases from approximately $6\times10^{-5}$ at the smallest radius shown to approximately $7\times10^{-7}$ at $r_c=100$, while its imaginary-part error decreases from approximately $1\times10^{-4}$ to approximately $9\times10^{-6}$.
The larger imaginary-part discrepancy is expected, since the term omitted at zeroth order, the second term on the r.h.s. of Eq.~\eqref{eq:hf-delta-imag}, exceeds its counterpart in Eq.~\eqref{eq:hf-delta-real} by the factor $x_c/(\pi r_h)$.

Including the subleading correction reduces the errors in both components at every sampled radius. 
The first-order errors are at most about $3\times10^{-6}$ throughout the displayed range, and reach approximately $5\times10^{-7}$ in the real part and $9\times10^{-7}$ in the imaginary part at $r_c=100$.
The improvement is particularly pronounced for the imaginary part, whose error is reduced by a factor of about $45$ at $r_c=5$ and about $11$ at $r_c=100$. 
Moreover, relative to the leading term of Eq.~\eqref{eq:hf-delta-imag}, the term omitted at zeroth order is $x_c/(n\pi^2 r_h)$, which grows with $r_c$.
As a result, the relative error of $\operatorname{Im}\Delta\omega_n$ at zeroth order increases from about $6\times10^{-4}$ at $r_c=5$ to about $1\%$ at $r_c=100$, closely following this ratio, whereas at first order it remains below $10^{-3}$ throughout.
For the real part, the reduction is substantial at small $r_c$ and becomes more modest toward the largest radii, where the zeroth-order result is already very accurate.
After the correction is included, the residual errors in the two components are comparable in magnitude. 
The correction therefore improves both the oscillation frequency and the damping rate.

\begin{figure}[htp]
\centering
\includegraphics[scale=0.55]{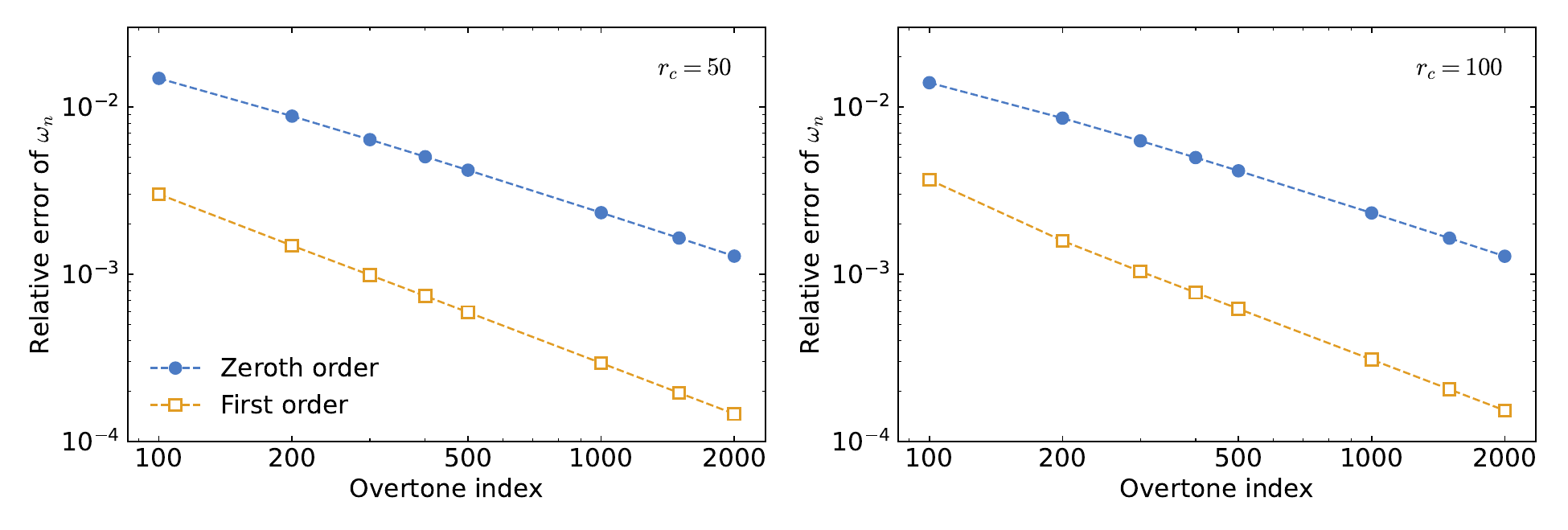}
\caption{Relative error $|(\omega_n^{\mathrm{Ana}}-\omega_n^{\mathrm{CF}})/\omega_n^{\mathrm{CF}}|$ of the analytical QNM frequency given by Eq.~\eqref{eq:hf-omega-n-components}, as a function of the overtone index $n$, for $r_c=50$ (left panel) and $r_c=100$ (right panel).
Blue filled circles and orange open squares denote the zeroth- and first-order approximations, respectively; dashed lines connect the data points. 
The continued-fraction frequencies of the truncated potential given in Ref.~\cite{agr-qnm-continued-fraction-40} serve as the numerical reference.
Both axes are logarithmic.}
\label{fig:qnm_relative_errors}
\end{figure}

The second comparison tests the relative accuracy of the complete complex frequency obtained from Eq.~\eqref{eq:hf-omega-n-components}. 
We use
\begin{equation}
\epsilon_{\omega} =
\left|\frac{\omega_{n}^{\mathrm{Ana}}-\omega_n^{\mathrm{CF}}}{\omega_n^{\mathrm{CF}}}\right|.
\end{equation}
Fig.~\ref{fig:qnm_relative_errors} illustrates that this error decreases smoothly with increasing overtone number for both $r_c=50$ and $r_c=100$, and Tab.~\ref{Tab2} lists the frequencies at six of the overtones shown.
Here, the continued-fraction frequencies are those of the truncated potential with $\ell=2$ and $r_h=1$ given in Ref.~\cite{agr-qnm-continued-fraction-40}, and their overtone index coincides with $n$ in Eq.~\eqref{eq:hf-omega-n-components} for both radii.
This behavior is consistent with the increasing relative accuracy of the high-overtone approximation. 
Moreover, the first-order curve lies below the zeroth-order curve throughout each displayed sequence, confirming that the subleading term improves the frequency estimate systematically over the tested range of $n$.

At the upper end of the displayed overtone range, $n=2000$, the relative error for $r_c=50$ is approximately $1.3\times10^{-3}$ at zeroth order and $1.5\times10^{-4}$ at first order, corresponding to about $0.13\%$ and $0.015\%$, respectively.
For $r_c=100$, the corresponding errors are almost the same, again approximately $1.3\times10^{-3}$ and $1.5\times10^{-4}$.
Therefore, both radii yield sub-percent agreement at high overtone number, and including the correction reduces the error by almost an order of magnitude.

We note that the comparison in Fig.~\ref{fig:qnm_relative_errors} should be interpreted in light of the asymptotic nature of Eq.~\eqref{eq:hf-omega-n-components}. 
While this expression captures the linear and logarithmic dependence on the overtone number, it omits $n$-independent contributions to the absolute spectral location, and its derivation does not provide a controlled description of the low-lying modes. 
Consequently, the accuracy of individual frequencies need not match that attained for the consecutive-mode spacings in Fig.~\ref{fig:qnm_absolute_errors}. 
In particular, Tab.~\ref{Tab2} shows that the zeroth-order approximation gives a slightly closer estimate of $\operatorname{Re}\omega_n$ than the first-order result.
The improvement in the imaginary part nevertheless outweighs this small deterioration in the real part, reducing the error in the full complex frequency. 
Moreover, the relative error decreases with increasing $n$, as the growing overtone number reduces the relative importance of the omitted contributions. 
In this regard, the more robust information contained in Eq.~\eqref{eq:hf-omega-n-components} concerns the consecutive-mode difference, $\Delta\omega_n=\omega_n-\omega_{n-1}$, in which any $n$-independent offset cancels. 
This cancellation explains why the asymptotic spacings and their subleading corrections can reproduce the continued-fraction results more accurately than the absolute
positions of the individual modes. 
In other words, the componentwise improvement demonstrated in Fig.~\ref{fig:qnm_absolute_errors} concerns the spacings, whereas the improvement in Fig.~\ref{fig:qnm_relative_errors} concerns the combined complex frequency error. 
Nonetheless, the latter comparison demonstrates that Eq.~\eqref{eq:hf-omega-n-components} provides a good overall estimate of the individual frequencies over the displayed range, despite the contributions omitted by the asymptotic approximation.

It is worth noting that the $n$-independent contribution omitted in Eq.~\eqref{eq:hf-omega-n-components} is retained in Eq.~\eqref{eq:hf-omega-n-log}, and it can also be tested against the numerical spectra.
To be specific, according to Eq.~\eqref{eq:hf-omega-n-log}, the remainder $(x_c+i\pi r_h)\,\omega_n-(n\pi-i\ln n)$ should approach the constant $-\frac{i}{2}\ln\left[-\frac{4r_c^2}{b_s\ell(\ell+1)}\left(\frac{\pi}{x_c+i\pi r_h}\right)^2\right]$ as $n\to\infty$, which gives $0.727-0.519i$ for $r_c=50$ and $0.755-0.550i$ for $r_c=100$.
For the continued-fraction frequencies of Tab.~\ref{Tab2}, the remainder at $n=2000$ is $0.816-0.426i$ for $r_c=50$ and $0.875-0.408i$ for $r_c=100$, so that it approaches the predicted limit only slowly, consistent with the corrections of relative order $\varpi^{-1/2}$ discussed in Appx.~\ref{appF}.
Extrapolating the remainder to $n\to\infty$ in powers of $n^{-1/2}$ over the first $1133$ overtones at each radius, one finds about $0.73-0.53i$ and $0.76-0.55i$, which agree with the predicted values within about $0.01$, well inside the scatter of up to $0.03$ among different fitting ranges and orders.
Since reversing the sign of $b_s$ would shift the real part of this constant by $\pi/2$, the agreement is not trivial.
In other words, the numerical spectra support Eq.~\eqref{eq:hf-omega-n-log} including its $n$-independent term, and therefore the spectral condition from which it is derived, together with the leakage coefficient $b_s=2i$.

A further remark concerns the dependence on the truncation radius.
At fixed overtone number, the relative frequency errors for $r_c=50$ and $r_c=100$ are close to each other, differing by at most about $20\%$ at $n=100$ and $5\%$ at $n=2000$, even though the frequency at $r_c=100$ is about half as large.
This is expected, since in Eq.~\eqref{eq:hf-omega-n-log} both the leading term and the omitted $n$-independent contribution are divided by the same factor $x_c+i\pi r_h$, while the latter depends on $r_c$ only through a logarithm.
In other words, the relative accuracy of an individual frequency is governed by the overtone number rather than by the magnitude of the frequency.
Therefore, the decrease with $r_c$ of the absolute spacing errors associated with Eqs.~\eqref{eq:hf-delta-real} and~\eqref{eq:hf-delta-imag} does not imply an equivalent improvement in the relative accuracy of individual frequencies. 
Together, the two comparisons establish the accuracy of the asymptotic description over the tested parameter ranges and demonstrate the practical benefit of retaining the subleading term, both for the consecutive-mode spacings and for the overall complex frequency estimate.

\begin{table}[htbp]
\centering
\normalsize
\caption{Comparison of the QNM frequency difference $\Delta\omega_n$ obtained using the continued-fraction method and the zeroth- and first-order analytical approximations for $n=1132$ at different truncation radii $r_c$.
The continued-fraction values are those of the truncated Regge-Wheeler potential with $\ell=2$, in units of $r_h=1$, computed with the method of Ref.~\cite{agr-qnm-continued-fraction-40}, and the rows labeled Im ($i$) give $-\operatorname{Im}\Delta\omega_n$.}
\label{Tab1}
\setlength{\tabcolsep}{5pt}
\renewcommand{\arraystretch}{1.2}
\begin{tabular}{llccccccc}
\hline\hline
\multicolumn{2}{c}{Truncation point} && $r_c=5$ & $r_c=15$ & $r_c=25$ & $r_c=35$ & $r_c=50$ & $r_c=100$ \\
\hline
& $\Delta\omega_n^{\mathrm{CF}}$& Re & $0.3960212$ & $0.1726180$ & $0.1101172$ & $0.0810025$ & $0.0580953$ & $0.0300080$ \\
&&Im ($i$)& $0.1949560$ & $0.0307963$ & $0.0123101$ & $0.0066296$ & $0.0034042$ & $0.0009106$  \\
\cline{2-9}
$n=1132$  & $\Delta{\omega_n^{\mathrm{Ana}}}^{(0)}$& Re & $0.3960791$ & $0.1726284$ & $0.1101219$ & $0.0810053$ & $0.0580970$ & $0.0300087$ \\
&&Im ($i$)& $0.1948421$ &  $0.0307459$ &$0.0122776$ & $0.0066055$ & $0.0033867$ & $0.0009013$  \\
\cline{2-9}
 & $\Delta{\omega_n^{\mathrm{Ana}}}^{(1)}$& Re & $0.3960244$ & $0.1726197$ & $0.1101185$ & $0.0810035$ & $0.0580960$ & $0.0300084$ \\
&&Im ($i$)& $0.1949535$ & $0.0307944$ & $0.0123085$ & $0.0066283$ & $0.0034031$ & $0.0009098$  \\
\hline\hline
\end{tabular}
\end{table} 

\begin{table}[htbp]
\centering
\normalsize
\caption{Comparison of the QNM frequencies $\omega_n$ obtained using the continued-fraction method and the zeroth- and first-order analytical approximations for $r_c=50$ and $r_c=100$ at different overtone indices $n$.
The continued-fraction values are those of the truncated Regge-Wheeler potential with $\ell=2$, in units of $r_h=1$, given in Ref.~\cite{agr-qnm-continued-fraction-40}, and the rows labeled Im ($i$) give $-\operatorname{Im}\omega_n$.}
\label{Tab2}
\setlength{\tabcolsep}{5pt}
\renewcommand{\arraystretch}{1.2}
\begin{tabular}{llccccccc}
\hline\hline
\multicolumn{2}{c}{Overtone index} &&$n=100$ &$n=300$ & $n=500$ & $n=1000$ & $n=1500$ & $n=2000$ \\
\hline
& $\omega_n^{\mathrm{CF}}$& Re &$5.82231$ &$17.4393$ & $29.0577$ & $58.1048$ & $87.1525$ & $116.200$ \\
&&Im ($i$)&$0.42430$ &$1.12703$ & $1.81507$ & $3.52242$ & $5.22379$ & $6.92277$  \\
\cline{2-9}
$r_c=50$  & ${\omega_n^{\mathrm{Ana}}}^{(0)}$& Re &$5.80970$ &$17.4291$ & $29.0485$ & $58.0970$ & $87.1455$ & $116.194$ \\
&&Im ($i$)&$0.33867$ &$1.01602$ & $1.69337$ & $3.38673$ & $5.08010$ & $6.77346$  \\
\cline{2-9}
 & ${\omega_n^{\mathrm{Ana}}}^{(1)}$& Re &$5.80474$ &$17.4230$ & $29.0418$ & $58.0896$ & $87.1376$ & $116.186$ \\
&&Im ($i$)&$0.42384$ &$1.12150$ & $1.80829$ & $3.51448$ & $5.21534$ & $6.91402$  \\
\hline
& $\omega_n^{\mathrm{CF}}$& Re &$3.01021$ &$9.01021$ & $15.0115$ & $30.0153$ & $45.0193$ & $60.0234$ \\
&&Im ($i$)&$0.13116$ &$0.32645$ & $0.51265$ & $0.97086$ & $1.42578$ & $1.87942$  \\
\cline{2-9}
$r_c=100$ & ${\omega_n^{\mathrm{Ana}}}^{(0)}$& Re &$3.00087$ & $9.00260$ &$15.0043$ & $30.0087$ & $45.0130$ & $60.0174$ \\
&&Im ($i$)&$0.09013$ &$0.27040$ & $0.45067$ & $0.90133$ & $1.35200$ & $1.80267$  \\
\cline{2-9}
 & ${\omega_n^{\mathrm{Ana}}}^{(1)}$& Re &$2.99955$ &$9.00097$ & $15.0026$ & $30.0067$ & $45.0109$ & $60.0152$ \\
&&Im ($i$)&$0.13412$ &$0.32488$ & $0.51003$ & $0.96732$ & $1.42186$ & $1.87527$  \\
\hline\hline
\end{tabular}
\end{table} 

\section{Further discussions and concluding remarks}\label{sec6}

To summarize, in this work, we have determined the asymptotic QNM sequence of the truncated Regge-Wheeler potential through its first logarithmic correction.
To be specific, the connection amplitudes between the horizon and spatial infinity, including the outgoing correction required by the junction condition, are furnished by the confluent Heun formalism, while the high-frequency behavior of the renormalized angular momentum $\nu$ is determined by the monodromy arguments.
It is found that the horizon scale and the tortoise-coordinate position of the discontinuity jointly govern the limiting direction and the spacing of the spectrum.
These results are consistent with recent numerical calculations using the modified continued-fraction method~\cite{agr-qnm-continued-fraction-40}.
Specifically, we note that the resulting asymptotic overtones
\begin{equation}
 \omega_n = \frac{n\pi - i\ln n + O(1)}{x_c + i\pi r_h}, \qquad n\to\infty,\nb
\end{equation}
depend on only two scales, $r_h$ and $x_c$. 
This invites us to speculate on its potential universality across different metrics, even though the explicit derivations presented here rely heavily on specific properties of Schwarzschild black holes.

The asymptotic spectrum obtained in this study provides an analytic connection between the scales of the black hole horizon, metric perturbation, and the asymptotic behavior of deformed high overtones.
Physically, the denominator $x_c+i\pi r_h$ in the above expression is the separation, in the tortoise coordinate, between the discontinuity and the curvature singularity, since the latter is located at $x=-i\pi r_h$, as discussed in Sec.~\ref{sec4}.
In other words, the high overtones resemble the resonances of a cavity of complex length, which extends from the discontinuity to the singularity rather than to the peak of the potential as in Eq.~\eqref{eq:intro-separated-scatterers}.
Its imaginary part, furnished by the horizon, gives rise to the linear growth of the damping rate and tilts the sequence below the real axis by the angle $\arctan(\pi r_h/x_c)$.
This is reminiscent of the monodromy analysis of Motl and Neitzke~\cite{agr-qnm-monodromy-04}, where the asymptotic Schwarzschild spectrum is also governed by the vicinity of the singularity.
Earlier studies of piecewise potentials, spectral bifurcation, and the instability of low-lying modes have demonstrated that the QNM spectrum carries information about the location and character of a potential deformation~\cite{agr-qnm-Poschl-Teller-16,agr-qnm-Poschl-Teller-17,agr-qnm-instability-055}.
Our present results complement these investigations in terms of a more realistic black hole metric by determining the limiting direction, spacing, and logarithmic drift of the high-overtone sequence.
These analytic constraints offer a starting point for constructing waveform models that connect environmental structure with the frequencies, amplitudes, and phases of the emitted radiation.

Earlier investigation showed that a remote discontinuity furnishes an alternative mechanism to generate echoes in black holes and other compact objects~\cite{agr-qnm-echoes-20, agr-qnm-echoes-45}.
Green-function analyses and echo-template studies have established how repeated scattering connects the resonance spectrum with the timing and shape of successive pulses~\cite{agr-qnm-echoes-15,agr-qnm-echoes-17}.
Studies of echo modes related their collective motion in the complex-frequency plane to changes in the time-domain response and demonstrated their extraction from controlled ringdown waveforms through frequency-domain analysis~\cite{agr-qnm-instability-065}.
Moreover, signatures of QNM spectral instability can be recovered from sufficiently accurate gravitational-wave signals~\cite{agr-qnm-instability-013}.
For the present model, the prompt ringdown can remain close to that of the unperturbed black hole~\cite{agr-qnm-instability-016,agr-qnm-instability-056}, and therefore constrains $r_h$.
The spacing of such a family would then locate the discontinuity through $x_c$, while the angle $\arctan(\pi r_h/x_c)$ furnishes a consistency check.

Besides the frequencies, the excitation factors are required to relate the asymptotic spectrum to these possible signatures.
Recent reconstructions of Kerr ringdown have demonstrated that a substantial set of overtones, weighted by their excitation factors, can contribute coherently to the waveform~\cite{agr-BH-spectroscopy-048}.
Also, studies of resonant excitation have revealed a close relationship between the organization of the spectrum and the mode amplitudes, including their destructive interference~\cite{agr-qnm-instability-050,agr-qnm-instability-077,agr-qnm-instability-076}.
For the present problem, the excitation factors can be obtained from the connection amplitudes, Eqs.~\eqref{eq:C-amplitude} and~\eqref{eq:D-amplitude}, evaluated in the vicinity of the asymptotic frequencies.
They also involve the overlap with the initial perturbation, whose profile affects the visibility of small environmental modifications~\cite{agr-qnm-instability-083}.
A complementary observational route is offered by the scattering quantities associated with the same radial problem.
Greybody factors have been proposed as useful ingredients in modeling ringdown spectral amplitudes and shown to be robust against small potential deformations~\cite{agr-qnm-instability-060,agr-qnm-instability-061}, while our recent investigation connected Regge poles, greybody factors, and absorption cross sections for metrics with discontinuities~\cite{agr-qnm-Regge-14}.
This motivates a combined analysis of QNM frequencies, waveform amplitudes, and transmission properties.

These opportunities are particularly relevant to the high-quality ringdown observations anticipated from future ground-based facilities and space-based detectors~\cite{agr-BH-spectroscopy-review-04}.
The broader connection between asymptotic QNMs, echoes, and spectral instability makes this a productive direction for future observational studies~\cite{spectral-instability-review-20}.
The next steps include computing the source overlap integrals, testing the resulting waveforms against direct time-domain evolution, and extending the discontinuous model to transitions of finite width and to rotating black holes.
The results obtained in this study strengthen the connection between spectral instability and the study of observable black-hole responses.
The truncated potential provides a controlled setting in which environmental sensitivity, collective mode excitation, and scattering can be investigated together.
Combined with the growing literature on echoes, excitation factors, and robust waveform observables, these results support a broader program in which ringdown measurements probe both the compact remnant and the structures through which its radiation propagates.

\section*{Acknowledgements}

We acknowledge insightful discussions with Jiliang Jing, Changkai Chen, and Rui-Hong Yue.
We gratefully acknowledge the financial support from Brazilian agencies Funda\c{c}\~ao de Amparo \`a Pesquisa do Estado de S\~ao Paulo (FAPESP), Funda\c{c}\~ao de Amparo \`a Pesquisa do Estado do Rio de Janeiro (FAPERJ), Conselho Nacional de Desenvolvimento Cient\'{\i}fico e Tecnol\'ogico (CNPq), and Coordena\c{c}\~ao de Aperfei\c{c}oamento de Pessoal de N\'ivel Superior (CAPES).
A part of this work was developed under the project Institutos Nacionais de Ci\^{e}ncias e Tecnologia - F\'isica Nuclear e Aplica\c{c}\~{o}es (INCT/FNA) Proc.
No. 408419/2024-5.
This research is also supported by the Center for Scientific Computing (NCC/GridUNESP) of S\~ao Paulo State University (UNESP).

\appendix

\section{Next-to-leading-order asymptotic waveforms at spatial infinity}\label{appA}

In this appendix, we present the explicit expressions for the coefficients $C$, $\Delta C$, and $D$ of the asymptotic waveforms Eq.~\eqref{eq:nlo-wave} discussed in the main text:
\begin{equation}
\begin{aligned}
f(\omega,x)\to 
  \left[C + \Delta C +O(r^{-2})\right] e^{+i\omega x} 
+ \left[D + O(r^{-1})\right] e^{-i\omega x}  .
\end{aligned}
\tag{\ref{eq:nlo-wave}}
\end{equation}
For compactness, the derivations of the above expressions are given in Appxs.~\ref{appB} and~\ref{appC}.
Physically, $C$ and $D$ are the amplitudes of the outgoing and incoming waves at spatial infinity for the solution that is purely ingoing at the horizon.
Moreover, $\Delta C$ is the leading correction to the outgoing wave, owing to the centrifugal tail of the effective potential.

With the notations of Eq.~\eqref{eq:defs}, the coefficients $C$ and $D$ depend only on the black hole mass $M$, the spin $s$ of the perturbation, the multipole number $\ell$, and the frequency $\omega$.
Each of them is a product of two factors, where $\mathcal{Q}$ combines the contributions of the two branches of the solution, labeled by $\nu$ and $-\nu-1$, and $\mathcal{P}$ collects the remaining powers, phases, and coefficient sums.
The outgoing amplitude is
\begin{equation}
C=\mathcal{Q}_{\otimes}\mathcal{P}_{\otimes},
\label{eq:C-amplitude}
\end{equation}
and
\begin{equation}
\Delta C= C\frac{iL}{2\omega r},
\label{eq:DeltaC-amplitude}
\end{equation}
where
\begin{equation}
\mathcal{Q}_{\otimes} = \Xi_{\nu} + e^{i\pi(\nu+1/2)} \Xi_{-\nu-1},
\label{eq:Qotimes}
\end{equation}
and
\begin{equation}
\begin{aligned}
\mathcal{P}_{\otimes} ={}& (i\varpi)^{\frac{s}{2}-i\varpi} \varpi^{-s-1+2i\varpi} 2^{-1+i\varpi} \\
&\times \exp\left[-\frac{i\pi}{2}\left(\frac{s}{2}-i\varpi\right) -i\varpi
-\frac{i\pi}{2}(\nu+1-i\varpi)\right] \frac{S_{\pi}^{\nu}}{S_{0}^{\nu}}.
\end{aligned}
\label{eq:Potimes}
\end{equation}
The sums in Eq.~\eqref{eq:Potimes} run over all integers $n$, both positive and negative, which is why they are called bilateral,
\begin{equation}
S_{0}^{\nu} = \sum_{n=-\infty}^{\infty}a_n^{(\nu)},
\label{eq:S0}
\end{equation}
and
\begin{equation}
S_{\pi}^{\nu} = \sum_{n=-\infty}^{\infty} (-1)^n \frac{(\nu+1-i\varpi)_n}{(\nu+1+i\varpi)_n} a_n^{(\nu)} ,
\label{eq:Spi}
\end{equation}
where, for an integer $n$, the Pochhammer symbol is defined by
\begin{equation}
(a)_n=\frac{\Gamma(a+n)}{\Gamma(a)}.
\label{eq:Poch}
\end{equation}

The incoming amplitude in Eq.~\eqref{eq:nlo-wave} is
\begin{equation}
D=\mathcal{Q}_{\odot}\mathcal{P}_{\odot},
\label{eq:D-amplitude}
\end{equation}
where
\begin{equation}
\mathcal{Q}_{\odot} = \Xi_{\nu} + \mathscr{S}_{\nu} e^{-i\pi(\nu+1/2)} \Xi_{-\nu-1},
\label{eq:Qodot}
\end{equation}
\begin{equation}
\begin{aligned}
\mathcal{P}_{\odot} ={}& (i\varpi)^{\frac{s}{2}-i\varpi} \varpi^{-s-1} 2^{-1-i\varpi} \\
&\times \exp\left[-\frac{i\pi}{2}\left(\frac{s}{2}-i\varpi\right) -i\varpi
+\frac{i\pi}{2}(\nu+1+i\varpi)\right] \frac{\Gamma(\nu+1+i\varpi)}{\Gamma(\nu+1-i\varpi)}.
\end{aligned}
\label{eq:Podot}
\end{equation}
Here
\begin{equation}
\mathscr{S}_{\nu} = \frac{\sin\left[\pi(\nu+i\varpi)\right]}{\sin\left[\pi(\nu-i\varpi)\right]}.
\label{eq:Snu}
\end{equation}

The ratios $\Xi_{\lambda}$ in Eqs.~\eqref{eq:Qotimes} and~\eqref{eq:Qodot} relate two different series representations of the same solution, one adapted to the horizon and the other to spatial infinity, and they are obtained in Appx.~\ref{appB} by matching the two.
Each of them refers to one of the two branches
\begin{equation}
\lambda\in\{\nu,-\nu-1\},
\label{eq:lambda-branches}
\end{equation}
and reads
\begin{equation}
\Xi_{\lambda} = 2^{-\lambda} (i\varpi)^{-(\lambda-s/2)}
\exp\left[\frac{i\pi}{2}\left(\lambda-\frac{s}{2}\right) +i\varpi\right] G_{\lambda}
\frac{V_{\lambda}}{U_{\lambda}},
\label{eq:Xi-lambda}
\end{equation}
where
\begin{equation}
G_{\lambda} = \frac{\Gamma(1-2i\varpi)\Gamma(2\lambda+2)}
{\Gamma(\lambda+1+i\varpi) \Gamma(\lambda+1-s+i\varpi) \Gamma(\lambda+1+s+i\varpi)},
\label{eq:G-lambda}
\end{equation}
\begin{equation}
U_{\lambda} = \sum_{n=-\infty}^{0} \frac{(-1)^n(\lambda+1-i\varpi)_n}
{(-n)!(2\lambda+2)_n (\lambda+1+i\varpi)_n} a_n^{(\lambda)},
\label{eq:U-lambda}
\end{equation}
and
\begin{equation}
\begin{aligned}
V_{\lambda} ={}& \sum_{n=0}^{\infty} (-1)^n \frac{\Gamma(n+2\lambda+1)}{n!} \\
&\times \frac{\Gamma(n+\lambda+1+s+i\varpi) \Gamma(n+\lambda+1-s+i\varpi)}
{\Gamma(n+\lambda+1-s-i\varpi) \Gamma(n+\lambda+1+s-i\varpi)} a_n^{(\lambda)}.
\end{aligned}
\label{eq:V-lambda}
\end{equation}

The expansion coefficients $a_n^{(\lambda)}$ in the above sums are determined by a three-term recurrence relation.
To write it compactly, we introduce the shifted index
\begin{equation}
\Lambda=n+\lambda.
\label{eq:Lnlambda}
\end{equation}
In terms of $\Lambda$, the sequence $a_n^{(\lambda)}$ satisfies
\begin{equation}
\mathcal{A}_n^{(\lambda)}a_{n+1}^{(\lambda)} + \mathcal{B}_n^{(\lambda)}a_n^{(\lambda)}
+ \mathcal{C}_n^{(\lambda)}a_{n-1}^{(\lambda)} =0,
\label{eq:recurrence}
\end{equation}
where
\begin{equation}
\mathcal{A}_n^{(\lambda)} = \frac{i\varpi \left(\Lambda+1+s+i\varpi\right) \left(\Lambda+1-i\varpi\right)
\left(\Lambda+1-s+i\varpi\right)}{\left(\Lambda+1\right) \left(2\Lambda+3\right)},
\label{eq:An}
\end{equation}
\begin{equation}
\mathcal{B}_n^{(\lambda)} = \Lambda \left(\Lambda+1\right) +2\varpi^2-L
+ \frac{\varpi^2(s^2+\varpi^2)}{\Lambda \left(\Lambda+1\right)},
\label{eq:Bn}
\end{equation}
and
\begin{equation}
\mathcal{C}_n^{(\lambda)} =
-\frac{i\varpi \left(\Lambda-s-i\varpi\right) \left(\Lambda+i\varpi\right) \left(\Lambda+s-i\varpi\right)}
{\Lambda \left(2\Lambda-1\right)}.
\label{eq:Cn}
\end{equation}
The recurrence fixes the coefficients only up to an overall factor.
For the $\nu$ branch, we choose
\begin{equation}
a_0^{(\nu)}=1.
\label{eq:a0-norm}
\end{equation}
The coefficients of the companion branch $-\nu-1$ are then taken to be the same numbers in reverse order,
\begin{equation}
a_n^{(-\nu-1)} = a_{-n}^{(\nu)}, \qquad n\in\mathbb{Z}.
\label{eq:comp-seq}
\end{equation}
This choice is allowed because the recurrence is invariant under $\Lambda\to-\Lambda-1$.

The index $\nu$, known as the renormalized angular momentum, is not a free parameter.
It is chosen so that the coefficients decrease rapidly in both directions, $n\to+\infty$ and $n\to-\infty$, which is required for the bilateral sums to converge.
In practice, this condition is expressed in terms of continued fractions.
To this end, we define the ratios of successive coefficients
\begin{equation}
\rho_n = \frac{a_n^{(\nu)}}{a_{n-1}^{(\nu)}}, \qquad \sigma_n = \frac{a_n^{(\nu)}}{a_{n+1}^{(\nu)}}.
\label{eq:rho-sigma}
\end{equation}
For the sequence to decrease as $n\to+\infty$, the ratio $\rho_n$ must be given by the continued fraction
\begin{equation}
\rho_n = -\cfrac{\mathcal{C}_n}{\mathcal{B}_n -\cfrac{\mathcal{A}_n\mathcal{C}_{n+1}}{\mathcal{B}_{n+1}
-\cfrac{\mathcal{A}_{n+1}\mathcal{C}_{n+2}}{\mathcal{B}_{n+2}-\cdots}}},
\label{eq:rho-cf}
\end{equation}
whereas the decrease as $n\to-\infty$ requires
\begin{equation}
\sigma_n = -\cfrac{\mathcal{A}_n}{\mathcal{B}_n -\cfrac{\mathcal{C}_n\mathcal{A}_{n-1}}{\mathcal{B}_{n-1}
-\cfrac{\mathcal{C}_{n-1}\mathcal{A}_{n-2}}{\mathcal{B}_{n-2}-\cdots}}}.
\label{eq:sigma-cf}
\end{equation}
In Eqs.~\eqref{eq:rho-cf} and~\eqref{eq:sigma-cf}, $\mathcal{A}_n$, $\mathcal{B}_n$, and $\mathcal{C}_n$ denote Eqs.~\eqref{eq:An}-\eqref{eq:Cn} evaluated at $\lambda=\nu$.

The two decreasing tails must join consistently at $n=0$, where the recurrence then becomes an equation for $\nu$,
\begin{equation}
\mathcal{B}_0^{(\nu)} + \mathcal{A}_0^{(\nu)}\rho_1 + \mathcal{C}_0^{(\nu)}\sigma_{-1} =0,
\label{eq:nu-equation}
\end{equation}
and among its roots, the physical one is selected by continuity from low frequencies,
\begin{equation}
\nu\longrightarrow\ell \qquad \text{as} \qquad \varpi=2M\omega\longrightarrow0.
\label{eq:nu-branch}
\end{equation}
Physically, $\nu$ plays the role of an effective angular momentum, which reduces to the multipole number $\ell$ when the frequency vanishes.
Once $\nu$ is known, the coefficients of the $\nu$ branch follow as products of the ratios,
\begin{equation}
a_n^{(\nu)} =
\begin{cases}
\displaystyle\prod_{j=1}^{n}\rho_j, & n\geq1, \\[3mm]
1, & n=0, \\[3mm]
\displaystyle\prod_{j=n}^{-1}\sigma_j, & n\leq-1.
\end{cases}
\label{eq:an-products}
\end{equation}
Eq.~\eqref{eq:comp-seq} then gives the coefficients of the $-\nu-1$ branch.
In other words, Eqs.~\eqref{eq:An}-\eqref{eq:an-products} determine every coefficient entering the sums Eqs.~\eqref{eq:S0}, \eqref{eq:Spi}, \eqref{eq:U-lambda}, and~\eqref{eq:V-lambda}, so that $C$ and $D$ can be evaluated explicitly for any given frequency.
At isolated parameter values, individual Gamma or Pochhammer factors may become singular.
There, the complete expressions are understood by analytic continuation, and the limit is taken only after the factors have been combined.

\section{Regular horizon ingoing solution as bilateral series of regular Coulomb wave functions}\label{appB}

In this appendix, we discuss the connection formula from the confluent Heun function that is regular at the horizon~\cite{agr-qnm-046} to its two asymptotic wave branches at spatial infinity~\cite{agr-qnm-075}.
The derivation closely follows the existing literature~\cite{agr-qnm-046, agr-qnm-020, agr-qnm-024, agr-qnm-025, agr-qnm-review-07, zmath-special-function-30, agr-qnm-075}.
Instead of returning to the radial equation in its original form, it starts directly from the normalized confluent Heun representation of its solution, Eq.~\eqref{eq:heun-sol}, and uses the confluent Heun equation satisfied by the latter.

Physically, the solution is specified by its boundary condition at the horizon, namely, a purely ingoing wave, whereas the quasinormal modes are defined by its behavior far away.
The connection formula is the bridge between the two regions.
The main difficulty is that no single series representation converges in both regions.
Therefore, we use two representations and match them where both converge.
The first, in terms of Gauss hypergeometric functions, is tied to the horizon, while the second, in terms of Coulomb wave functions, is tied to spatial infinity.

Throughout this appendix, we use the notations Eqs.~\eqref{eq:vars},~\eqref{eq:hd-Heun-pars},~\eqref{eq:defs}, and~\eqref{eq:Lnlambda}.
In these variables, the region outside the horizon reads
\begin{equation}
y>1, \qquad z<0, \qquad \omega r=\varpi y.
\label{eq:hd-exterior-region}
\end{equation}
Since the solution involves complex powers, one has to specify which branch of the logarithm is used.
On the physical axis $z<0$, we take the value approached from below the real axis, referred to as the lower bank,
\begin{equation}
\operatorname{Log}z = \ln(-z)-i\pi, \qquad z<0,
\label{eq:hd-lower-bank}
\end{equation}
and, initially for real $\varpi>0$, the principal branch in the frequency,
\begin{equation}
\operatorname{Log}\varpi=\ln\varpi, \qquad \operatorname{Log}(i\varpi)=\ln\varpi+\frac{i\pi}{2}.
\label{eq:hd-freq-sheet}
\end{equation}
The formulas for complex $\omega$ are then obtained by analytic continuation from real frequencies, and every complex power is understood as
\begin{equation}
w^p=\exp\!\left[p\operatorname{Log}w\right].
\label{eq:hd-complex-pow}
\end{equation}

The solution that is purely ingoing at the horizon, normalized to unit amplitude there, reads
\begin{equation}
f(\omega,x) = y^{s+1}e^{-i\varpi y_*}H(z), \tag{\ref{eq:heun-sol}}
\end{equation}
where
\begin{equation}
H(z) = \operatorname{HeunC}\!\left(\alpha, \beta, \gamma, \delta, \eta;\,z \right).
\label{eq:hd-H}
\end{equation}
Since $H(0)=1$, the ingoing wave has unit amplitude at the horizon,
\begin{equation}
\lim_{x\to-\infty}e^{+i\omega x}f(\omega,x)=1.
\label{eq:hd-horizon-norm}
\end{equation}

For later use, we also give the confluent Heun equation satisfied by $H$~\cite{book-methods-mathematical-physics-NIST},
\begin{equation}
H''(z) +\left[2i\varpi +\frac{1-2i\varpi}{z} +\frac{2s+1}{z-1}\right]H'(z)
+\left[\frac{2i\varpi(s+1)}{z} -\frac{L-s(s+1)}{z(z-1)}\right]H(z)=0.
\label{eq:hd-spec-CHE}
\end{equation}
The Taylor series of $H(z)$ around the horizon, $z=0$, generically converges only within the unit circle $|z|<1$, since the next singular point is $z=1$, namely, the origin $r=0$.
In other words, it does not reach spatial infinity, and one has to resort to other representations to describe the wave far away.

For this reason, we expand $H$ in a series of Gauss hypergeometric functions, whose analytic continuation is well understood.
For $\lambda\in\{\nu,-\nu-1\}$, the basis functions are
\begin{equation}
\mathcal{G}_n^{(\lambda)}(z)
={}_2F_1(a,b;c;z) ,
\label{eq:hd-Gn}
\end{equation}
where
\begin{equation}
a=\Lambda+1+s-i\varpi, \qquad b=-\Lambda+s-i\varpi, \qquad c=1-2i\varpi .
\label{eq:hd-abc}
\end{equation}
Each basis function satisfies the Gauss hypergeometric equation~\cite{book-methods-mathematical-physics-NIST}
\begin{equation}
z(1-z)\left(\mathcal{G}_n^{(\lambda)}\right)''
+ \left[1-2i\varpi- \left(2s+2-2i\varpi\right)z\right] \left(\mathcal{G}_n^{(\lambda)}\right)'
-\left(\Lambda+1+s-i\varpi\right) \left(-\Lambda+s-i\varpi\right) \mathcal{G}_n^{(\lambda)} =0.
\label{eq:hd-Gauss-equation}
\end{equation}

The Heun function regular at the horizon is then written as a bilateral series, that is, a sum over all integers $n$~\cite{agr-qnm-024, agr-qnm-075},
\begin{equation}
H(z) = \frac{1}{S_0^\nu} \sum_{n=-\infty}^{\infty} a_n^{(\nu)}\mathcal{G}_n^{(\nu)}(z) .
\label{eq:hd-hyp-expansion}
\end{equation}
Since every basis function satisfies ${}_2F_1(a,b;c;0)=1$, the factor $1/S_0^\nu$, with $S_0^\nu$ given by Eq.~\eqref{eq:S0}, ensures $H(0)=1$.

We now show that the expansion coefficients must satisfy the three-term recurrence relation Eq.~\eqref{eq:recurrence}.
The idea is to apply the Heun operator to each basis function and to express the result again in terms of neighboring basis functions.
Keeping $\lambda$ fixed, a shift of $n$ by one unit moves the parameters of the basis function as follows,
\begin{equation}
\begin{aligned}
\Lambda\to\Lambda-1: \qquad \mathcal{G}_{n-1}^{(\lambda)} &={}_2F_1(a-1,b+1;c;z), \\
\Lambda\to\Lambda+1: \qquad \mathcal{G}_{n+1}^{(\lambda)} &={}_2F_1(a+1,b-1;c;z).
\end{aligned}
\label{eq:hd-expl-contig-shifts}
\end{equation}
In particular, the two numerator parameters move in opposite directions, while their sum and the denominator parameter stay unchanged.
Such neighboring functions are called contiguous, and they are related by simple identities.

Using two standard first-order identities of this type~\cite{book-methods-mathematical-physics-NIST} for $_2F_1(a,b;c;z)$, the derivative of a basis function is expressed through the function itself and its lower neighbor, which we refer to as the downward relation,
\begin{equation}
z(z-1) \left(\mathcal{G}_n^{(\lambda)}\right)' = (\Lambda-s+i\varpi)z\mathcal{G}_n^{(\lambda)}
-\frac{(\Lambda-s+i\varpi)(\Lambda+s+i\varpi)}{2\Lambda} \mathcal{G}_n^{(\lambda)}
+ \frac{(\Lambda-s+i\varpi)(\Lambda+s+i\varpi)}{2\Lambda} \mathcal{G}_{n-1}^{(\lambda)}.
\label{eq:hd-contig-minus}
\end{equation}
Similarly, the upward relation involves the upper neighbor,
\begin{equation}
z(z-1) \left(\mathcal{G}_n^{(\lambda)}\right)' = -(\Lambda+1+s-i\varpi) z\mathcal{G}_n^{(\lambda)}
+ \frac{(\Lambda+1+s-i\varpi) (\Lambda+1-s-i\varpi)}{2(\Lambda+1)} \mathcal{G}_n^{(\lambda)}
- \frac{(\Lambda+1+s-i\varpi) (\Lambda+1-s-i\varpi)}{2(\Lambda+1)} \mathcal{G}_{n+1}^{(\lambda)}.
\label{eq:hd-contig-plus}
\end{equation}

Since both relations give the same derivative, equating the right-hand sides of Eqs.~\eqref{eq:hd-contig-minus} and~\eqref{eq:hd-contig-plus} eliminates the derivative and yields
\begin{equation}
z\mathcal{G}_n^{(\lambda)} = -\frac{(\Lambda+1-s-i\varpi) (\Lambda+1+s-i\varpi)}
{2(\Lambda+1)(2\Lambda+1)} \mathcal{G}_{n+1}^{(\lambda)}
+ \frac{1}{2} \left[1-\frac{s^2+\varpi^2}{\Lambda(\Lambda+1)}\right] \mathcal{G}_n^{(\lambda)}
- \frac{(\Lambda-s+i\varpi) (\Lambda+s+i\varpi)}{2\Lambda(2\Lambda+1)} \mathcal{G}_{n-1}^{(\lambda)}.
\label{eq:hd-z-contig}
\end{equation}

We now apply the confluent Heun operator to a basis function.
Let $\mathcal{L}_{\mathrm H}$ denote the differential operator on the l.h.s. of Eq.~\eqref{eq:hd-spec-CHE}.
Since the basis function already satisfies the Gauss equation Eq.~\eqref{eq:hd-Gauss-equation}, its second derivative can be eliminated, and after multiplying by $z(z-1)$, one finds
\begin{equation}
z(z-1)\mathcal{L}_{\mathrm H} \mathcal{G}_n^{(\lambda)} =2i\varpi z(z-1)
\left(\mathcal{G}_n^{(\lambda)}\right)'
+ \left[2i\varpi(s+1)z +\Lambda(\Lambda+1) +\varpi^2-i\varpi-L\right] \mathcal{G}_n^{(\lambda)}.
\label{eq:hd-after-Gauss-elim}
\end{equation}

The first derivative left in Eq.~\eqref{eq:hd-after-Gauss-elim} is then removed by the downward relation Eq.~\eqref{eq:hd-contig-minus}, which gives
\begin{equation}
\begin{aligned}
&z(z-1) \left(\mathcal{G}_n^{(\lambda)}\right)' +(s+1)z\mathcal{G}_n^{(\lambda)} \\
&\quad = (\Lambda+1+i\varpi) z\mathcal{G}_n^{(\lambda)}
- \frac{(\Lambda-s+i\varpi)(\Lambda+s+i\varpi)}{2\Lambda} \mathcal{G}_n^{(\lambda)}
+ \frac{(\Lambda-s+i\varpi)(\Lambda+s+i\varpi)}{2\Lambda} \mathcal{G}_{n-1}^{(\lambda)}.
\end{aligned}
\label{eq:hd-combined-deriv}
\end{equation}
Finally, the factors of $z$ multiplying the basis function are removed by Eq.~\eqref{eq:hd-z-contig}, and one obtains
\begin{equation}
\begin{aligned}
z(z-1)\mathcal L_{\mathrm H}\mathcal G_n^{(\lambda)}
={}&\mathcal A_{n-1}^{(\lambda)}\mathcal G_{n-1}^{(\lambda)}
+\mathcal B_n^{(\lambda)}\mathcal G_n^{(\lambda)}
+\mathcal C_{n+1}^{(\lambda)}\mathcal G_{n+1}^{(\lambda)} ,
\end{aligned}
\label{eq:chk-Gauss-tridiag}
\end{equation}
where the coefficients $\mathcal{A}_{n-1}^{(\lambda)}$, $\mathcal{B}_n^{(\lambda)}$, and $\mathcal{C}_{n+1}^{(\lambda)}$ are precisely those given in Eqs.~\eqref{eq:An}, \eqref{eq:Bn}, and~\eqref{eq:Cn}.
In other words, the Heun operator acting on one basis function produces only that function and its two neighbors.
Multiplying by $a_n^{(\lambda)}$, summing over $n$, and shifting the indices in the first and third terms, one obtains
\begin{equation}
\sum_{n\in\mathbb Z}
\left(\mathcal A_n^{(\lambda)}a_{n+1}^{(\lambda)}
+\mathcal B_n^{(\lambda)}a_n^{(\lambda)}
+\mathcal C_n^{(\lambda)}a_{n-1}^{(\lambda)}\right)
\mathcal G_n^{(\lambda)}=0 .
\end{equation}
To be physically pertinent, the solution must be convergent.
This requirement selects the {\it minimal} solution~\cite{zmath-special-function-08} of the recurrence relation in Eq.~\eqref{eq:recurrence}, which corresponds to the confluent Heun function.
Specifically, in each direction $n\to\pm\infty$, a three-term recurrence possesses a growing and a decreasing solution, and the minimal solution is the one that decreases in both directions.

The above series converges near the horizon, but its terms are written in powers of $z$, which are not suited to large radii.
To prepare for the matching at large distances, we rewrite each basis function in terms of the argument $1/(1-z)=1/y=r_h/r$, which is small far from the black hole.
This is achieved by the standard Gauss connection formula~\cite{book-methods-mathematical-physics-NIST}, which, after replacing the regularized hypergeometric function by ${}_2F_1$ and using the Gamma reflection formula, reads
\begin{equation}
\begin{aligned}
{}_2F_1(a,b;c;z) ={}& (1-z)^{-a} \frac{\Gamma(c)\Gamma(b-a)}{\Gamma(b)\Gamma(c-a)}
{}_2F_1\left(a,c-b;a-b+1;\frac{1}{1-z}\right) \\
&+ (1-z)^{-b} \frac{\Gamma(c)\Gamma(a-b)}{\Gamma(a)\Gamma(c-b)}
{}_2F_1\left(b,c-a;b-a+1;\frac{1}{1-z}\right).
\end{aligned}
\label{eq:hd-2F1-linear-xfm}
\end{equation}
With the parameters of Eq.~\eqref{eq:hd-abc}, the combinations entering the transformation Eq.~\eqref{eq:hd-2F1-linear-xfm} are
\begin{equation}
\begin{aligned}
b-a&=-2\Lambda-1, & a-b&=2\Lambda+1, \\
c-a&=-\Lambda-s-i\varpi, & c-b&=\Lambda+1-s-i\varpi, \\
a-b+1&=2\Lambda+2, & b-a+1&=-2\Lambda,
\end{aligned}
\label{eq:hd-xfm-pars}
\end{equation}
while the new argument and the two prefactors become
\begin{equation}
\frac{1}{1-z}=y^{-1}, \qquad (1-z)^{-a}=y^{-\Lambda-1-s+i\varpi},
\qquad (1-z)^{-b}=y^{\Lambda-s+i\varpi}.
\label{eq:hd-xfm-pow}
\end{equation}
Outside the horizon, $y>1$, these are powers of a positive number.
Therefore, the transformation itself does not bring in any phase from the branch choice $\operatorname{Log}z=\ln(-z)-i\pi$.

Substituting Eqs.~\eqref{eq:hd-xfm-pars} and~\eqref{eq:hd-xfm-pow} into Eq.~\eqref{eq:hd-2F1-linear-xfm}, one finds
\begin{equation}
\begin{aligned}
\mathcal G_n^{(\lambda)}(z) ={}& y^{-\Lambda-1-s+i\varpi} \frac{\Gamma(1-2i\varpi)\Gamma(-2\Lambda-1)}
{\Gamma(-\Lambda+s-i\varpi) \Gamma(-\Lambda-s-i\varpi)} \\
&\times {}_2F_1\left(\Lambda+1+s-i\varpi,\Lambda+1-s-i\varpi; 2\Lambda+2;y^{-1}\right) \\
&+ y^{\Lambda-s+i\varpi} \frac{\Gamma(1-2i\varpi)\Gamma(2\Lambda+1)}
{\Gamma(\Lambda+1+s-i\varpi) \Gamma(\Lambda+1-s-i\varpi)} \\
&\times {}_2F_1\left(-\Lambda+s-i\varpi,-\Lambda-s-i\varpi; -2\Lambda;y^{-1}\right).
\end{aligned}
\label{eq:hd-xfm-Gn}
\end{equation}
The powers in this equation depend on the summation index $n$ through $\Lambda=n+\lambda$.
Explicitly,
\begin{equation}
y^{-\Lambda-1-s+i\varpi} = y^{-\lambda-1-s+i\varpi}y^{-n},
\qquad y^{\Lambda-s+i\varpi} = y^{\lambda-s+i\varpi}y^n.
\end{equation}
Since the factors $y^{-n}$ and $y^n$ change with $n$, they must remain inside their respective sums and cannot be pulled out as a common prefactor.

It is convenient to collect the second terms into a separate function.
For either branch $\lambda\in\{\nu,-\nu-1\}$, we define
\begin{equation}
\begin{aligned}
H_\lambda^{\mathrm{hyp}}(y) ={}&
\frac{\Gamma(1-2i\varpi)}{S_0^\lambda} \sum_{n=-\infty}^{\infty} a_n^{(\lambda)} y^{\Lambda-s+i\varpi}
\frac{\Gamma(2\Lambda+1)}{\Gamma(\Lambda+1+s-i\varpi) \Gamma(\Lambda+1-s-i\varpi)} \\
&\times {}_2F_1\left(-\Lambda+s-i\varpi,-\Lambda-s-i\varpi; -2\Lambda;y^{-1}\right) .
\end{aligned}
\label{eq:hd-Hlambda-hyp}
\end{equation}
The definition Eq.~\eqref{eq:S0}, together with the reversed ordering Eq.~\eqref{eq:comp-seq}, implies that both branches share the same normalization,
\begin{equation}
S_0^{-\nu-1} = \sum_{n=-\infty}^{\infty}a_{-n}^{(\nu)} = S_0^\nu.
\label{eq:hd-S0-comp}
\end{equation}

Summed with the $\nu$ sequence, the second term on the r.h.s. of Eq.~\eqref{eq:hd-xfm-Gn} gives $H_\nu^{\mathrm{hyp}}(y)$ by construction.
The first term looks different, but it turns out to be the same function for the companion branch.
To see this, one introduces a new summation index $n'=-n$ and the companion branch $\lambda'=-\nu-1$, so that the combined index becomes
\begin{equation}
\Lambda'\equiv n'+\lambda' = -n-\nu-1 = -\Lambda-1.
\label{eq:hd-first-term-reidx}
\end{equation}
Under $\Lambda\to-\Lambda-1$, the first term on the r.h.s. of Eq.~\eqref{eq:hd-xfm-Gn} indeed becomes $H_{-\nu-1}^{\mathrm{hyp}}(y)$.
Therefore, Eq.~\eqref{eq:hd-hyp-expansion} splits into two pieces,
\begin{equation}
H(z) = H_\nu^{\mathrm{hyp}}(1-z) + H_{-\nu-1}^{\mathrm{hyp}}(1-z).
\label{eq:hd-H-split}
\end{equation}

Each Gauss series in Eq.~\eqref{eq:hd-Hlambda-hyp} converges for $|y|>1$, that is, outside the horizon.
With the minimal coefficients, the bilateral sums also converge there, as shown in Appx.~\ref{appD}, and they are extended elsewhere by analytic continuation.
In this region, each branch is a sum of powers of $y$ of the form
\begin{equation}
y^{\lambda-s+i\varpi+k},
\qquad k\in\mathbb Z.
\label{eq:hd-hyp-pow-class}
\end{equation}
In other words, the powers within one branch differ from one another only by integers, while their common non-integer part is fixed by $\lambda$.
As a result, after continuation once around a sufficiently large circle in the $y$-plane, the two branches come back multiplied by the respective factors
\begin{equation}
e^{2\pi i(\nu-s+i\varpi)}, \qquad e^{2\pi i(-\nu-1-s+i\varpi)} .
\end{equation}
These factors differ from each other as long as $2\nu+1\notin\mathbb Z$, so that the two branches can always be told apart by this property.

This property has an important consequence.
The coefficients of the differential operator in Eq.~\eqref{eq:hd-spec-CHE} are rational functions, which return to their original values after going once around such a circle.
Therefore, the operator does not mix the two classes of powers, and when it acts on Eq.~\eqref{eq:hd-H-split}, the contributions of the two classes cannot cancel each other for generic $\nu$.
Since the sum is a solution, each piece must vanish separately, namely,
\begin{equation}
\mathcal L_{\mathrm H} \left[H_\nu^{\mathrm{hyp}}(1-z)\right]=0,
\qquad \mathcal L_{\mathrm H} \left[H_{-\nu-1}^{\mathrm{hyp}}(1-z)\right]=0.
\label{eq:hd-two-solutions}
\end{equation}
In other words, each of the two terms in Eq.~\eqref{eq:hd-H-split} is a solution in its own right, and the two are linearly independent.

The above representation converges at large distances, but the incoming and outgoing waves, which oscillate as $e^{\pm i\omega r}$, are hidden in the sum over $n$ rather than displayed term by term.
To make them explicit, we turn to the Coulomb wave functions, which solve the wave equation with a $1/r$ potential and a centrifugal barrier and whose behavior at large distances is well known.
To this end, we introduce the dimensionless argument~\cite{agr-qnm-020,agr-qnm-075}
\begin{equation}
\hat z = \frac{i\alpha}{2}(z-1) = -\varpi(z-1) = \varpi y = \omega r.
\label{eq:hd-correct-C-arg}
\end{equation}
The combinations of the Heun parameters that enter the Coulomb representation are
\begin{equation}
\frac{\delta}{\alpha}=i\varpi, \qquad i\hat\eta=-\frac{\delta}{\alpha}=-i\varpi,
\qquad \hat\eta=-\varpi,
\end{equation}
and
\begin{equation}
\tau = \frac{1}{4} \left(3\beta+\gamma+\frac{2\delta}{\alpha}\right) = \frac{s}{2}-i\varpi,
\qquad \frac{\beta+\gamma+2}{2} = s+1-i\varpi.
\label{eq:hd-C-parameter-map}
\end{equation}
For later convenience, we also define the frequency-dependent constant
\begin{equation}
\mathcal N = (i\varpi)^\tau \exp\left(-\frac{i\pi\tau}{2}-i\varpi\right).
\label{eq:hd-N}
\end{equation}
On the branch chosen in Eq.~\eqref{eq:hd-freq-sheet}, one has
\begin{equation}
(i\varpi)^\tau e^{-i\pi\tau/2} =
\exp\left[\tau\left(\ln\varpi+\frac{i\pi}{2}\right) -\frac{i\pi\tau}{2}\right] = \varpi^\tau.
\label{eq:hd-N-phase}
\end{equation}
Therefore, $\mathcal N=\varpi^\tau e^{-i\varpi}$ for real positive frequencies.
We nonetheless keep the unsimplified form Eq.~\eqref{eq:hd-N}, which follows the same phase convention as the coefficients defined earlier.

For the regular Coulomb function, we adopt the normalization
\begin{equation}
F_\Lambda(-\varpi,\hat z) = 2^\Lambda\hat z^{\Lambda+1}e^{-i\hat z} \frac{\Gamma(\Lambda+1+i\varpi)}
{\Gamma(2\Lambda+2)} \Phi\left(\Lambda+1+i\varpi,2\Lambda+2;2i\hat z\right),
\label{eq:hd-reg-C}
\end{equation}
where $\Phi(a,c;w)={}_1F_1(a;c;w)$ is the Kummer confluent hypergeometric function.
Different normalizations of the regular Coulomb function are used in the literature.
We emphasize that the series coefficients below are tied to Eq.~\eqref{eq:hd-reg-C}, and they have to be modified accordingly if another normalization is adopted.

In terms of these functions, we define the auxiliary Coulomb sum
\begin{equation}
\mathcal F_\lambda(\hat z) = \frac{1}{S_0^\lambda} \sum_{n=-\infty}^{\infty} (-i)^n
\frac{(\lambda+1-i\varpi)_n}{(\lambda+1+i\varpi)_n} a_n^{(\lambda)} F_{n+\lambda}(-\varpi,\hat z).
\label{eq:hd-auxiliary-C-sum}
\end{equation}
Here, each Coulomb function satisfies the Coulomb wave equation
\begin{equation}
F_\Lambda'' + \left[1+\frac{2\varpi}{\hat z} -\frac{\Lambda(\Lambda+1)}{\hat z^2}\right]F_\Lambda=0.
\label{eq:hd-C-equation}
\end{equation}

Multiplying the Coulomb sum by the appropriate prefactor, we obtain a candidate solution of the Heun equation,
\begin{equation}
H_\lambda^{\mathrm C}(y) =
\left. \mathcal N e^{i\hat z} \hat z^{-s-1+i\varpi} \mathcal F_\lambda(\hat z)\right|_{\hat z=\varpi y}.
\label{eq:hd-Hlambda-C}
\end{equation}
Explicitly,
\begin{equation}
H_\lambda^{\mathrm C}(y) = \frac{\mathcal N e^{i\varpi y} (\varpi y)^{-s-1+i\varpi}}{S_0^\lambda}
\sum_{n=-\infty}^{\infty} (-i)^n \frac{(\lambda+1-i\varpi)_n}{(\lambda+1+i\varpi)_n} a_n^{(\lambda)}
F_{n+\lambda}(-\varpi,\varpi y).
\label{eq:hd-Hlambda-C-expl-y}
\end{equation}

To verify that Eq.~\eqref{eq:hd-Hlambda-C} indeed solves the Heun equation, one first rewrites Eq.~\eqref{eq:hd-spec-CHE} in the variable $\hat z$, which gives
\begin{equation}
\frac{d^2H}{d\hat z^2} +
\left[-2i+ \frac{1-2i\varpi}{\hat z-\varpi} + \frac{2s+1}{\hat z}\right]\frac{dH}{d\hat z}
+ \left[-\frac{2i(s+1)}{\hat z-\varpi} -\frac{L-s(s+1)}{\hat z(\hat z-\varpi)}\right]H = 0.
\label{eq:hd-CHE-C-variable}
\end{equation}
Substituting the expansion Eq.~\eqref{eq:hd-Hlambda-C-expl-y}, one proceeds as in the derivation of Eq.~\eqref{eq:hd-combined-deriv}, now using the recurrence relations for the first derivative of $F_\Lambda$.
It is straightforward to show that the substitution leads precisely to the same recurrence Eq.~\eqref{eq:recurrence}, with the coefficients given in Eqs.~\eqref{eq:An}-\eqref{eq:Cn}.
Therefore, Eq.~\eqref{eq:hd-Hlambda-C} solves the same Heun equation as Eq.~\eqref{eq:hd-Hlambda-hyp}, and it does so with the same coefficients $a_n^{(\lambda)}$.

We now have two series for each branch, one built from Gauss functions and the other from Coulomb functions, and the next step is to find the constant ratio between them.
To this end, we express both in the same variable $\hat z=\varpi y=\omega r$.
We note that a coefficient of a power of $y$ cannot be identified directly with that of the same power of $\hat z$, since the power of $\varpi$ relating the two is part of the connection coefficient.

We will need the defining series of the two hypergeometric functions,
\begin{equation}
{}_2F_1(a,b;c;u) = \sum_{j=0}^{\infty} \frac{(a)_j(b)_j}{(c)_j\,j!}u^j, \qquad |u|<1,
\label{eq:hd-Gauss-defining-series}
\end{equation}
and
\begin{equation}
\Phi(a,c;w) = \sum_{j=0}^{\infty} \frac{(a)_j}{(c)_j\,j!}w^j.
\label{eq:hd-Phi-series}
\end{equation}

For the Gauss representation, substituting Eq.~\eqref{eq:hd-Gauss-defining-series} into Eq.~\eqref{eq:hd-Hlambda-hyp} gives a double series,
\begin{equation}
\begin{aligned}
H_\lambda^{\mathrm{hyp}}(y) ={}&
\frac{\Gamma(1-2i\varpi)}{S_0^\lambda} \sum_{n=-\infty}^{\infty} \sum_{j=0}^{\infty} a_n^{(\lambda)}
\frac{\Gamma(2n+2\lambda+1)}{\Gamma(n+\lambda+1+s-i\varpi) \Gamma(n+\lambda+1-s-i\varpi)} \\
&\times \frac{(-n-\lambda+s-i\varpi)_j (-n-\lambda-s-i\varpi)_j}{(-2n-2\lambda)_j\,j!}
y^{\lambda-s+i\varpi+n-j}.
\end{aligned}
\label{eq:hd-hyp-double-series}
\end{equation}
Terms with different $n$ and $j$ may carry the same power of $\hat z$.
To collect the coefficient of $\hat z^{\lambda-s+i\varpi+k}$, one sets
\begin{equation}
k=n-j, \qquad n\geq k ,
\end{equation}
and rewrites the result as a single series,
\begin{equation}
H_\lambda^{\mathrm{hyp}}(y) =
\hat z^{\lambda-s+i\varpi} \sum_{k=-\infty}^{\infty} h_k^{(\lambda)}\hat z^k,
\end{equation}
where
\begin{equation}
\begin{aligned}
h_k^{(\lambda)} ={}& \frac{\Gamma(1-2i\varpi) \varpi^{-\lambda+s-i\varpi-k}}{S_0^\lambda}
\sum_{n=k}^{\infty} a_n^{(\lambda)} \frac{\Gamma(2n+2\lambda+1)}
{\Gamma(n+\lambda+1+s-i\varpi) \Gamma(n+\lambda+1-s-i\varpi)} \\
&\times \frac{(-n-\lambda+s-i\varpi)_{n-k} (-n-\lambda-s-i\varpi)_{n-k}}{(-2n-2\lambda)_{n-k}(n-k)!}.
\end{aligned}
\label{eq:hd-hyp-gen-coef}
\end{equation}

For the Coulomb representation, one first inserts Eq.~\eqref{eq:hd-reg-C} into Eq.~\eqref{eq:hd-Hlambda-C}, which gives
\begin{equation}
\begin{aligned}
H_\lambda^{\mathrm C}(y) ={}&
\frac{\mathcal N\,2^\lambda}{S_0^\lambda} \hat z^{\lambda-s+i\varpi} \sum_{n=-\infty}^{\infty}
(-2i)^n\hat z^n \frac{(\lambda+1-i\varpi)_n}{(\lambda+1+i\varpi)_n} a_n^{(\lambda)} \\
&\times \frac{\Gamma(n+\lambda+1+i\varpi)}{\Gamma(2n+2\lambda+2)}
\Phi\left(n+\lambda+1+i\varpi,2n+2\lambda+2;2i\hat z\right) .
\end{aligned}
\label{eq:hd-C-Phi-subst}
\end{equation}
Upon inserting Eq.~\eqref{eq:hd-Phi-series}, the term with indices $n$ and $j$ carries the power
\begin{equation}
\hat z^{\lambda-s+i\varpi+n+j}.
\label{eq:hd-C-Laurent-pow}
\end{equation}
Collecting the coefficient of $\hat z^{\lambda-s+i\varpi+k}$ now requires
\begin{equation}
k=n+j, \qquad n\leq k ,
\end{equation}
and one obtains
\begin{equation}
H_\lambda^{\mathrm C}(y) = \hat z^{\lambda-s+i\varpi} \sum_{k=-\infty}^{\infty} c_k^{(\lambda)}\hat z^k,
\end{equation}
where
\begin{equation}
c_k^{(\lambda)} = \frac{\mathcal N\,2^\lambda(2i)^k}{S_0^\lambda}
\sum_{n=-\infty}^{k} (-1)^n \frac{(\lambda+1-i\varpi)_n}{(\lambda+1+i\varpi)_n}
a_n^{(\lambda)} \frac{\Gamma(n+\lambda+1+i\varpi) (n+\lambda+1+i\varpi)_{k-n}}
{\Gamma(2n+2\lambda+2) (2n+2\lambda+2)_{k-n}(k-n)!}.
\label{eq:hd-C-gen-coef}
\end{equation}
We note that the Gauss coefficient involves the terms with $n\geq k$, whereas the Coulomb coefficient involves those with $n\leq k$.
The two coefficients are therefore built from different parts of the same sequence $a_n^{(\lambda)}$.

In the region where both converge, the two solutions share the same non-integer power $\hat z^{\lambda-s+i\varpi}$, multiplied by a series in integer powers.
In the language used above, they belong to the same class of powers.
Since the Heun equation is of second order, it has only two independent solutions, and for generic $2\lambda+1\notin\mathbb Z$, each class contains just one of them, up to a constant factor.
In other words, the two solutions must be proportional to each other,
\begin{equation}
H_\lambda^{\mathrm{hyp}}(y) = \Xi_\lambda H_\lambda^{\mathrm C}(y).
\label{eq:hd-Xi-matching}
\end{equation}
Consequently, the proportionality constant can be read off from any single pair of coefficients,
\begin{equation}
\Xi_\lambda = \frac{h_k^{(\lambda)}}{c_k^{(\lambda)}} ,
\label{eq:hd-Xi-gen-k}
\end{equation}
for every $k$ for which the denominator is nonzero.
Apparently, the ratio does not depend on $k$, because the complete solutions are proportional.
Therefore, matching one coefficient is sufficient to determine the constant.

Following Ref.~\cite{agr-qnm-075}, we choose $k=0$.
For the Gauss expansion, this means $j=n$ and $n\geq0$.
The finite-product identity
\begin{equation}
(a-n)_n=(-1)^n(1-a)_n
\end{equation}
gives
\begin{equation}
(-n-\lambda+s-i\varpi)_n = (-1)^n(\lambda+1-s+i\varpi)_n,
\label{eq:hd-neg-Poch-one}
\end{equation}
\begin{equation}
(-n-\lambda-s-i\varpi)_n = (-1)^n(\lambda+1+s+i\varpi)_n,
\label{eq:hd-neg-Poch-two}
\end{equation}
and
\begin{equation}
(-2n-2\lambda)_n = (-1)^n \frac{\Gamma(2n+2\lambda+1)}{\Gamma(n+2\lambda+1)}.
\label{eq:hd-neg-Poch-three}
\end{equation}
Therefore, the Gamma factor $\Gamma(2n+2\lambda+1)$ in Eq.~\eqref{eq:hd-hyp-gen-coef} cancels against the same factor in Eq.~\eqref{eq:hd-neg-Poch-three}.
Also, the two numerator Pochhammer symbols combine into
\begin{equation}
(\lambda+1-s+i\varpi)_n (\lambda+1+s+i\varpi)_n =
\frac{\Gamma(n+\lambda+1-s+i\varpi) \Gamma(n+\lambda+1+s+i\varpi)}
{\Gamma(\lambda+1-s+i\varpi) \Gamma(\lambda+1+s+i\varpi)}.
\end{equation}
Combining these identities, one finds
\begin{equation}
h_0^{(\lambda)} = \frac{\Gamma(1-2i\varpi) \varpi^{-\lambda+s-i\varpi}}
{S_0^\lambda \Gamma(\lambda+1-s+i\varpi) \Gamma(\lambda+1+s+i\varpi)} V_\lambda,
\label{eq:hd-hyp-k0}
\end{equation}
where the remaining sum is precisely $V_\lambda$ defined in Eq.~\eqref{eq:V-lambda}.

For the Coulomb expansion at $k=0$, one instead has $j=-n$ and $n\leq0$.
Using the definition of the Pochhammer symbol in terms of Gamma functions, one finds
\begin{equation}
\begin{aligned}
&\Gamma(n+\lambda+1+i\varpi) (n+\lambda+1+i\varpi)_{-n} \\
&\qquad= \Gamma(n+\lambda+1+i\varpi) \frac{\Gamma(\lambda+1+i\varpi)}{\Gamma(n+\lambda+1+i\varpi)} =
\Gamma(\lambda+1+i\varpi),
\end{aligned}
\label{eq:hd-C-gamma-one}
\end{equation}
and
\begin{equation}
\Gamma(2n+2\lambda+2) (2n+2\lambda+2)_{-n} = \Gamma(n+2\lambda+2) = \Gamma(2\lambda+2)(2\lambda+2)_n.
\label{eq:hd-C-gamma-two}
\end{equation}
Therefore,
\begin{equation}
c_0^{(\lambda)} = \frac{\mathcal N\,2^\lambda \Gamma(\lambda+1+i\varpi)}
{S_0^\lambda\Gamma(2\lambda+2)} U_\lambda,
\label{eq:hd-C-k0}
\end{equation}
where $U_\lambda$ is given by Eq.~\eqref{eq:U-lambda}.

Taking the ratio of Eqs.~\eqref{eq:hd-hyp-k0} and~\eqref{eq:hd-C-k0} and substituting Eq.~\eqref{eq:hd-N} gives
\begin{equation}
\begin{aligned}
\Xi_\lambda ={}& 2^{-\lambda} \varpi^{-\lambda+s-i\varpi} (i\varpi)^{-\tau} e^{i\pi\tau/2+i\varpi} \\
&\times \frac{\Gamma(1-2i\varpi)\Gamma(2\lambda+2)}
{\Gamma(\lambda+1+i\varpi) \Gamma(\lambda+1-s+i\varpi) \Gamma(\lambda+1+s+i\varpi)}
\frac{V_\lambda}{U_\lambda}.
\end{aligned}
\end{equation}
Using $\tau=s/2-i\varpi$ and the branch Eq.~\eqref{eq:hd-freq-sheet}, the powers of the frequency combine as
\begin{equation}
\varpi^{-\lambda+s-i\varpi} (i\varpi)^{-\tau}e^{i\pi\tau/2} = \varpi^{-\lambda+s-i\varpi-\tau} =
\varpi^{-\lambda+s/2} = (i\varpi)^{-(\lambda-s/2)} e^{i\pi(\lambda-s/2)/2}.
\label{eq:hd-Xi-pow-simpl}
\end{equation}
We therefore arrive at the expression quoted in Appx.~\ref{appA},
\begin{equation}
\Xi_\lambda = 2^{-\lambda} (i\varpi)^{-(\lambda-s/2)}
\exp\left[\frac{i\pi}{2}\left(\lambda-\frac{s}{2}\right) +i\varpi\right]
G_\lambda\frac{V_\lambda}{U_\lambda}, \tag{\ref{eq:Xi-lambda}}
\end{equation}
with
\begin{equation}
G_\lambda = \frac{\Gamma(1-2i\varpi)\Gamma(2\lambda+2)}
{\Gamma(\lambda+1+i\varpi) \Gamma(\lambda+1-s+i\varpi) \Gamma(\lambda+1+s+i\varpi)}, \tag{\ref{eq:G-lambda}}
\end{equation}
and the same calculation applies to both $\lambda=\nu$ and $\lambda=-\nu-1$, where Eq.~\eqref{eq:comp-seq} provides the companion coefficients.

Collecting the two branches, the exact connection formula reads
\begin{equation}
H(z) = \Xi_\nu H_\nu^{\mathrm C}(1-z) + \Xi_{-\nu-1}H_{-\nu-1}^{\mathrm C}(1-z).
\label{eq:hd-H-C-combination}
\end{equation}
Combined with Eq.~\eqref{eq:heun-sol}, it gives the physical wave explicitly in terms of the Coulomb sums,
\begin{equation}
f(\omega,x) = \mathcal N\, \varpi^{-s-1+i\varpi} \left(\frac{y}{y-1}\right)^{i\varpi}
\left[\Xi_\nu\mathcal F_\nu(\varpi y) + \Xi_{-\nu-1}\mathcal F_{-\nu-1}(\varpi y)\right] ,
\label{eq:hd-phys-C-sum}
\end{equation}
where the prefactors simplify according to
\begin{equation}
y^{s+1}e^{-i\varpi y_*} e^{i\varpi y} (\varpi y)^{-s-1+i\varpi} =
\varpi^{-s-1+i\varpi} y^{i\varpi}(y-1)^{-i\varpi} =
\varpi^{-s-1+i\varpi} \left(\frac{y}{y-1}\right)^{i\varpi}.
\end{equation}

Now, we proceed to extract the incoming and outgoing waves.
Each regular Coulomb function is a standing wave, namely, a superposition of an incoming and an outgoing wave.
To separate the two, we employ the Kummer connection formula~\cite{book-methods-mathematical-physics-NIST}
\begin{equation}
\Phi(a,c;w) = \frac{\Gamma(c)}{\Gamma(c-a)} e^{i\pi a}\Psi(a,c;w)
+ \frac{\Gamma(c)}{\Gamma(a)} e^{i\pi(a-c)}e^w \Psi(c-a,c;e^{-i\pi}w),
\label{eq:hd-Kummer-connection}
\end{equation}
where $\Psi(a,c;w)=U(a,c,w)$ is the irregular confluent hypergeometric function, which behaves as a pure power at large argument.
With the prefactor $e^{-i\hat z}$ of Eq.~\eqref{eq:hd-reg-C}, the first term on the r.h.s. gives the incoming wave, and the second, owing to the factor $e^w$, gives the outgoing one.
For real positive frequencies, $w=2i\hat z$ with $\hat z>0$, and the rotated argument in the second term is
\begin{equation}
e^{-i\pi}w=-2i\hat z,
\end{equation}
with the logarithms
\begin{equation}
\operatorname{Log}(2i\hat z) = \ln(2\hat z)+\frac{i\pi}{2},
\qquad \operatorname{Log}(-2i\hat z) = \ln(2\hat z)-\frac{i\pi}{2}.
\label{eq:hd-Kummer-arg-logs}
\end{equation}
We emphasize that the direction of this rotation is part of the connection formula and must be kept consistently.

For the Coulomb function Eq.~\eqref{eq:hd-reg-C}, one substitutes
\begin{equation}
a=\Lambda+1+i\varpi, \qquad c=2\Lambda+2,
\end{equation}
and Eq.~\eqref{eq:hd-Kummer-connection} becomes
\begin{equation}
\begin{aligned}
& \Phi(\Lambda+1+i\varpi,2\Lambda+2;2i\hat z) \\
&= \frac{\Gamma(2\Lambda+2)}{\Gamma(\Lambda+1-i\varpi)} e^{i\pi(\Lambda+1+i\varpi)}
\Psi(\Lambda+1+i\varpi,2\Lambda+2;2i\hat z) \\
&\quad+ \frac{\Gamma(2\Lambda+2)}{\Gamma(\Lambda+1+i\varpi)} e^{-i\pi(\Lambda+1-i\varpi)}
e^{2i\hat z} \Psi(\Lambda+1-i\varpi,2\Lambda+2;-2i\hat z).
\end{aligned}
\label{eq:hd-Kummer-spec}
\end{equation}
When this is inserted into the Coulomb sum, many factors cancel.
For the first term on the r.h.s. of Eq.~\eqref{eq:hd-Kummer-spec}, the Gamma and Pochhammer factors simplify as
\begin{equation}
\frac{(\lambda+1-i\varpi)_n}{(\lambda+1+i\varpi)_n}
\frac{\Gamma(n+\lambda+1+i\varpi)}{\Gamma(n+\lambda+1-i\varpi)} =
\frac{\Gamma(n+\lambda+1-i\varpi)}{\Gamma(\lambda+1-i\varpi)} \frac{\Gamma(\lambda+1+i\varpi)}
{\Gamma(n+\lambda+1+i\varpi)} \frac{\Gamma(n+\lambda+1+i\varpi)}{\Gamma(n+\lambda+1-i\varpi)} =
\frac{\Gamma(\lambda+1+i\varpi)}{\Gamma(\lambda+1-i\varpi)} ,
\label{eq:hd-in-Gamma-cancel}
\end{equation}
while the remaining index-dependent numerical factors satisfy
\begin{equation}
(-i)^n2^{n+\lambda} e^{i\pi(n+\lambda+1+i\varpi)} = 2^\lambda(2i)^n e^{i\pi(\lambda+1+i\varpi)}.
\end{equation}
For the second term, the factor $\Gamma(n+\lambda+1+i\varpi)$ in the Coulomb function cancels completely, and the corresponding identity for the numerical factors reads
\begin{equation}
(-i)^n2^{n+\lambda} e^{-i\pi(n+\lambda+1-i\varpi)} =
2^\lambda(-1)^n(-2i)^n e^{-i\pi(\lambda+1-i\varpi)}.
\end{equation}

Restoring the prefactor in Eq.~\eqref{eq:hd-Hlambda-C}, we obtain the exact splitting of each branch into an incoming and an outgoing part,
\begin{equation}
H_\lambda^{\mathrm C}(y) = H_\lambda^{\mathrm C,\odot}(y) + H_\lambda^{\mathrm C,\otimes}(y),
\label{eq:hd-C-exact-split}
\end{equation}
where
\begin{equation}
\begin{aligned}
H_\lambda^{\mathrm C,\odot}(y) ={}& \frac{\mathcal N\,2^\lambda}{S_0^\lambda} e^{i\pi(\lambda+1+i\varpi)}
\frac{\Gamma(\lambda+1+i\varpi)}{\Gamma(\lambda+1-i\varpi)} \hat z^{\lambda-s+i\varpi} \\
&\times \sum_{n=-\infty}^{\infty} a_n^{(\lambda)}(2i\hat z)^n
\Psi\left(n+\lambda+1+i\varpi,2n+2\lambda+2;2i\hat z\right),
\end{aligned}
\label{eq:hd-exact-odot-series}
\end{equation}
and
\begin{equation}
\begin{aligned}
H_\lambda^{\mathrm C,\otimes}(y) ={}& \frac{\mathcal N\,2^\lambda}{S_0^\lambda}
e^{-i\pi(\lambda+1-i\varpi)} e^{2i\hat z} \hat z^{\lambda-s+i\varpi} \\
&\times \sum_{n=-\infty}^{\infty} (-1)^n \frac{(\lambda+1-i\varpi)_n}{(\lambda+1+i\varpi)_n}
a_n^{(\lambda)}(-2i\hat z)^n \\
&\hspace{17mm}\times \Psi\left(n+\lambda+1-i\varpi,2n+2\lambda+2;-2i\hat z\right) .
\end{aligned}
\label{eq:hd-exact-otimes-series}
\end{equation}
The superscripts $\odot$ and $\otimes$ label the incoming and the outgoing parts, respectively.
Both expressions are still exact, and their behavior at large distances is worked out in the following appendix.

\section{Next-to-leading order from the irregular Coulomb sums}\label{appC}

In this appendix, we extract the asymptotic waves from the exact expressions of Appx.~\ref{appB}, first at leading order and then at next-to-leading order.
Far from the black hole, the argument of the irregular functions is large, and one can employ the expansion~\cite{book-methods-mathematical-physics-NIST}
\begin{equation}
\Psi(a,c;w) \sim w^{-a} \left[1-\frac{a(1+a-c)}{w}+O(w^{-2})\right],
\label{eq:hd-Psi-asymp}
\end{equation}
and, for the time being, let us focus on the leading-order contribution coming from $w^{-a}$.
Nonetheless, the resulting waveform still involves a sum over $n$, weighted by the minimal sequence $a_n^{(\lambda)}$.

For the incoming wave, denoted by $\odot$, one finds
\begin{equation}
(2i\hat z)^n \Psi(n+\lambda+1+i\varpi,2n+2\lambda+2;2i\hat z) \sim
(2i\hat z)^n (2i\hat z)^{-n-\lambda-1-i\varpi} = (2i\hat z)^{-\lambda-1-i\varpi}.
\label{eq:hd-odot-idx-cancel}
\end{equation}
The situation simplifies significantly, since the above factor does not depend on the index $n$.
As a result, the remaining sum over the coefficients is simply $S_0^\lambda$, which cancels the normalization in Eq.~\eqref{eq:hd-exact-odot-series}.
In other words, at leading order, every term of the series contributes the same incoming wave, and only the sum of the coefficients matters.
Using the first logarithm in Eq.~\eqref{eq:hd-Kummer-arg-logs}, the prefactor becomes
\begin{equation}
2^\lambda e^{i\pi(\lambda+1+i\varpi)} \hat z^{\lambda-s+i\varpi} (2i\hat z)^{-\lambda-1-i\varpi} =
2^{-1-i\varpi} e^{i\pi(\lambda+1+i\varpi)/2} \hat z^{-s-1}.
\label{eq:hd-odot-lead-pow}
\end{equation}

Similarly, for the outgoing wave, denoted by $\otimes$, one has
\begin{equation}
(-2i\hat z)^n \Psi(n+\lambda+1-i\varpi,2n+2\lambda+2;-2i\hat z) \sim
(-2i\hat z)^n (-2i\hat z)^{-n-\lambda-1+i\varpi} = (-2i\hat z)^{-\lambda-1+i\varpi}.
\label{eq:hd-otimes-idx-cancel}
\end{equation}
Again, the factor does not depend on $n$, and the remaining sum is recognized as $S_\pi^\lambda$ defined in Appx.~\ref{appA},
\begin{equation}
S_\pi^\lambda = \sum_{n=-\infty}^{\infty} (-1)^n \frac{(\lambda+1-i\varpi)_n}{(\lambda+1+i\varpi)_n}
a_n^{(\lambda)}. \tag{\ref{eq:Spi}}
\end{equation}
Using the second logarithm in Eq.~\eqref{eq:hd-Kummer-arg-logs}, the prefactor becomes
\begin{equation}
2^\lambda e^{-i\pi(\lambda+1-i\varpi)} \hat z^{\lambda-s+i\varpi} (-2i\hat z)^{-\lambda-1+i\varpi} =
2^{-1+i\varpi} e^{-i\pi(\lambda+1-i\varpi)/2} \hat z^{-s-1+2i\varpi}.
\label{eq:hd-otimes-lead-pow}
\end{equation}

It is useful to give names to the coefficients of these powers of the Coulomb argument,
\begin{equation}
\mathcal K_\lambda^\odot = \mathcal N\,2^{-1-i\varpi} e^{i\pi(\lambda+1+i\varpi)/2}
\frac{\Gamma(\lambda+1+i\varpi)}{\Gamma(\lambda+1-i\varpi)},
\label{eq:hd-Kodot}
\end{equation}
\begin{equation}
\mathcal K_\lambda^\otimes =
\mathcal N\,2^{-1+i\varpi} e^{-i\pi(\lambda+1-i\varpi)/2} \frac{S_\pi^\lambda}{S_0^\lambda} ,
\label{eq:hd-Kotimes}
\end{equation}
so that the leading-order contributions are
\begin{equation}
H_\lambda^{\mathrm C,\odot}(y) \sim \mathcal K_\lambda^\odot {\hat z}^{-s-1},
\label{eq:hd-C-odot-asymp}
\end{equation}
and
\begin{equation}
H_\lambda^{\mathrm C,\otimes}(y) \sim \mathcal K_\lambda^\otimes e^{2i{\hat z}}{\hat z}^{-s-1+2i\varpi}.
\label{eq:hd-C-otimes-asymp}
\end{equation}

So far, the two branches $\lambda=\nu$ and $\lambda=-\nu-1$ have been treated separately.
To combine them, we show that the incoming and the outgoing parts of the companion branch are proportional to those of the $\nu$ branch.
To this end, we use the Kummer transformation~\cite{book-methods-mathematical-physics-NIST}
\begin{equation}
\Psi(a,c;w) = w^{1-c}\Psi(1+a-c,2-c;w),
\label{eq:hd-Psi-idx-xfm}
\end{equation}
and, as in Appx.~\ref{appB}, we set $\lambda'=-\nu-1$ and $n'=-n$, so that the total index changes from $\Lambda=n+\nu$ to $-\Lambda-1$.
For the incoming irregular function, this gives
\begin{equation}
\Psi(-\Lambda+i\varpi,-2\Lambda;2i\hat z) =
(2i\hat z)^{2\Lambda+1} \Psi(\Lambda+1+i\varpi,2\Lambda+2;2i\hat z).
\label{eq:hd-Psi-comp-odot}
\end{equation}
For the outgoing irregular function, one has
\begin{equation}
\Psi(-\Lambda-i\varpi,-2\Lambda;-2i\hat z) =
(-2i\hat z)^{2\Lambda+1} \Psi(\Lambda+1-i\varpi,2\Lambda+2;-2i\hat z).
\label{eq:hd-Psi-comp-otimes}
\end{equation}

For the incoming part, the ratio of the remaining prefactors in Eq.~\eqref{eq:hd-exact-odot-series} reads
\begin{equation}
\frac{H_{-\nu-1}^{\mathrm C,\odot}}{H_\nu^{\mathrm C,\odot}} =
2^{-2\nu-1} (2i)^{2\nu+1} e^{-i\pi(2\nu+1)} \frac{\Gamma(-\nu+i\varpi)\Gamma(\nu+1-i\varpi)}
{\Gamma(-\nu-i\varpi)\Gamma(\nu+1+i\varpi)} ,
\label{eq:hd-comp-odot-ratio}
\end{equation}
for which the power factor simplifies to
\begin{equation}
2^{-2\nu-1}(2i)^{2\nu+1} = e^{i\pi(\nu+1/2)}.
\end{equation}
Using the reflection formula
\begin{equation}
\Gamma(w)\Gamma(1-w)=\frac{\pi}{\sin(\pi w)},
\label{eq:hd-gamma-reflection}
\end{equation}
the Gamma ratio becomes
\begin{equation}
\frac{\Gamma(-\nu+i\varpi)\Gamma(\nu+1-i\varpi)}{\Gamma(-\nu-i\varpi)\Gamma(\nu+1+i\varpi)} =
\frac{\sin[\pi(-\nu-i\varpi)]}{\sin[\pi(-\nu+i\varpi)]} =
\frac{\sin[\pi(\nu+i\varpi)]}{\sin[\pi(\nu-i\varpi)]} = \mathscr S_\nu, \tag{\ref{eq:Snu}}
\end{equation}
which is the quantity defined in Appx.~\ref{appA}.
Therefore,
\begin{equation}
H_{-\nu-1}^{\mathrm C,\odot}(y) = \mathscr S_\nu e^{-i\pi(\nu+1/2)} H_\nu^{\mathrm C,\odot}(y).
\label{eq:hd-comp-odot}
\end{equation}

For the outgoing part, the negative-index identity
\begin{equation}
(a)_{-n}=\frac{(-1)^n}{(1-a)_n}
\end{equation}
gives
\begin{equation}
\frac{(-\nu-i\varpi)_{-n}}{(-\nu+i\varpi)_{-n}} = \frac{(\nu+1-i\varpi)_n}{(\nu+1+i\varpi)_n}.
\label{eq:hd-comp-Poch}
\end{equation}
Together with $a_{-n}^{(-\nu-1)}=a_n^{(\nu)}$ and $(-1)^{-n}=(-1)^n$, this implies
\begin{equation}
S_\pi^{-\nu-1}=S_\pi^\nu.
\label{eq:hd-Spi-comp}
\end{equation}
Subsequently, the remaining prefactor ratio is found to be
\begin{equation}
\frac{H_{-\nu-1}^{\mathrm C,\otimes}}{H_\nu^{\mathrm C,\otimes}} =
2^{-2\nu-1} (-2i)^{2\nu+1} e^{i\pi(2\nu+1)} = e^{-i\pi(\nu+1/2)} e^{i\pi(2\nu+1)} = e^{i\pi(\nu+1/2)}.
\label{eq:hd-comp-otimes}
\end{equation}
Therefore, the companion branch is expressed entirely through the $\nu$ branch,
\begin{equation}
H_{-\nu-1}^{\mathrm C}(y) = \mathscr S_\nu e^{-i\pi(\nu+1/2)} H_\nu^{\mathrm C,\odot}(y)
+ e^{i\pi(\nu+1/2)} H_\nu^{\mathrm C,\otimes}(y).
\label{eq:hd-comp-C-split}
\end{equation}

Substituting this into Eq.~\eqref{eq:hd-H-C-combination}, the two branches combine into
\begin{equation}
H(z) = \mathcal Q_\odot H_\nu^{\mathrm C,\odot}(1-z) + \mathcal Q_\otimes H_\nu^{\mathrm C,\otimes}(1-z),
\label{eq:hd-H-Q-combination}
\end{equation}
where
\begin{equation}
\mathcal Q_\odot = \Xi_\nu + \mathscr S_\nu e^{-i\pi(\nu+1/2)} \Xi_{-\nu-1}, \tag{\ref{eq:Qodot}}
\end{equation}
and
\begin{equation}
\mathcal Q_\otimes = \Xi_\nu + e^{i\pi(\nu+1/2)} \Xi_{-\nu-1}. \tag{\ref{eq:Qotimes}}
\end{equation}
These are the combinations quoted in Appx.~\ref{appA}.
In other words, $\mathcal Q_\odot$ and $\mathcal Q_\otimes$ describe how the two branches combine into the incoming and the outgoing waves, respectively.

Before turning to the physical wave, one has to express the powers of the Coulomb argument as powers of $z$, the variable of the Heun function.
Using Eqs.~\eqref{eq:hd-C-odot-asymp} and~\eqref{eq:hd-C-otimes-asymp}, we have
\begin{equation}
H(z)\sim \mathcal Q_\odot\mathcal K_\nu^\odot [\varpi(1-z)]^{-s-1}
+ \mathcal Q_\otimes\mathcal K_\nu^\otimes e^{2i\varpi(1-z)} [\varpi(1-z)]^{-s-1+2i\varpi}.
\label{eq:hd-H-positive-arg-asymp}
\end{equation}
Outside the horizon and for real positive frequencies, $\varpi(1-z)=\varpi y>0$, so that its powers involve only a real logarithm.

On the other hand, $z$ itself is negative there, and its logarithm is taken on the lower bank specified in Eq.~\eqref{eq:hd-lower-bank},
\begin{equation}
\operatorname{Log}z=\ln(-z)-i\pi.
\end{equation}
Since
\begin{equation}
1-z=(-z)\left(1-\frac{1}{z}\right),
\end{equation}
and both factors on the right are positive for real $z<0$, the two logarithms are related by
\begin{equation}
\operatorname{Log}\hat z = \ln\varpi+\operatorname{Log}z+i\pi +\ln\left(1-\frac{1}{z}\right).
\label{eq:hd-C-to-Heun-log}
\end{equation}
Therefore, for any exponent $p$,
\begin{equation}
\hat z^p = \varpi^p e^{i\pi p}z^p \left(1-\frac{1}{z}\right)^p.
\label{eq:hd-C-to-Heun-pow}
\end{equation}
In other words, changing from powers of $\hat z$ to powers of $z$ brings in the phase $e^{i\pi p}$, which has to be kept track of.

For the incoming wave, $p=-s-1$, which gives
\begin{equation}
\hat z^{-s-1} = \varpi^{-s-1} e^{-i\pi(s+1)} z^{-s-1} \left(1-\frac{1}{z}\right)^{-s-1} \sim{}
\varpi^{-s-1} e^{-i\pi(s+1)} z^{-s-1}.
\label{eq:hd-C-to-Heun-odot}
\end{equation}
For the outgoing wave, $p=-s-1+2i\varpi$, and the phase factor is
\begin{equation}
e^{i\pi p} = \exp\left[-i\pi(s+1)+i\pi(2i\varpi)\right] = e^{-i\pi(s+1)-2\pi\varpi}.
\label{eq:hd-C-to-Heun-otimes-phase}
\end{equation}
Consequently,
\begin{equation}
\hat z^{-s-1+2i\varpi} = \varpi^{-s-1+2i\varpi} e^{-i\pi(s+1)-2\pi\varpi} z^{-s-1+2i\varpi}
\left(1-\frac{1}{z}\right)^{-s-1+2i\varpi}.
\label{eq:hd-C-to-Heun-otimes}
\end{equation}
The exponential factor, on the other hand, involves no logarithm and transforms without ambiguity,
\begin{equation}
e^{2i\hat z} = e^{2i\varpi(1-z)} = e^{2i\varpi}e^{-2i\varpi z}.
\label{eq:hd-C-exp-to-Heun}
\end{equation}

Eqs.~\eqref{eq:hd-C-to-Heun-odot}-\eqref{eq:hd-C-exp-to-Heun} put Eq.~\eqref{eq:hd-H-positive-arg-asymp} in the form
\begin{equation}
H(z) \sim D_\odot z^{-s-1} + D_\otimes e^{-2i\varpi z}z^{-s-1+2i\varpi},
\label{eq:hd-Heun-lead-asymp}
\end{equation}
where, with the lower-bank convention, the coefficients are
\begin{equation}
D_\odot = e^{-i\pi(s+1)} \varpi^{-s-1} \mathcal Q_\odot\mathcal K_\nu^\odot,
\label{eq:hd-Dodot}
\end{equation}
and
\begin{equation}
D_\otimes = e^{-i\pi(s+1)-2\pi\varpi+2i\varpi} \varpi^{-s-1+2i\varpi}
\mathcal Q_\otimes\mathcal K_\nu^\otimes.
\label{eq:hd-Dotimes}
\end{equation}
The factor $e^{-2\pi\varpi}$ in Eq.~\eqref{eq:hd-Dotimes} comes from Eq.~\eqref{eq:hd-C-to-Heun-log}, and it is unavoidable as long as $z^{-s-1+2i\varpi}$ is defined on the lower bank.
As shown below, it cancels in the physical amplitude.

We now restore the physical prefactor from Eq.~\eqref{eq:heun-sol}.
For the incoming wave, we have
\begin{equation}
y^{s+1}e^{-i\varpi y_*} D_\odot z^{-s-1} = e^{i\pi(s+1)}D_\odot \left(\frac{y}{y-1}\right)^{s+1}
e^{-i\varpi y_*} = e^{i\pi(s+1)}D_\odot \left(\frac{y}{y-1}\right)^{s+1} e^{-i\omega x}.
\label{eq:hd-phys-odot-subst}
\end{equation}
Since $y/(y-1)\to1$ far from the black hole, the incoming amplitude reads
\begin{equation}
D=e^{i\pi(s+1)}D_\odot.
\label{eq:hd-Heun-to-D}
\end{equation}
Similarly, for the outgoing wave, one finds
\begin{equation}
y^{s+1}e^{-i\varpi y_*} D_\otimes e^{-2i\varpi z} z^{-s-1+2i\varpi} =
e^{i\pi(s+1)+2\pi\varpi-2i\varpi} D_\otimes \left(\frac{y}{y-1}\right)^{s+1} e^{i\omega x}.
\label{eq:hd-phys-otimes-subst}
\end{equation}
Therefore, the outgoing amplitude is
\begin{equation}
C = e^{i\pi(s+1)+2\pi\varpi-2i\varpi}D_\otimes.
\label{eq:hd-Heun-to-C}
\end{equation}
In summary, the two amplitudes are
\begin{equation}
D=e^{i\pi(s+1)}D_\odot, \qquad C=e^{i\pi(s+1)+2\pi\varpi-2i\varpi}D_\otimes.
\label{eq:hd-Heun-to-phys}
\end{equation}

Substituting the above results, one recovers the amplitudes given in Appx.~\ref{appA},
\begin{equation}
C=\mathcal Q_\otimes \mathcal P_\otimes ,
\tag{\ref{eq:C-amplitude}}
\end{equation}
and
\begin{equation}
D=\mathcal Q_\odot\mathcal P_\odot.
\tag{\ref{eq:D-amplitude}}
\end{equation}
In particular, the factor $e^{2\pi\varpi}$ in Eq.~\eqref{eq:hd-Heun-to-C} cancels the factor $e^{-2\pi\varpi}$ in $D_\otimes$.
Apparently, the physical amplitude does not depend on the choice of bank, as it should be.
Here, $\mathcal Q_\odot$ and $\mathcal Q_\otimes$ are defined in Eqs.~\eqref{eq:Qodot} and~\eqref{eq:Qotimes}, while $\mathcal P_\odot$ and $\mathcal P_\otimes$ are given by Eqs.~\eqref{eq:Podot} and~\eqref{eq:Potimes}.
The matching ratios entering $\mathcal Q_\odot$ and $\mathcal Q_\otimes$ are given by Eq.~\eqref{eq:Xi-lambda}, derived in Appx.~\ref{appB}.
The sums are those of Eqs.~\eqref{eq:S0}, \eqref{eq:Spi}, \eqref{eq:U-lambda}, and~\eqref{eq:V-lambda}, and their coefficients, as well as the index $\nu$, are fixed by Eqs.~\eqref{eq:recurrence}-\eqref{eq:an-products}.

Now, let us proceed to the next-to-leading-order contribution, which comes from the second term in the expansion of the irregular function,
\begin{equation}
\Psi(a,c;w)
\sim w^{-a}\left[1-\frac{a(1+a-c)}{w}+O(w^{-2})\right] .
\tag{\ref{eq:hd-Psi-asymp}}
\end{equation}
As the numerator of the fraction in the bracket depends on $n$, evaluating the bilateral sum over $n$ for the bilateral minimal sequence requires the computation of certain moments, which we carry out below.

For the incoming term in Eq.~\eqref{eq:hd-exact-odot-series}, the product entering the correction is
\begin{equation}
a(1+a-c)
=(\Lambda+1+i\varpi)(-\Lambda+i\varpi)
=-\Lambda(\Lambda+1)+i\varpi-\varpi^2.
\end{equation}
Consequently, at each fixed $n$,
\begin{equation}
(2i\hat z)^n \Psi(\Lambda+1+i\varpi,2\Lambda+2;2i\hat z) \sim(2i\hat z)^{-\lambda-1-i\varpi}
\left[1+\frac{\Lambda(\Lambda+1)+\varpi^2-i\varpi}{2i\hat z} +O_n(\hat z^{-2})\right].
\label{eq:nlo-Psi-in}
\end{equation}
The subscript on $O_n$ indicates that the size of the remainder may depend on $n$, so that the estimate is not automatically uniform in $n$.

For the outgoing term in Eq.~\eqref{eq:hd-exact-otimes-series}, we have
\begin{equation}
(-2i\hat z)^n \Psi(\Lambda+1-i\varpi,2\Lambda+2;-2i\hat z) \sim(-2i\hat z)^{-\lambda-1+i\varpi}
\left[1-\frac{\Lambda(\Lambda+1)+\varpi^2+i\varpi}{2i\hat z} +O_n(\hat z^{-2})\right].
\label{eq:nlo-Psi-out}
\end{equation}

To sum these corrections over $n$, one introduces the moments, reminiscent of the sums Eqs.~\eqref{eq:S0} and~\eqref{eq:Spi},
\begin{equation}
T_0^\lambda=\sum_{n\in\mathbb Z}\Lambda(\Lambda+1)a_n^{(\lambda)},
\qquad T_\pi^\lambda=\sum_{n\in\mathbb Z}
\Lambda(\Lambda+1)(-1)^n\frac{(\lambda+1-i\varpi)_n}{(\lambda+1+i\varpi)_n}a_n^{(\lambda)}.
\label{eq:nlo-moments}
\end{equation}
Their convergence follows from the rapid decrease of the minimal sequence, as shown in Appx.~\ref{appD}.
The first moment is obtained by summing the recurrence Eq.~\eqref{eq:recurrence} over $n$ and shifting the indices, which gives
\begin{equation}
0=\sum_{n\in\mathbb Z}
\left(\mathcal A_{n-1}^{(\lambda)}
+\mathcal B_n^{(\lambda)}
+\mathcal C_{n+1}^{(\lambda)}\right)a_n^{(\lambda)}.
\label{eq:nlo-recurrence-sum}
\end{equation}
Substituting Eqs.~\eqref{eq:An}-\eqref{eq:Cn} explicitly, one finds
\begin{equation}
T_0^\lambda=(L-\varpi^2+i\varpi)S_0^\lambda.
\label{eq:nlo-T0}
\end{equation}

The weighted moment $T_\pi^\lambda$ can also be evaluated directly from the three-term recurrence underlying the Mano-Suzuki-Takasugi construction~\cite{agr-qnm-025}, and the related identities among bilateral coefficient sums have been studied in~\cite{agr-qnm-035}.
Here we derive the particular identity required for the next-to-leading-order correction.

For fixed generic parameters, the factorial decay of the minimal sequence and the polynomial growth of the Pochhammer weight imply absolute convergence of the weighted sums below, as elaborated in Appx.~\ref{appD}.
Consequently, the summation indices can be shifted.
First, the Pochhammer identity $(a)_{n+1}=(a+n)(a)_n$, valid for integer $n$ wherever the expressions are defined, gives
\begin{align}
(-1)^{n-1} \frac{(\lambda+1-i\varpi)_{n-1}}{(\lambda+1+i\varpi)_{n-1}} &=
-\frac{\Lambda+i\varpi}{\Lambda-i\varpi} (-1)^n \frac{(\lambda+1-i\varpi)_n}{(\lambda+1+i\varpi)_n},\nb \\
(-1)^{n+1} \frac{(\lambda+1-i\varpi)_{n+1}}{(\lambda+1+i\varpi)_{n+1}} &=
-\frac{\Lambda+1-i\varpi}{\Lambda+1+i\varpi} (-1)^n \frac{(\lambda+1-i\varpi)_n}{(\lambda+1+i\varpi)_n} .
\end{align}
Next, multiplying Eq.~\eqref{eq:recurrence} by the weight appearing in $S_\pi^\lambda$ and summing over $n$, one obtains
\begin{equation}
0= \sum_{n\in\mathbb Z} (-1)^n \frac{(\lambda+1-i\varpi)_n}{(\lambda+1+i\varpi)_n}
\left[\mathcal A_n^{(\lambda)}a_{n+1}^{(\lambda)} +\mathcal B_n^{(\lambda)}a_n^{(\lambda)}
+\mathcal C_n^{(\lambda)}a_{n-1}^{(\lambda)}\right].
\end{equation}
In the first term, replacing the old summation index by $n-1$, and in the third term by $n+1$, puts every contribution in terms of $a_n^{(\lambda)}$.
Using the two weight identities above, we obtain
\begin{equation}
0= \sum_{n\in\mathbb Z} (-1)^n \frac{(\lambda+1-i\varpi)_n}{(\lambda+1+i\varpi)_n}
\biggl[-\frac{\Lambda+i\varpi}{\Lambda-i\varpi} \mathcal A_{n-1}^{(\lambda)} +\mathcal B_n^{(\lambda)}
-\frac{\Lambda+1-i\varpi}{\Lambda+1+i\varpi} \mathcal C_{n+1}^{(\lambda)} \biggr]a_n^{(\lambda)}.
\end{equation}
The shifted coefficients follow explicitly from Eqs.~\eqref{eq:An} and~\eqref{eq:Cn}, and the bracket on the r.h.s. of the above expression can be further simplified to give:
\begin{equation}
-\frac{\Lambda+i\varpi}{\Lambda-i\varpi} \mathcal A_{n-1}^{(\lambda)} +\mathcal B_n^{(\lambda)}
-\frac{\Lambda+1-i\varpi}{\Lambda+1+i\varpi} \mathcal C_{n+1}^{(\lambda)} =
\Lambda(\Lambda+1)-L+5\varpi^2+i\varpi.
\end{equation}
The weighted recurrence sum consequently reduces to
\begin{equation}
0 = \sum_{n\in\mathbb Z} (-1)^n \frac{(\lambda+1-i\varpi)_n}{(\lambda+1+i\varpi)_n}
\left[\Lambda(\Lambda+1)-L+5\varpi^2+i\varpi\right] a_n^{(\lambda)} =
T_\pi^\lambda -\left(L-5\varpi^2-i\varpi\right)S_\pi^\lambda.
\end{equation}
We therefore obtain
\begin{equation}
T_\pi^\lambda = \left(L-5\varpi^2-i\varpi\right)S_\pi^\lambda.
\label{eq:nlo-Tpi}
\end{equation}
The identity holds for both $\lambda=\nu$ and $\lambda=-\nu-1$, and no low- or high-frequency approximation is involved.

We note that the two moments Eqs.~\eqref{eq:nlo-T0} and~\eqref{eq:nlo-Tpi} differ, and this difference matters when they are substituted into Eqs.~\eqref{eq:nlo-Psi-in} and~\eqref{eq:nlo-Psi-out}.
Specifically, when the asymptotic Heun factors are converted into the radial wave, their frequency dependence combines with the physical prefactors and partly cancels, as shown below.

Substituting Eq.~\eqref{eq:nlo-Psi-in} into Eq.~\eqref{eq:hd-exact-odot-series}, one finds that the relative coefficient of $\hat z^{-1}$ is
\begin{equation}
\frac{T_0^\lambda+(\varpi^2-i\varpi)S_0^\lambda}{2iS_0^\lambda}
=\frac{L}{2i},
\end{equation}
while the outgoing counterpart gives
\begin{equation}
-\frac{T_\pi^\lambda+(\varpi^2+i\varpi)S_\pi^\lambda}{2iS_\pi^\lambda}
=-\frac{L-4\varpi^2}{2i}.
\end{equation}
With the definitions Eqs.~\eqref{eq:hd-Kodot} and~\eqref{eq:hd-Kotimes} of $\mathcal K_\lambda^\odot$ and $\mathcal K_\lambda^\otimes$, the leading-order results Eqs.~\eqref{eq:hd-C-odot-asymp} and~\eqref{eq:hd-C-otimes-asymp} are extended to next-to-leading order as
\begin{equation}
H_\lambda^{\mathrm C,\odot}(y)
\sim\mathcal K_\lambda^\odot\hat z^{-s-1}
\left[1+\frac{L}{2i\hat z}+O(\hat z^{-2})\right],
\label{eq:nlo-C-in}
\end{equation}
\begin{equation}
H_\lambda^{\mathrm C,\otimes}(y)
\sim\mathcal K_\lambda^\otimes e^{2i\hat z}
\hat z^{-s-1+2i\varpi}
\left[1-\frac{L-4\varpi^2}{2i\hat z}+O(\hat z^{-2})\right].
\label{eq:nlo-C-out}
\end{equation}
It is noted that the correction factors in Eqs.~\eqref{eq:nlo-C-in} and~\eqref{eq:nlo-C-out} do not depend on $\lambda$.
In other words, the two branches still combine through the same $\mathcal Q_\odot$ and $\mathcal Q_\otimes$ as at leading order, and the correction is common to both.

Now, one can proceed to restore the physical waveforms in the radial variable $y$.
At large distances, the expansion parameter is $1/y=r_h/r$, while the oscillating factors $e^{\pm i\omega x}$ are kept exact.

Substituting $\hat z=\varpi y$ into Eqs.~\eqref{eq:nlo-C-in} and~\eqref{eq:nlo-C-out}, and then using the exact combination Eq.~\eqref{eq:hd-H-Q-combination}, one obtains
\begin{equation}
\begin{aligned}
H(z)\sim{}& \mathcal Q_\odot\mathcal K_\nu^\odot \varpi^{-s-1}y^{-s-1}
\left[1+\frac{L}{2i\varpi y}+O(y^{-2})\right] \\
&+\mathcal Q_\otimes\mathcal K_\nu^\otimes \varpi^{-s-1+2i\varpi}e^{2i\varpi y} y^{-s-1+2i\varpi}
\left[1-\frac{L-4\varpi^2}{2i\varpi y}+O(y^{-2})\right].
\end{aligned}
\label{eq:nlo-H-y-QK}
\end{equation}
The frequency-dependent factors in front are precisely the physical amplitudes already determined in Eqs.~\eqref{eq:D-amplitude} and~\eqref{eq:C-amplitude}, namely,
\begin{equation}
D=\varpi^{-s-1}\mathcal Q_\odot\mathcal K_\nu^\odot,
\qquad C=\varpi^{-s-1+2i\varpi} \mathcal Q_\otimes\mathcal K_\nu^\otimes.
\label{eq:nlo-y-amplitudes}
\end{equation}
These equalities follow by inserting Eqs.~\eqref{eq:hd-Kodot} and \eqref{eq:hd-Kotimes} and comparing with Eqs.~\eqref{eq:Podot} and \eqref{eq:Potimes}.
Therefore, the amplitudes $C$ and $D$, together with their frequency and bank conventions, remain unchanged.
Consequently, the Heun function at large distances reads
\begin{equation}
\begin{aligned}
H(z)\sim{}& D y^{-s-1} \left[1+\frac{L}{2i\varpi y}+O(y^{-2})\right] \\
&+C e^{2i\varpi y}y^{-s-1+2i\varpi} \left[1-\frac{L-4\varpi^2}{2i\varpi y}+O(y^{-2})\right].
\end{aligned}
\label{eq:hd-Heun-NLO}
\end{equation}

We now include the physical prefactor of Eq.~\eqref{eq:heun-sol}, namely,
\begin{equation}
f(\omega,x)=y^{s+1}e^{-i\varpi y_*}H(z).
\end{equation}
For the incoming contribution, all powers of $y$ cancel exactly, which gives
\begin{equation}
y^{s+1}e^{-i\varpi y_*} D y^{-s-1}
\left[1+\frac{L}{2i\varpi y}+O(y^{-2})\right]
=D e^{-i\omega x}
\left[1+\frac{L}{2i\varpi y}+O(y^{-2})\right].
\label{eq:nlo-y-in}
\end{equation}
However, for the outgoing contribution, the exponential factor and the powers of $y$ have to be combined before expanding, namely,
\begin{equation}
y^{s+1}e^{-i\varpi y_*} e^{2i\varpi y}y^{-s-1+2i\varpi} =e^{i\varpi y}(y-1)^{-i\varpi}y^{2i\varpi} =e^{i\omega x}
\left(\frac{y}{y-1}\right)^{2i\varpi} =e^{i\omega x}\left[1+\frac{2i\varpi}{y}+O(y^{-2})\right].
\label{eq:nlo-y-out-prefactor}
\end{equation}
Therefore, the outgoing physical contribution reads
\begin{equation}
\begin{aligned}
&C e^{i\omega x} \left(\frac{y}{y-1}\right)^{2i\varpi}
\left[1-\frac{L-4\varpi^2}{2i\varpi y}+O(y^{-2})\right] \\
&\quad=C e^{i\omega x} \left[1+\frac{2i\varpi}{y}+O(y^{-2})\right]
\left[1-\frac{L-4\varpi^2}{2i\varpi y}+O(y^{-2})\right] \\
&\quad=C e^{i\omega x} \left[1-\frac{L}{2i\varpi y}+O(y^{-2})\right] .
\label{eq:nlo-y-out-pre-exp}
\end{aligned}
\end{equation}
Putting all the pieces together, we arrive at Eq.~\eqref{eq:nlo-wave} given in the main text, with $\Delta C$ as in Eq.~\eqref{eq:DeltaC-amplitude}.
We note that the corrections to the incoming and the outgoing waves differ only in sign, as expected for two waves traveling in opposite directions in the same centrifugal potential.

The simplicity of the above result is no coincidence, and it can be understood directly from the master equation.
Writing $f=e^{i\omega x}u$ and substituting it into the master equation Eq.~\eqref{pt_homo_eq}, one obtains
\bqn
u''+2i\omega u' - V_\mathrm{RW} u = 0 .
\eqn
Specifically, by substituting
\bqn
u=C\left(1 + \frac{\Delta \widetilde C}{x}\right) ,\nb
\eqn 
into this equation and matching the leading-order terms, proportional to $1/x^2$, one obtains
\bqn
\frac{\Delta C}{C} = \frac{\Delta \widetilde C}{x} = \frac{ix}{2\omega}V_\mathrm{RW} \sim \frac{i\ell(\ell+1)}{2\omega x} ,
\eqn
as $x\to +\infty$.
Nonetheless, the above reasoning does not differentiate $1/x$ from $1/y$ explicitly derived in Eq.~\eqref{eq:nlo-y-out-pre-exp}.

\section{Domains of convergence and asymptotic validity of the relevant special functions and series expansions}\label{appD}

In this appendix, we examine where the series used in Appxs.~\ref{appB} and~\ref{appC} converge, and why.
This is necessary because three different expansions are involved, namely, the Taylor series of each special function, the bilateral sum over $n$, and the asymptotic expansion in powers of $1/r$.
Each of them has its own region of validity, and they must be discussed separately.
Throughout, the parameters are fixed and generic, and the coefficients form the minimal sequence selected by Eq.~\eqref{eq:nu-equation}.

We first consider the Taylor series of the Heun solution around the horizon.
The singular points of Eq.~\eqref{eq:hd-spec-CHE} at finite $z$ are $z=0,1$, namely, the horizon and the origin $r=0$.
Therefore, the Taylor series of the normalized solution around $z=0$ converges in
\begin{equation}
|z|<1,
\qquad\text{or}\qquad |1-y|<1.
\label{eq:hd-Heun-radius}
\end{equation}
Generically, the radius of convergence is exactly one, because the selected solution is singular at $z=1$.
In terms of the radial coordinate, this local representation covers only $1<y<2$, or $r_h<r<2r_h$, a region close to the horizon.
We emphasize that this limitation belongs to the Taylor series and not to the solution itself, which can be analytically continued to larger radii.
For real frequencies, and in fact for any frequency with $2i\varpi\notin\mathbb{Z}$, the solution with $H(0)=1$ is unambiguous.
However, when $2i\varpi$ is an integer, which can only occur on the imaginary frequency axis, the normalization and the possible appearance of logarithmic solutions require a more careful treatment by taking limits.

Next, we consider the expansion of the confluent Heun function in Gauss hypergeometric functions, whose individual terms have more restrictive convergence.
For each fixed $n$, Eq.~\eqref{eq:hd-Gn} has the usual Gauss Taylor series in $z$, with radius one unless it terminates at some finite order.
The parameters in Eq.~\eqref{eq:hd-abc} give
\begin{equation}
c-a-b=(1-2i\varpi)-(2s+1-2i\varpi)=-2s.
\label{eq:hd-Gauss-boundary-idx}
\end{equation}
For $s=0$, the function is generically logarithmic at $z=1$.
Its defining series is conditionally convergent at other points of the unit circle.
For $s=1$ and $s=2$, the defining series generically diverges on that circle, and the function is singular at $z=1$.

Fortunately, the bilateral sum as a whole behaves much better, owing to the minimal coefficients.
Outside the unit disk, each $\mathcal G_n^{(\lambda)}$ in the bilateral representation is understood as the analytically continued function, not as its divergent Taylor series.
To be specific, for large $|n|$, the recurrence coefficients take the leading forms
\begin{equation}
\mathcal A_n^{(\lambda)}=\frac{i\varpi}{2}n+O(1), \qquad \mathcal B_n^{(\lambda)}=n^2+O(n),
\qquad \mathcal C_n^{(\lambda)}=-\frac{i\varpi}{2}n+O(1).
\end{equation}
As discussed in Appx.~\ref{appB}, only the minimal solution~\cite{zmath-special-function-08} is physically relevant.
For large positive $n$, Eq.~\eqref{eq:rho-cf} implies that its coefficients behave as
\begin{equation}
\frac{a_n^{(\lambda)}}{a_{n-1}^{(\lambda)}}
=\frac{i\varpi}{2n}\left[1+O(n^{-1})\right],
\qquad n\to+\infty.
\end{equation}
Similarly, for large negative $n$, Eq.~\eqref{eq:sigma-cf} gives
\begin{equation}
\frac{a_n^{(\lambda)}}{a_{n+1}^{(\lambda)}}
=-\frac{i\varpi}{2n}\left[1+O(|n|^{-1})\right],
\qquad n\to-\infty.
\label{eq:cv-minimal-ratios}
\end{equation}
In other words, counting outward from $n=0$ in either direction, the ratio of each coefficient to its predecessor behaves as $a_{\pm m}/a_{\pm(m-1)}\sim i\varpi/(2m)$, with $m>0$.
Since this ratio tends to zero, the coefficients decrease faster than any geometric sequence.

To be specific, for any fixed $B>|\varpi|/2$, there exists a constant $K$, which depends on the parameters, such that for sufficiently large $m$,
\begin{equation}
|a_m^{(\lambda)}|+|a_{-m}^{(\lambda)}|
\leq K\frac{B^m}{m!} .
\label{eq:cv-factorial-bound}
\end{equation}
Apparently, the coefficients are suppressed factorially.
This property at both ends is guaranteed by the continued-fraction equation~\eqref{eq:nu-equation}, which joins the two minimal tails.
For an arbitrary $\lambda$, or an arbitrary solution of the recurrence, the coefficients would instead grow at least at one end.

Intuitively, such a strong suppression can tame a series whose individual terms grow.
In the present case, at a fixed point outside the horizon, the Gauss basis functions grow at most geometrically with $|n|$, up to powers of $|n|$.
For instance, the characteristic growth factor on the axis $z<0$ is
\begin{equation}
\chi(z)=1-2z+\sqrt{(1-2z)^2-1},
\end{equation}
with the positive square root on that axis.
Combining such a bound with Eq.~\eqref{eq:cv-factorial-bound} leads to a convergent series, since a geometric growth cannot compete with a factorial suppression.
This standard large-order argument was originally discussed by Mano, Suzuki, and Takasugi in their seminal work~\cite{agr-qnm-024, agr-qnm-025, agr-qnm-review-07}.

It is noted, however, that the above bound holds at any fixed radius but not uniformly at large distances, since $\chi(z)$ grows without bound as $z\to-\infty$.
Therefore, the convergence at every finite radius does not extend uniformly to $r\to\infty$.
In other words, one cannot obtain the asymptotic waves by replacing each Gauss function by its leading large-radius term and then summing over $n$.
This is precisely the reason why one has to resort to the Gauss transformation and the Coulomb wave functions in Appx.~\ref{appB}.

We now turn to the Gauss transformation Eq.~\eqref{eq:hd-2F1-linear-xfm}, whose two sides involve functions with different regions of convergence.
The formula is first established for $|\arg(-z)|<\pi$, which contains the physical axis $z<0$.
Its two terms are separately well defined only if $a-b\notin\mathbb Z$, namely,
\begin{equation}
2\lambda+1\notin\mathbb Z ,
\label{eq:cv-nonresonance}
\end{equation}
which holds generically in our case.
For each fixed $n$, the transformed Gauss function in Eq.~\eqref{eq:hd-Hlambda-hyp} has the argument $u=1/y$, so that its defining series converges absolutely for
\begin{equation}
|u|<1\quad\mathrm{or}\quad |y|>1.
\label{eq:hd-xfm-radius}
\end{equation}
Its three parameters are $a=-\Lambda+s-i\varpi$, $b=-\Lambda-s-i\varpi$, and $c=-2\Lambda$, giving
\begin{equation}
c-a-b=2i\varpi.
\label{eq:cv-xfm-excess}
\end{equation}
In particular, at the horizon $y=1$, the series for a fixed $n$ converges absolutely if $\operatorname{Re}(2i\varpi)>0$, namely, $\operatorname{Im}\varpi<0$.
For real nonzero $\varpi$, however, it does not converge there in general.

Again, such statements for a fixed $n$ do not by themselves settle the convergence of the bilateral sum.
For fixed generic parameters, the Gamma prefactors and the transformed Gauss functions grow at most geometrically with $|n|$, up to powers of $|n|$.
Therefore, the factorial suppression due to $a_n^{(\lambda)}$ guarantees that the series of transformed terms converges normally, namely, absolutely and uniformly on closed bounded regions within $|y|>1$.
The same estimates apply to the sums of the absolute values of the Taylor terms for $|1/y|<1$.
Therefore, one may expand each Gauss function in its Taylor series and regroup the resulting double series by $k=n-j$, which is the step needed for Eq.~\eqref{eq:hd-hyp-gen-coef}.

Now, we proceed to the Coulomb wave functions.
The Kummer function $\Phi(a,c;w)$ in Eq.~\eqref{eq:hd-Phi-series} is entire in $w$ for fixed nonsingular parameters, which means that its defining series converges for every finite $w$.
Nonetheless, the bilateral Coulomb expansion as a whole has a subtlety owing to its tail at negative $n$, as discussed below.
With the normalization Eq.~\eqref{eq:hd-reg-C}, at fixed nonzero $\hat z$, the Coulomb functions of large order behave as
\begin{equation}
\frac{F_{n+\lambda}(-\varpi,\hat z)}
{F_{n+\lambda-1}(-\varpi,\hat z)}
\sim\frac{\hat z}{2n}\quad(n\to+\infty),
\end{equation}
\begin{equation}
\frac{F_{n+\lambda}(-\varpi,\hat z)}
{F_{n+\lambda+1}(-\varpi,\hat z)}
\sim\frac{2n}{\hat z}\quad(n\to-\infty).
\end{equation}
These estimates follow from the Gamma factors in Eq.~\eqref{eq:hd-reg-C} and the behavior of the Kummer functions of large order.
For the terms of the Coulomb sum,
\begin{equation}
\mathcal T_n=(-i)^n
\frac{(\lambda+1-i\varpi)_n}{(\lambda+1+i\varpi)_n}
a_n^{(\lambda)}F_{n+\lambda}(-\varpi,\hat z),
\end{equation}
combining the weight ratios with Eq.~\eqref{eq:cv-minimal-ratios} gives
\begin{equation}
\frac{\mathcal T_n}{\mathcal T_{n-1}} \sim\frac{\varpi\hat z}{4n^2}\quad(n\to+\infty),
\qquad \frac{\mathcal T_n}{\mathcal T_{n+1}} \longrightarrow\frac{\varpi}{\hat z}\quad(n\to-\infty).
\label{eq:cv-C-tail-ratios}
\end{equation}
Therefore, the tail at positive $n$ converges at every finite $\hat z$, whereas the tail at negative $n$ generically requires
\begin{equation}
|\hat z|>|\varpi| ,
\label{eq:hd-C-domain}
\end{equation}
which is $|y|>1$, namely, the physically relevant region outside the horizon.

As a result, the transformed Gauss representation and the regular Coulomb representation converge together in the region
\begin{equation}
1<|y|<\infty,
\label{eq:cv-common-annulus}
\end{equation}
which excludes both the horizon and spatial infinity.
This explains why the matching procedure is necessary.
The bilateral series in terms of Gauss functions, derived from the solution normalized at the horizon, does not reach infinity.
On the other hand, the series in terms of Coulomb functions, which displays the waves at infinity, does not reach the horizon.
The two are therefore joined in the region in between, where both are valid.
In this region, both are expanded in powers of $\hat z$ sharing the common non-integer power $\hat z^{\lambda-s+i\varpi}$.
Therefore, the coefficients can be computed on a finite circle of radius $R=|\hat z|>|\varpi|$, where the series converge uniformly, so that they can be integrated term by term and the coefficients are unique.
Going once around such a circle, the two branches acquire the factors
\begin{equation}
e^{2\pi i(\nu-s+i\varpi)},
\qquad e^{2\pi i(-\nu-1-s+i\varpi)}.
\end{equation}
Under the condition Eq.~\eqref{eq:cv-nonresonance}, these factors are distinct.
Since the coefficients of the differential operator are rational, they return to their original values around the circle.
Therefore, each branch belongs to its own one-dimensional set of solutions, namely, those acquiring the same factor, known as a monodromy eigenspace.
This justifies the proportionality argument preceding Eq.~\eqref{eq:hd-Xi-matching}, as well as the statement that $h_k^{(\lambda)}/c_k^{(\lambda)}$ does not depend on $k$ whenever the denominator is nonzero.
Once the proportionality is established, the equality of a single coefficient determines the constant.

We also note that the region shared by the annulus Eq.~\eqref{eq:cv-common-annulus} and the Taylor disk around the horizon is $\{|1-y|<1\}\cap\{|y|>1\}$.
On the physical real axis, it reduces to
\begin{equation}
1<y<2,
\qquad r_h<r<2r_h,
\qquad 2M<r<4M.
\label{eq:hd-direct-overlap}
\end{equation}
Once the complete solutions agree on this interval, analytic continuation extends the equality to the whole connected region where both are defined.

The last step of Appx.~\ref{appB} splits the regular Coulomb function into its incoming and outgoing irregular parts using the Kummer connection formula~\cite{book-methods-mathematical-physics-NIST}.
The resulting irregular Coulomb sums converge normally in the same region $|y|>1$, which can be shown by the same reasoning that leads to Eq.~\eqref{eq:hd-C-domain}.

Last but not least, let us elaborate on the convergence of the moments used for the next-to-leading-order contributions.
Since the Pochhammer weight ${(\lambda+1-i\varpi)_n}/{(\lambda+1+i\varpi)_n}$ grows at most polynomially in $|n|$, Eq.~\eqref{eq:cv-factorial-bound} implies, for every fixed nonnegative integer $j$,
\begin{equation}
\sum_{n\in\mathbb Z}(1+|n|)^j
\left(\left|a_n^{(\lambda)}\right|
+\left|(-1)^n\frac{(\lambda+1-i\varpi)_n}{(\lambda+1+i\varpi)_n}a_n^{(\lambda)}\right|\right)<\infty.
\label{eq:cv-moments}
\end{equation}
This proves the absolute convergence of the sums $S_0^\lambda$ and $S_\pi^\lambda$ and of the moments $T_0^\lambda$ and $T_\pi^\lambda$.
In other words, multiplying the coefficients by any power of $n$ cannot spoil their factorial suppression.

The one-sided sums $U_\lambda$ and $V_\lambda$ in Eqs.~\eqref{eq:U-lambda} and~\eqref{eq:V-lambda} share the same property.
For example, putting $n=-m$ in $U_\lambda$ gives
\begin{equation}
\frac{(-1)^{-m}}{m!(2\lambda+2)_{-m}}
=\frac{(-2\lambda-1)_m}{m!},
\end{equation}
which grows only as a power of $m$, and its remaining Pochhammer ratio also grows polynomially.
Similarly, the Gamma ratios multiplying $a_n^{(\lambda)}$ in $V_\lambda$ grow polynomially in $n$.
Therefore, the factorial suppression of the coefficients makes both sums absolutely convergent.
We note that these are sums over the expansion index at a fixed frequency, not Taylor series in $\varpi$.
Therefore, no low-frequency assumption is needed in the argument.

\section{Numerical checks of the monodromies and of the asymptotic relation between the renormalized angular momentum and the frequency}\label{appE}

In this appendix~\footnote{The {\it Mathematica} notebook used to generate the results is available with the arXiv version of this paper.}, we check numerically the main results of Sec.~\ref{sec4}, namely, the trace identity Eq.~\eqref{eq:nu-trace} and the asymptotic relations Eqs.~\eqref{eq:nu-statement},~\eqref{eq:c-statement}, and~\eqref{eq:nu-c-s02}.
All computations use $s=\ell=2$ unless stated otherwise.

The monodromy of Eq.~\eqref{eq:nu-radial} was computed directly, by following two independent solutions once around the circle $|y|=3/2$, which encloses both regular singular points $y=0$ and $y=1$.
Since the circle encloses all singular points at finite $y$, going around it is equivalent to going around the point at infinity.
Writing $y=\tfrac32e^{i\theta}$ and $f'=df/dy$, one integrates the system
\begin{equation}
 \frac{d}{d\theta}\begin{pmatrix}f\\f'\end{pmatrix}
 =iy
 \begin{pmatrix}
 0&1\\[1mm]
 -\dfrac{\varpi^2y^4-Ly(y-1)-(1-s^2)(y-1)}{y^2(y-1)^2}
 &-\dfrac{1}{y(y-1)}
 \end{pmatrix}
 \begin{pmatrix}f\\f'\end{pmatrix},
 \label{eq:appF-contour-system}
\end{equation}
started from the two initial conditions $(1,0)$ and $(0,1)$ at $\theta=0$, so that the value at $\theta=2\pi$ is the monodromy matrix in that basis.
Since the circle is traversed counterclockwise, this matrix is $\mathcal M_\infty^{-1}$ in the orientation of Eq.~\eqref{eq:nu-loop-relation}, but it possesses the same trace and determinant as $\mathcal M_\infty$, which are the quantities shown in Tab.~\ref{tab:appF-trace}.
A fourth-order integrator with $2.4\times10^{4}$ steps was used.
Since the exact monodromy has unit determinant, the residual $|\det\mathcal M-1|$ serves as an indicator of the numerical accuracy.
On the other hand, the index $\nu$ was obtained from the continued-fraction equation~\eqref{eq:nu-equation}, which does not involve the integration, with truncation depth $M=\max(600,20|\varpi|)$.
The two independent calculations are compared in Tab.~\ref{tab:appF-trace}, and they agree closely, which confirms Eq.~\eqref{eq:nu-trace}.

\begin{table}[tb]
 \centering
 \begin{tabular}{ccccc}
 \hline
 $\varpi$ & $\nu$ & $\tfrac12\operatorname{tr}\mathcal M_\infty$
 & $\cos(2\pi\nu)$ & $|\det\mathcal M_\infty-1|$\\
 \hline
 $0.3$ & $1.952\,530\,098\,342\,98$
 & $0.955\,848\,604\,691\,71$
 & $0.955\,848\,604\,691\,72$
 & $4.3\times10^{-15}$\\
 $0.6$ & $1.779\,280\,542\,419\,92$
 & $0.182\,939\,000\,09$
 & $0.182\,939\,000\,0$
 & $2.7\times10^{-14}$\\
 $1.2$ & $1.787\,830\,265\,574\,46$
 & $0.235\,462\,643\,865\,49$
 & $0.235\,462\,643\,865\,31$
 & $1.5\times10^{-14}$\\
 \hline
 \end{tabular}
 \caption{Direct evaluation of the monodromy trace on $|y|=3/2$ against $\cos(2\pi\nu)$ from the continued fraction, for $s=\ell=2$ and real $\varpi$.
 The agreement to twelve to fourteen digits confirms Eq.~\eqref{eq:nu-trace}.}
 \label{tab:appF-trace}
\end{table}

To test Eqs.~\eqref{eq:nu-statement},~\eqref{eq:c-statement}, and in particular~\eqref{eq:nu-c-final}, we follow the ray
\begin{equation}
 \varpi=a-i, \qquad a=20,40,80,160,320,640,
 \label{eq:appF-ray}
\end{equation}
on which $|\operatorname{Im}\varpi|\ln(2|\varpi|)=\ln(2|\varpi|) =o(\operatorname{Re}\varpi)$.
Along this ray, the real part of the frequency grows while the imaginary part stays fixed, which is the regime addressed by the condition Eq.~\eqref{eq:condition-large-omega}.
The index $\nu$ was obtained from Eq.~\eqref{eq:nu-equation} with truncation depth $M=20|\varpi|$ and $45$ working digits, ten of which serve as guard digits, using the value at the previous point on the ray as the starting guess.
The residuals of the characteristic function were below $3\times10^{-31}$ throughout.
Moreover, doubling the truncation depth changed $\nu$ by less than $6\times10^{-40}$.
Therefore, the tabulated digits are determined by the recurrence itself and not by the truncation.

\begin{table}[tb]
 \centering
 \small
 \begin{tabular}{cccc}
 \hline
 $a$ & $\nu$ & $c=\nu-i\varpi$ & $\Delta=1-q^{-1}$\\
 \hline
 $20$
 & $1.510\,083\,750\,9+19.891\,705\,578\,7\,i$
 & $0.510\,083\,750\,9-0.108\,294\,421\,3\,i$
 & $1.505\,381-0.032\,063\,i$\\
 $40$
 & $1.502\,743\,824\,9+39.994\,339\,757\,4\,i$
 & $0.502\,743\,824\,9-0.005\,660\,242\,6\,i$
 & $1.964\,917-0.016\,637\,i$\\
 $80$
 & $1.500\,849\,250\,4+80.054\,350\,476\,5\,i$
 & $0.500\,849\,250\,4+0.054\,350\,476\,5\,i$
 & $2.407\,028-0.007\,508\,i$\\
 $160$
 & $1.500\,277\,707\,9+160.092\,594\,073\,9\,i$
 & $0.500\,277\,707\,9+0.092\,594\,073\,9\,i$
 & $2.789\,228-0.003\,122\,i$\\
 $320$
 & $1.500\,093\,506\,4+320.117\,986\,149\,9\,i$
 & $0.500\,093\,506\,4+0.117\,986\,149\,9\,i$
 & $3.098\,722-0.001\,233\,i$\\
 $640$
 & $1.500\,032\,030\,2+640.135\,236\,316\,6\,i$
 & $0.500\,032\,030\,2+0.135\,236\,316\,6\,i$
 & $3.338\,980-0.000\,471\,i$\\
 \hline
 limit & --- & $\tfrac12+\dfrac{i\log3}{2\pi}=0.5+0.174\,849\,5\,i$ & $4$\\
 \hline
 \end{tabular}
 \caption{The renormalized angular momentum $\nu$ on the ray $\varpi=a-i$ for $s=\ell=2$, obtained from the bilateral minimal recurrence, together with the displacement $c$ and the connection invariant $\Delta$.
 The last row gives the analytic prediction Eq.~\eqref{eq:nu-c-final}.}
 \label{tab:appF-nu}
\end{table}

\begin{table}[tb]
 \centering
 \begin{tabular}{ccccc}
 \hline
 $a$
 & $\operatorname{Re}c-\tfrac12$
 & $\left(\operatorname{Re}c-\tfrac12\right)a^{3/2}$
 & $\dfrac{\log3}{2\pi}-\operatorname{Im}c$
 & $\left(\dfrac{\log3}{2\pi}-\operatorname{Im}c\right)a^{1/2}$\\
 \hline
 $20$  & $1.0084\times10^{-2}$ & $0.9019$ & $0.283\,144$ & $1.2662$\\
 $40$  & $2.7438\times10^{-3}$ & $0.6942$ & $0.180\,510$ & $1.1418$\\
 $80$  & $8.4925\times10^{-4}$ & $0.6077$ & $0.120\,499$ & $1.0778$\\
 $160$ & $2.7771\times10^{-4}$ & $0.5622$ & $0.082\,256$ & $1.0405$\\
 $320$ & $9.3506\times10^{-5}$ & $0.5353$ & $0.056\,863$ & $1.0172$\\
 $640$ & $3.2030\times10^{-5}$ & $0.5187$ & $0.039\,613$ & $1.0021$\\
 \hline
 \end{tabular}
 \caption{Convergence rates extracted from Tab.~\ref{tab:appF-nu}.
 The real part of the displacement approaches $1/2$ as $\tfrac12\varpi^{-3/2}$, as seen in the column scaled by $a^{3/2}$, while the imaginary part approaches $\log3/2\pi$ as $\varpi^{-1/2}$, with a coefficient close to unity.}
 \label{tab:appF-rates}
\end{table}

The results are collected in Tab.~\ref{tab:appF-nu}, and the convergence rates are given in Tab.~\ref{tab:appF-rates}.
One draws the following conclusions.
First, $c$ remains bounded while $\operatorname{Re}\varpi$ increases by a factor of $32$, and $|1-\Delta|$ stays away from zero throughout.
In other words, the displacement $c=\nu-i\varpi$ does not grow with the frequency, as stated in Eqs.~\eqref{eq:nu-statement} and~\eqref{eq:c-statement}.
Second, the two components of $c$ converge to the predicted limits of Eq.~\eqref{eq:nu-c-final}.
However, they converge at different rates, the real part as $\varpi^{-3/2}$ and the imaginary part only as $\varpi^{-1/2}$.
Since the last column of Tab.~\ref{tab:appF-rates} decreases monotonically toward a value near unity, the data are well described by
\begin{equation}
 c=\frac12+i\left[\frac{\log3}{2\pi}-\varpi^{-1/2}\right]
 +O\!\left(\varpi^{-1}\right),
 \label{eq:appF-two-term}
\end{equation}
with the coefficient of $\varpi^{-1/2}$ close to one.
Third, Eq.~\eqref{eq:appF-two-term} implies
\begin{equation}
 q=-\frac13e^{2\pi/\sqrt{\varpi}} \left[1+O\!\left(\varpi^{-1/2}\right)\right],
 \qquad \Delta=1+3e^{-2\pi/\sqrt{\varpi}} \left[1+O\!\left(\varpi^{-1/2}\right)\right],
 \label{eq:appF-q-Delta-two-term}
\end{equation}
which reproduces the tabulated $\Delta$ to $0.001$ at $a=640$ and to $0.013$ at $a=320$.
This explains why $\Delta$ appears to converge more slowly than $c$.
The reason is that the correction of order $\varpi^{-1/2}$ in $c$ enters $\Delta$ through the exponential $e^{-2\pi/\sqrt{\varpi}}$, and it is therefore magnified by a factor of about $6\pi$.
In other words, the slow convergence of $\Delta$ reflects the same $\varpi^{-1/2}$ correction, and not a separate discrepancy.

\section{High-frequency asymptotics of the connection coefficients}\label{appF}

In this appendix, we derive the asymptotic behavior of the amplitudes
\begin{equation}
 C=\mathcal Q_{\otimes}\mathcal P_{\otimes},\tag{\ref{eq:C-amplitude}}
\end{equation}
and
\begin{equation}
 D=\mathcal Q_{\odot}\mathcal P_{\odot} ,\tag{\ref{eq:D-amplitude}}
\end{equation}
in the limit of large frequency, namely,
\begin{equation}
 \operatorname{Re}\varpi\longrightarrow+\infty,
 \qquad -\frac{\pi}{2}+\delta\leq\arg\varpi\leq0, \qquad \delta>0 ,
 \label{eq:hf-sector}
\end{equation}
with fixed $s$ and $\ell$.
Whenever only the exponential dependence on $\operatorname{Re}\varpi$ is quoted, we further assume 
\bqn
|\operatorname{Im}\varpi|\ln(2|\varpi|)=o(\operatorname{Re}\varpi) .\label{eq:condition-large-omega}
\eqn
The final ratio $D/C$, however, is kept as an analytic function of the complex frequency $\varpi$.
This ratio enters the spectral condition of Sec.~\ref{sec5}, and its high-frequency limit therefore determines the asymptotic quasinormal modes.

The quantities entering these two products are defined in Eqs.~\eqref{eq:Qotimes}-\eqref{eq:Snu} and~\eqref{eq:Xi-lambda}-\eqref{eq:V-lambda}.
The branch choices are those of Eqs.~\eqref{eq:hd-lower-bank} and~\eqref{eq:hd-freq-sheet}.
We note that the convergence of the bilateral sums at fixed frequency has been established in Appx.~\ref{appD}.

The starting point is the result of Sec.~\ref{sec4}, namely, that the renormalized angular momentum $\nu$ differs from $i\varpi$ by a bounded displacement $c$.
Substituting Eq.~\eqref{eq:nu-statement} into Eq.~\eqref{eq:Snu}, one finds
\begin{equation}
 \mathscr S_\nu =\frac{\sin[\pi(c+2i\varpi)]}{\sin(\pi c)} =\frac{\zeta-q\zeta^{-1}}{1-q} =\frac{\zeta}{1-q}
 \left(1-q\zeta^{-2}\right). \tag{\ref{eq:hf-S-exact}}
\end{equation}
Also exactly, the two phase factors appearing in $\mathcal Q_{\odot}$ and $\mathcal Q_{\otimes}$ become
\begin{equation}
 e^{i\pi(\nu+1/2)}=e^{i\pi(c+1/2)}\zeta^{-1/2}, \qquad e^{-i\pi(\nu+1/2)}=e^{-i\pi(c+1/2)}\zeta^{1/2} ,
 \label{eq:hf-phase-exact}
\end{equation}
where $\zeta^{\pm1/2}$ stands for $e^{\pm\pi\varpi}$.
Since $\zeta=e^{2\pi\varpi}$ grows exponentially with the frequency, these exact relations make explicit which contributions are exponentially large and which are small.

In particular,
\begin{equation}
 \mathscr S_\nu e^{-2i\pi(\nu+1/2)}
 =- \frac{\zeta^2}{q(1-q)} \left(1-q\zeta^{-2}\right).
 \tag{\ref{eq:hf-S-double-phase}}
\end{equation}
Eq.~\eqref{eq:hf-S-double-phase} is the precise form of the $e^{4\pi\varpi}$ behavior used in Sec.~\ref{sec5}.

The analysis in Sec.~\ref{sec4} introduced $X=y_*+i\pi$, so that the curvature singularity $y=0$ is at $X=0$.
Eqs.~\eqref{eq:phi_out_def} and~\eqref{eq:phi_in_def}, continued through the lower half of the $X$-plane, give the leakage coefficient
\begin{equation}
 b_s=-2i\cos\left(\frac{\pi s}{2}\right).
 \tag{\ref{eq:hf-bs}}
\end{equation}
In other words, in terms of the local variable, a unit incoming wave acquires an outgoing part of amplitude $b_s$, namely,
\begin{equation}
 e^{-i\varpi X} \to e^{-i\varpi X}+b_s e^{i\varpi X}
 \label{eq:hf-local-connection}
\end{equation}
to leading order.
It is noted that Eq.~\eqref{eq:hf-local-connection} is essentially mathematically identical to Eq.~\eqref{eq:leakage-rho}, with the incoming and outgoing waves switched, although it is given a rather different interpretation here.
Also, since the term omitted from the potential in Eq.~\eqref{eq:motl-origin-potential} is $O(X^{-3/2})$, it introduces an uncertainty of $O(\varpi^{-1/2})$ in the leakage coefficient on the matching contour.

We now relate this local scattering result to the exact Coulomb coefficients of Appx.~\ref{appB}.
The outgoing and incoming amplitudes of the two regular Coulomb branches are collected in the columns of
\begin{equation}
 \mathcal B=
 \begin{pmatrix}
 \mathcal P_{\otimes} &e^{i\pi(\nu+1/2)}\mathcal P_{\otimes} \\
 \mathcal P_{\odot} &\mathscr S_\nu e^{-i\pi(\nu+1/2)}\mathcal P_{\odot}
 \end{pmatrix}.
 \label{eq:hf-B}
\end{equation}
Since each branch returns to itself up to a constant factor after going around infinity, these factors, $\Theta^{-1}$ and $\Theta$ as obtained in Eq.~\eqref{eq:Lambda-inf}, are the eigenvalues of the monodromy.
Therefore, acting on the amplitude columns in the basis of unit-amplitude plane waves, as in Sec.~\ref{sec4}, the monodromy matrix reads
\begin{equation}
 \mathcal M_\infty =\mathcal B
 \begin{pmatrix}
 \Theta^{-1}&0\\
 0&\Theta
 \end{pmatrix}
 \mathcal B^{-1}.
 \label{eq:hf-M-from-B}
\end{equation}
In other words, up to a normalization, $\mathcal B^{-1}$ is the similarity transformation $K$ of Sec.~\ref{sec4}.
Using Eqs.~\eqref{eq:hf-S-exact} and~\eqref{eq:hf-phase-exact}, a direct multiplication gives the off-diagonal element
\begin{equation}
 (\mathcal M_\infty)_{12} =\frac{\mathcal P_{\otimes}}{\mathcal P_{\odot}}
 (\zeta^{-1}-\Theta) =\frac{\mathcal P_{\otimes}}{\mathcal P_{\odot}} \zeta^{-1}(1-q).
 \label{eq:hf-M12}
\end{equation}

On the other hand, Eq.~\eqref{eq:M_infty_explicit} of Sec.~\ref{sec4} gives
\begin{equation}
 (\mathcal M_\infty)_{12}
 =\sigma
 =b_s\left[1+O(\varpi^{-1/2})\right].
 \label{eq:hf-M12-bessel}
\end{equation}
Comparing the two expressions, it follows that
\begin{equation}
 \frac{\mathcal P_{\otimes}}{\mathcal P_{\odot}} =\frac{b_s}{1-q}\, \zeta
 \left[1+O(\varpi^{-1/2})\right]. \tag{\ref{eq:hf-P-ratio}}
\end{equation}

It is instructive to trace the single power of $\zeta$ in Eq.~\eqref{eq:hf-P-ratio} back to its origin by an alternative approach.
The two plane-wave coefficients Eqs.~\eqref{eq:Potimes} and~\eqref{eq:Podot} share the common factor
\bqn
(i\varpi)^{s/2-i\varpi}\varpi^{-s-1} \exp[-\tfrac{i\pi}{2}(\tfrac{s}{2}-i\varpi)-i\varpi], \nb
\eqn
which cancels in the ratio.  
Specifically, one has
\begin{equation}
 \frac{\mathcal P_{\otimes}}{\mathcal P_{\odot}} =\varpi^{2i\varpi}\,2^{2i\varpi}\,
 \exp\left[-\frac{i\pi}{2}(\nu+1-i\varpi)-\frac{i\pi}{2}(\nu+1+i\varpi)\right]
 \frac{\Gamma(\nu+1-i\varpi)}{\Gamma(\nu+1+i\varpi)}\,
 \frac{S_{\pi}^{\nu}}{S_{0}^{\nu}} =(2\varpi)^{2i\varpi}\, e^{-i\pi(\nu+1)}\,
 \frac{\Gamma(c+1)}{\Gamma(c+1+2i\varpi)}\, \frac{S_{\pi}^{\nu}}{S_{0}^{\nu}} .
 \label{eq:dir-P-exact}
\end{equation}
To proceed, we note that
\begin{equation}
 e^{-i\pi(\nu+1)}
 =e^{-i\pi(i\varpi+c+1)}
 =-\zeta^{1/2}e^{-i\pi c} ,
 \label{eq:dir-phase}
\end{equation}
and Stirling's formula~\cite{book-methods-mathematical-physics-NIST} 
\bqn
\Gamma(z+\alpha)=\sqrt{2\pi}\,z^{z+\alpha-1/2}e^{-z}[1+O(z^{-1})] ,
\eqn
applied to $z=2i\varpi$ and $\alpha=c+1$, gives
\begin{equation}
 \Gamma(c+1+2i\varpi)
 =\sqrt{2\pi}\,(2i\varpi)^{c+1/2+2i\varpi}e^{-2i\varpi}
 \left[1+O(\varpi^{-1})\right].
 \label{eq:dir-stirling}
\end{equation}
Some caution is needed for the power $(2i\varpi)^{2i\varpi}$.  
On the branch of Eq.~\eqref{eq:hd-freq-sheet}, one has $\log i=i\pi/2$, and therefore
\begin{equation}
 (2i\varpi)^{2i\varpi}=(2\varpi)^{2i\varpi}e^{2i\varpi\cdot i\pi/2}
 =(2\varpi)^{2i\varpi}e^{-\pi\varpi}
 =(2\varpi)^{2i\varpi}\zeta^{-1/2} ,
 \label{eq:dir-power}
\end{equation}
so that the rapidly oscillating factor $(2\varpi)^{2i\varpi}$ cancels identically between Eqs.~\eqref{eq:dir-P-exact} and~\eqref{eq:dir-stirling}, leaving behind a factor $\zeta^{1/2}$.
This is precisely the origin of the single power of $\zeta$ in Eq.~\eqref{eq:hf-P-ratio}.
To be specific, one half of it comes from the phase Eq.~\eqref{eq:dir-phase} and the other half from the Gamma function through Eq.~\eqref{eq:dir-power}.  

Similarly, one can show that Eqs.~\eqref{eq:Qodot},~\eqref{eq:Qotimes},~\eqref{eq:hf-S-exact}, and~\eqref{eq:hf-phase-exact} give
\begin{equation}
 \frac{\Xi_{-\nu-1}}{\Xi_\nu} =\frac{e^{i\pi(c+1/2)}}{1+q}\, \zeta^{1/2}
 \left[1+O(\varpi^{-1/2})\right] , \tag{\ref{eq:hf-Xi-ratio}}
\end{equation}
and therefore
\begin{equation}
 \mathscr S_\nu e^{-i\pi(\nu+1/2)}
 \frac{\Xi_{-\nu-1}}{\Xi_\nu}
 =\frac{\zeta^2}{1-q^2}
 \left[1+O(\varpi^{-1/2})\right] ,
 \label{eq:hf-Qodot-relative}
\end{equation}
and
\begin{equation}
 \frac{\mathcal Q_{\odot}}{\mathcal Q_{\otimes}}
 =\frac{\zeta^2}{1-q}
 \left[1+O(\varpi^{-1/2})\right] .
 \tag{\ref{eq:hf-Q-inverse}}
\end{equation}

Putting all the pieces together, we find for the scalar and axial gravitational perturbations, $s=0$ and $s=2$,
\begin{equation}
 \frac{D}{C} =\frac{1}{b_s}\,\zeta \left[1+O(\varpi^{-1/2})\right] =\frac{e^{2\pi \varpi}}
 {-2i\cos(\pi s/2)} \left[1+O(\varpi^{-1/2})\right].
 \label{eq:hf-final-DC}
\end{equation}
In other words, the ratio grows as $e^{2\pi\varpi}$, while its prefactor is the inverse of the leakage coefficient $b_s$.
Accordingly, the moderate function $F(\omega)$ introduced in Sec.~\ref{sec5} has the leading limit
\begin{equation}
 F(\omega) =\frac{1}{b_s} \left[1+O(\varpi^{-1/2})\right] . \tag{\ref{eq:hf-F}}
\end{equation}

Substituting this into Eq.~\eqref{spectralInstaEq}, one obtains the more explicit form
\begin{equation}
 e^{2i\omega(x_c+i\pi r_h)} =- \frac{4\omega^2 r_c^2}{b_sL} \left[1+O((r_h\omega)^{-1/2})\right],
 \tag{\ref{eq:hf-spectral-condition}}
\end{equation}
from which the asymptotic direction and spacing of the quasinormal modes quoted in Sec.~\ref{sec5} follow.

For electromagnetic perturbations, $s=1$, one has $b_s=0$ and $q\to1$ at this order.
In this case, the leading Bessel reflection vanishes, and Eqs.~\eqref{eq:hf-P-ratio}-\eqref{eq:hf-final-DC} cannot be applied by simply taking the limit $s\to1$.
Instead, one has to retain the next term in the inner equation to obtain the first nonzero coefficient.

\section{Numerical checks of the asymptotic behavior of the wave amplitudes}\label{appG}

In this appendix~\footnote{The {\it Mathematica} notebook used to generate the results is available with the arXiv version of this paper.}, we check numerically the high-frequency results of Appx.~\ref{appF}.
All computations use $s=\ell=2$ unless stated otherwise, and follow the same ray as in Appx.~\ref{appE},
\begin{equation}
 \varpi=a-i, \qquad a=20,40,80,160 ,
 \label{eq:appG-ray}
\end{equation}
which lies inside the sector Eq.~\eqref{eq:hf-sector} and satisfies the condition Eq.~\eqref{eq:condition-large-omega}.
The relevant coefficients are assembled directly from their definitions, Eqs.~\eqref{eq:Qotimes}-\eqref{eq:Potimes} and Eqs.~\eqref{eq:Qodot}-\eqref{eq:V-lambda}.
The minimal sequence $a_n^{(\nu)}$ is obtained from the ratios Eqs.~\eqref{eq:rho-cf} and~\eqref{eq:sigma-cf}, and the companion branch from Eq.~\eqref{eq:comp-seq}.
The index $\nu$ is taken from Eq.~\eqref{eq:nu-equation} exactly as in Appx.~\ref{appE}.
Its values agree with Tab.~\ref{tab:appF-nu}, up to an integer shift allowed by Eq.~\eqref{eq:nu-trace} at $a=80$ and $a=160$.
Such a shift leaves $q=e^{2\pi ic}$ unchanged, and this agreement serves as the starting point of the checks below.

Before presenting the results, a few aspects regarding the numerical accuracy are worth mentioning.
First, the evaluation of $\Xi_\lambda$ in Eq.~\eqref{eq:Xi-lambda} suffers from strong cancellations within the sums $U_\lambda$ and $V_\lambda$ of Eqs.~\eqref{eq:U-lambda} and~\eqref{eq:V-lambda}.
In other words, the individual terms of these sums are much larger than their total, so that the required working precision grows with the frequency.
For instance, $60$ decimal digits suffice at $a=20$ but fail at $a=80$.
In practice, we use $60+a$ digits and truncate the bilateral sums at $|n|\le20|\varpi|$, and both choices were verified by doubling them.
It is this growth, together with the length of the sums, that makes the computation increasingly expensive along Eq.~\eqref{eq:appG-ray}, where we consider $a\le160$.
Specifically, the computing time per point is about $0.7$, $1.2$, $2.8$, and $6.2$~s at $a=20$, $40$, $80$, and $160$, respectively, most of which is spent on the root search of Eq.~\eqref{eq:nu-equation}, for the {\it Mathematica}~15.0 notebook running on an Intel Core i7-11700 CPU.
Second, the factors written as $\zeta^{\pm1/2}$ in Eqs.~\eqref{eq:hf-phase-exact} and~\eqref{eq:hf-Xi-ratio} must be read as $e^{\pm\pi\varpi}$, as specified below Eq.~\eqref{eq:hf-phase-exact}.
Third, the prefactor $(1+q)^{-1}$ of Eq.~\eqref{eq:hf-Xi-ratio} becomes nearly singular at some points along the ray.
One finds $|1+q|=0.979$, $0.0402$, $0.289$, and $0.441$ at $a=20$, $40$, $80$, and $160$, respectively.
Therefore, the predicted form is ill conditioned near $a=40$, where $q$ passes close to $-1$, and a small error in $q$ is strongly amplified there.
This is a property of the chosen ray and not of the result.
Nonetheless, it dominates the entries at $a=40$ below and must be kept in mind when the equation is used.

Eqs.~\eqref{eq:hf-S-exact},~\eqref{eq:hf-phase-exact}, and~\eqref{eq:hf-S-double-phase} are algebraic consequences of Eq.~\eqref{eq:nu-statement} and carry no error term.
Therefore, they admit a sharp test, in which the discrepancy should vanish up to the working precision.
Specifically, we evaluate $\mathscr S_\nu$ from its definition Eq.~\eqref{eq:Snu} and compare it with $(\zeta-q\zeta^{-1})/(1-q)$.
Similarly, we compare $e^{i\pi(\nu+1/2)}$ with $e^{i\pi(c+1/2)}e^{-\pi\varpi}$, and $\mathscr S_\nu e^{-2i\pi(\nu+1/2)}$ with $-\zeta^{2}(1-q\zeta^{-2})/[q(1-q)]$.
Tab.~\ref{tab:appG-exact} lists the sum of the three absolute discrepancies, normalized by the sum of the three magnitudes.

\begin{table}[tb]
 \centering
 \begin{tabular}{cccc}
 \hline
 $a$ & working digits &\ \ \ truncation $|n|$ &\ \ \ normalized relative residual\\
 \hline
 $20$  & $80$  & $400$  & $9.8\times10^{-80}$\\
 $40$  & $100$ & $800$  & $1.7\times10^{-99}$\\
 $80$  & $140$ & $1600$ & $2.0\times10^{-139}$\\
 $160$ & $220$ & $3200$ & $8.2\times10^{-219}$\\
 \hline
 \end{tabular}
 \caption{Residual of the exact identities Eqs.~\eqref{eq:hf-S-exact},~\eqref{eq:hf-phase-exact}, and~\eqref{eq:hf-S-double-phase} on the ray Eq.~\eqref{eq:appG-ray}.
 The residual stays at the level of the working precision in every row, which confirms the identities and, with them, the substitution of Eq.~\eqref{eq:nu-statement} into Eq.~\eqref{eq:Snu}.}
 \label{tab:appG-exact}
\end{table}

Eq.~\eqref{eq:hf-M12-bessel} states that the off-diagonal element of the monodromy at spatial infinity reduces to the Stokes leakage coefficient, $(\mathcal M_\infty)_{12}=b_s[1+O(\varpi^{-1/2})]$, with $b_s=2i$ for $s=2$.
We evaluate it through Eq.~\eqref{eq:hf-M12}, namely, from the computed ratio $\mathcal P_{\otimes}/\mathcal P_{\odot}$ multiplied by $\zeta^{-1}(1-q)$, and compare the result with $b_s$.
The numerical results are presented in Tab.~\ref{tab:appG-M12}.
It is observed that both the modulus and the argument approach their predicted values monotonically.
The modulus approaches its limit $2$ from below, while the argument, in units of $\pi$, approaches its limit $1/2$ from above.

\begin{table}[tb]
 \centering
 \begin{tabular}{ccccc}
 \hline
 $a$ & $c=\nu-i\varpi$ & $(\mathcal M_\infty)_{12}$
 & $\left|(\mathcal M_\infty)_{12}\right|$
 & $\arg(\mathcal M_\infty)_{12}/\pi$\\
 \hline
 $20$  & $0.510084-0.108294\,i$ & $-0.724653+0.960128\,i$ & $1.2029$ & $0.7058$\\
 $40$  & $0.502744-0.005660\,i$ & $-0.581990+1.265479\,i$ & $1.3929$ & $0.6372$\\
 $80$  & $1.500849+0.054350\,i$ & $-0.444154+1.483195\,i$ & $1.5483$ & $0.5926$\\
 $160$ & $1.500278+0.092594\,i$ & $-0.329278+1.636158\,i$ & $1.6690$ & $0.5632$\\
 \hline
 limit & --- & $b_s=2i$ & $2$ & $1/2$\\
 \hline
 \end{tabular}
 \caption{The off-diagonal element of the monodromy compared with the leakage coefficient $b_s=-2i\cos(\pi s/2)=2i$.
 Both the modulus and the argument approach their predicted values monotonically, the modulus from below and the argument from above.}
 \label{tab:appG-M12}
\end{table}

We now proceed to test Eqs.~\eqref{eq:hf-P-ratio},~\eqref{eq:hf-Xi-ratio},~\eqref{eq:hf-Qodot-relative},~\eqref{eq:hf-Q-inverse}, and~\eqref{eq:hf-final-DC}.
For each of them, we divide the computed quantity by its predicted leading form, so that the prediction is confirmed if the quotient tends to unity.
Tab.~\ref{tab:appG-ratios} reports the modulus and argument of that quotient, and Tab.~\ref{tab:appG-rates} shows the deviation
\begin{equation}
 \epsilon=\left|\frac{\text{computed}}{\text{predicted}}-1\right| ,
 \label{eq:appG-eps}
\end{equation}
which is predicted to be $O(\varpi^{-1/2})$.
In other words, the deviation is expected to decrease by a factor of $1/\sqrt2\simeq0.70711$ each time $a$ is doubled.

\begin{table}[tb]
 \centering
 \small
 \begin{tabular}{ccccc}
 \hline
 $a$
 & \ \ \ $\dfrac{\mathcal P_{\otimes}}{\mathcal P_{\odot}}\Big/\dfrac{b_s\zeta}{1-q}$
 & \ \ \ $\dfrac{\Xi_{-\nu-1}}{\Xi_{\nu}}\Big/\dfrac{e^{i\pi(c+1/2)}\zeta^{1/2}}{1+q}$
 & \ \ \ $\dfrac{\mathcal Q_{\odot}}{\mathcal Q_{\otimes}}\Big/\dfrac{\zeta^{2}}{1-q}$
 & \ \ \ $\dfrac{D}{C}\Big/\dfrac{\zeta}{b_s}$\\
 \hline
 \multicolumn{5}{c}{modulus}\\
 \hline
 $20$  & $0.60145$ & $0.38364$ & $0.35279$ & $0.58657$\\
 $40$  & $0.69645$ & $0.02723$ & $0.48199$ & $0.69206$\\
 $80$  & $0.77414$ & $0.26092$ & $0.59834$ & $0.77291$\\
 $160$ & $0.83448$ & $0.47167$ & $0.69608$ & $0.83415$\\
 \hline
 \multicolumn{5}{c}{argument$/\pi$}\\
 \hline
 $20$  & $0.2058$ & $-0.4037$ & $0.3188$ & $0.1130$\\
 $40$  & $0.1372$ & $-0.4703$ & $0.2278$ & $0.0906$\\
 $80$  & $0.0926$ & $\ \ 0.2597$ & $0.1619$ & $0.0693$\\
 $160$ & $0.0632$ & $\ \ 0.1820$ & $0.1148$ & $0.0515$\\
 \hline
 \end{tabular}
 \caption{Computed ratios divided by the leading forms of Appx.~\ref{appF}.
 Each column approaches unit modulus and vanishing argument.
 As discussed in the text, the second column is ill conditioned at $a=40$, where $|1+q|=0.0402$.}
 \label{tab:appG-ratios}
\end{table}

\begin{table}[tb]
 \centering
 \begin{tabular}{ccccc}
 \hline
 $a$ & $\mathcal P_{\otimes}/\mathcal P_{\odot}$
 & \ \ \ $\Xi_{-\nu-1}/\Xi_{\nu}$
 & \ \ \ $\mathcal Q_{\odot}/\mathcal Q_{\otimes}$
 & \ \ \ $D/C$\\
 \hline
 \multicolumn{5}{c}{$\epsilon$ of Eq.~\eqref{eq:appG-eps}}\\
 \hline
 $20$  & $0.6337$ & $0.9584$ & $0.8626$ & $0.4940$\\
 $40$  & $0.4686$ & $0.9978$ & $0.7105$ & $0.3879$\\
 $80$  & $0.3407$ & $0.8429$ & $0.5593$ & $0.2967$\\
 $160$ & $0.2454$ & $0.6551$ & $0.4264$ & $0.2221$\\
 \hline
 \multicolumn{5}{c}{$\epsilon(2a)/\epsilon(a)$, to be compared with $1/\sqrt2=0.70711$}\\
 \hline
 $20\to40$  & $0.7395$ & $1.0411$ & $0.8237$ & $0.7852$\\
 $40\to80$  & $0.7271$ & $0.8448$ & $0.7872$ & $0.7649$\\
 $80\to160$ & $0.7203$ & $0.7772$ & $0.7624$ & $0.7486$\\
 \hline
 \multicolumn{5}{c}{$\epsilon\,a^{1/2}$}\\
 \hline
 $20$  & $2.834$ & $4.286$ & $3.858$ & $2.209$\\
 $40$  & $2.964$ & $6.311$ & $4.494$ & $2.453$\\
 $80$  & $3.048$ & $7.539$ & $5.002$ & $2.654$\\
 $160$ & $3.104$ & $8.286$ & $5.394$ & $2.809$\\
 \hline
 \end{tabular}
 \caption{Deviation of the computed ratios from the leading forms given in Appx.~\ref{appF}, and its rate.
 All four quantities decrease, their successive ratios approach $1/\sqrt2$ from above, and the scaled deviation $\epsilon\,a^{1/2}$ levels off.
 This is consistent with the $O(\varpi^{-1/2})$ uncertainty quoted throughout Appx.~\ref{appF}.}
 \label{tab:appG-rates}
\end{table}

From the numerical results, one draws the following conclusions.
First, every relation of Appx.~\ref{appF} is supported by the data.
Each quotient in Tab.~\ref{tab:appG-ratios} approaches unity in modulus and zero in argument, and each deviation in Tab.~\ref{tab:appG-rates} decreases.
The rate is cleanest for Eq.~\eqref{eq:hf-P-ratio}, where the successive ratios $0.7395$, $0.7271$, and $0.7203$ approach $1/\sqrt2$ from above.
Moreover, the scaled deviation $\epsilon\,a^{1/2}$ takes the values $2.834$, $2.964$, $3.048$, and $3.104$, whose increments decrease by a factor of about $1.5$ at each step.
Therefore, the data are well described by $\epsilon\simeq O(\varpi^{-1/2})$.
Similarly, for Eq.~\eqref{eq:hf-final-DC}, one again finds $\epsilon\simeq O(\varpi^{-1/2})$.
The remaining two quantities approach the same behavior, although more slowly.
Second, the two apparent anomalies in the data are both artifacts of the ray and not of the analysis.
The modulus of the second column of Tab.~\ref{tab:appG-ratios} dips to $0.027$ at $a=40$ because $|1+q|=0.0402$ there.
The only successive ratio exceeding unity, $1.0411$ in the second column, involves the same point $a=40$.
Therefore, the numerical results support the high-frequency behavior of the amplitudes derived in Appx.~\ref{appF}, on which the asymptotic spectrum of Sec.~\ref{sec5} relies.

\bibliographystyle{h-physrev}
\bibliography{references_qian}

\end{document}